\documentclass[12pt]{article}

\usepackage{cite}
\usepackage{amsmath}
\usepackage{amssymb}
\usepackage{bm}
\usepackage{graphicx}

\numberwithin{equation}{section}

\allowdisplaybreaks

\DeclareMathOperator{\Tr}{Tr}
\DeclareMathOperator{\Det}{Det}
\DeclareMathOperator{\pf}{pf}

\DeclareMathOperator{\Ai}{Ai}
\DeclareMathOperator{\Area}{Area}
\DeclareMathOperator{\sgn}{sgn}

\DeclareFontFamily{U}{mathx}{\hyphenchar\font45}
\DeclareFontShape{U}{mathx}{m}{n}{<-> mathx10}{}
\DeclareSymbolFont{mathx}{U}{mathx}{m}{n}
\DeclareMathAccent{\widebar}{0}{mathx}{"73}

\newcounter{aff}

\begin{document}

\begin{titlepage}
\begin{flushright}
{\footnotesize OCU-PHYS 639}
\end{flushright}
\begin{center}
{\large\bf
Fermi Gas Formalism for 3D Super Chern-Simons Theories
\\[6pt]
of Classical Affine Dynkin Quivers
}\\
\bigskip\bigskip
{\large
Sanefumi Moriyama\footnote{\tt moriyama@omu.ac.jp}
and
Makoto Terashita\footnote{\tt sp25858p@st.omu.ac.jp}
}\\
\bigskip
${}^{*\dagger}$\,{\it Department of Physics, Graduate School of Science,}\\
{\it Osaka Metropolitan University, Sumiyoshi-ku, Osaka 558-8585, Japan}
\end{center}
\begin{abstract}
The Fermi gas formalism has been developed for three-dimensional supersymmetric Chern-Simons theories associated with affine Dynkin quivers of types $A$ and $D$, generalizing the ABJM theory.
In this paper, we extend the formalism to classical affine Dynkin quivers, including those of types $B$ and $C$.
We uncover a universal pfaffian-determinant-pfaffian structure underlying the Fermi gas descriptions of quivers of types $B$, $C$ and $D$, and derive the corresponding one-particle density operators.
We further propose to define representative density operators by omitting contributions from complementary projection operators, which may encode effects of fractional branes.
These representative operators provide a useful starting point for analyzing the classical limits and determining the coefficients of the leading cubic terms in the perturbative grand potentials.
We find that these coefficients are invariant under the corresponding Weyl groups.
\end{abstract}
\end{titlepage}

\section{Introduction}

\subsection{Background and motivation}

M2-branes are a central subject in the study of nonperturbative effects in string theory.
One of their most remarkable properties is that the number of degrees of freedom of $N$ coincident M2-branes scales as $N^{\frac{3}{2}}$ in the large $N$ limit \cite{KT}.
In contrast, the number of degrees of freedom of $N$ coincident D-branes scales as $N^2$, corresponding to the adjoint degrees of freedom associated with open strings attached to the branes.
The physical origin of the $N^{\frac{3}{2}}$ scaling for M2-branes, however, is much less transparent.

This mystery was partially resolved by the proposal that the worldvolume theory of M2-branes is described by the ABJM theory, the ${\cal N}=6$ supersymmetric Chern-Simons theory with gauge group $\text{U}(N)_k\times\text{U}(N)_{-k}$ and two pairs of bifundamental matters \cite{ABJM,HLLLP2,ABJ}.
Using supersymmetric localization \cite{KWY}, which reduces the infinite-dimensional path integral to a finite-dimensional matrix integral, the $N^{\frac{3}{2}}$ scaling was reproduced \cite{DMP}.
Following the resummation of perturbative corrections into an Airy function \cite{FHM}, a powerful reformulation of the partition function in terms of a noninteracting Fermi gas was proposed \cite{MP}.
In this formulation, the one-particle density operator $\hat\rho$ is given explicitly in terms of quantum-mechanical canonical operators, $\hat q$ and $\hat p$, satisfying the commutation relation $[\hat q,\hat p]=i\hbar$ with the Planck constant identified as the Chern-Simons level by $\hbar=2\pi k$. 
The classical analysis implies that the derivative of the grand potential $J(\mu)=\log\Det(1+e^\mu\hat\rho)$ is approximately given by the phase-space area
$\partial J(\mu)/\partial\mu\sim\Area\big\{(q,p)\big|{-\log\rho}<\mu\big\}/(2\pi\hbar)\sim C\mu^2$
with the coefficient of the leading squared term defined as $C$.
Moreover, after integration and the WKB analysis, the perturbative part of the grand potential is given by a cubic polynomial of the chemical potential $\mu$,
\begin{align}
J^\text{p}(\mu)=\frac{C}{3}\mu^3+B\mu+A,
\label{grandpot}
\end{align}
which reproduces the Airy-function behavior of the perturbative partition function and the $N^{\frac{3}{2}}$ behavior of the free energy in the large-$N$ limit,
\begin{align}
Z^\text{p}(N)=e^AC^{-\frac{1}{3}}\Ai\big[C^{-\frac{1}{3}}(N-B)\big]
=e^{-\frac{2}{3}C^{-\frac{1}{2}}N^{\frac{3}{2}}+\cdots}.
\label{Zperturbative}
\end{align}
The powerful Fermi gas formalism subsequently enabled further studies of nonperturbative effects in the partition function \cite{HMO2,CM,HMO3}.
In particular, it was found that the nonperturbative contributions to the partition function are described by the free energy of topological strings on ${\mathbb P}^1\times{\mathbb P}^1$ \cite{HMMO}.
Later, rank deformations with gauge group $\text{U}(N_1)\times\text{U}(N_2)$ \cite{HLLLP2,ABJ} were also investigated \cite{HO,MM}.

Following these successes, the Fermi gas formalism was generalized in several closely related directions.
A natural generalization of the ABJM theory is provided by supersymmetric Chern-Simons theories associated with circular quivers with multiple nodes \cite{GW}.
Viewing circular quivers as affine Dynkin diagrams of type $\widehat A_n$ \cite{MP,MN1}, it is also natural to ask how the Fermi gas formalism can be extended to other affine Dynkin diagrams \cite{GAH,GHN} such as those listed in table \ref{quivers}.
Another closely related direction involves orientifold projections \cite{HLLLP2,ABJ}.

\begin{table}[!t]
\begin{align*}
\text{quivers}&\qquad\text{marks}\\
\widehat A_n=A_n^{(1)}&\qquad
\backslash\!\!\backslash\!\!\!-\fbox{1}-\fbox{1}-\cdots-\fbox{1}-\fbox{1}-\!\!\!\backslash\!\!\backslash\\
\widehat D_n=D_n^{(1)}&\qquad
\begin{matrix}\fbox{1}\rotatebox[origin=c]{-30}{$-$}\\[6pt]\fbox{1}\rotatebox[origin=c]{30}{$-$}\end{matrix}
\fbox{2}-\fbox{2}-\cdots-\fbox{2}
\begin{matrix}\rotatebox[origin=c]{30}{$-$}\fbox{1}\\[6pt]\rotatebox[origin=c]{-30}{$-$}\fbox{1}\end{matrix}\\
\widehat B_n=B_n^{(1)}&\qquad
\begin{matrix}\fbox{1}\rotatebox[origin=c]{-30}{$-$}\\[6pt]\fbox{1}\rotatebox[origin=c]{30}{$-$}\end{matrix}
\fbox{2}-\fbox{2}-\cdots-\fbox{2}=\!\!\!\rangle\,\,\fbox{2}\\
\widehat C_n=C_n^{(1)}&\qquad
\fbox{1}=\!\!\!\rangle\,\,\fbox{2}-\fbox{2}-\cdots-\fbox{2}=\!\!\!\!\!\langle\,\,\fbox{1}\\
A_{2n-1}^{(2)}&\qquad
\begin{matrix}\fbox{1}\rotatebox[origin=c]{-30}{$-$}\\[6pt]\fbox{1}\rotatebox[origin=c]{30}{$-$}\end{matrix}
\fbox{2}-\fbox{2}-\cdots-\fbox{2}=\!\!\!\!\!\langle\,\,\fbox{1}\\
D_{n+1}^{(2)}&\qquad
\fbox{1}=\!\!\!\!\!\langle\,\,\fbox{1}-\fbox{1}-\cdots-\fbox{1}=\!\!\!\rangle\,\,\fbox{1}
\end{align*}
\caption{Various affine Dynkin diagrams used for quivers of supersymmetric Chern-Simons theories.
We indicate the marks in the affine Dynkin diagrams, which are proportional to the numbers of integration variables in the corresponding matrix models.
For the purpose of indicating these numbers, we may equivalently interpret each mark ``1'' in $D^{(2)}_{n+1}$ as ``2''.
This is merely a convention for representing the relative numbers of integration variables and does not modify the standard marks of the affine Dynkin diagram.
The double-lined arrow points from the orthosymplectic gauge groups on one side to the unitary gauge groups on the other.
The orthogonal and symplectic gauge groups must alternate.}
\label{quivers}
\end{table}

There are two types of projections that are considered in supersymmetric Chern-Simons matrix models.
The first replaces the unitary gauge groups of the ABJM theory with orthosymplectic gauge groups.
The resulting theory is known to preserve ${\cal N}=5$ supersymmetry \cite{HLLLP2,ABJ}.
The corresponding matrix model, obtained by supersymmetric localization, admits a Fermi gas formulation, in which we introduce the reflection operator $\hat R$, which maps a coordinate eigenstate $|q\rangle$ to $|{-q}\rangle$, $\hat R|q\rangle=|{-q}\rangle$, and the projection operators $\hat\Pi_\pm=(\hat I\pm\hat R)/2$ \cite{MePu,MS1,O1,H,O2,MS2,MN5}.
Since this projection changes the gauge groups of the worldvolume theory and the Fermi gas formalism utilizes the reflection operator $\hat R$, we may refer to it as a worldvolume projection or the chiral projection.

The second approach views circular quivers as affine Dynkin diagrams of type $\widehat A_n$ and considers supersymmetric Chern-Simons theories associated with affine Dynkin diagrams of type $\widehat D_n$.
The corresponding matrix model also admits a similar Fermi gas formulation \cite{ADF,MN4}, where the original determinant expressions are replaced by pfaffians, reflecting a reduction from determinants.
Since this projection changes the quiver structure related to the brane configurations and the pfaffian reduction, we refer to it as a target-space projection or the quiver projection.

Several constraints on the choice of gauge groups are known from orientifold constructions \cite{GHN}.
Due to the orientifold projections, orthogonal and symplectic gauge groups must alternate in quivers with orthosymplectic gauge groups.
Consequently, for example, $\widehat A_n$ quivers with orthosymplectic gauge groups occur only for odd $n$.
For the non-simply-laced quivers $\widehat B_n$ and $\widehat C_n$, the gauge groups on the two sides of a double-lined arrow must be assigned so that the arrow points from orthosymplectic gauge groups on one side to unitary gauge groups on the other.

Applying supersymmetric localization, we obtain matrix models for the theories under consideration.
The contributions from vector- and hypermultiplets are summarized in table \ref{vectorhyper} for the different types of gauge groups.
For unitary gauge groups, the vector- and hypermultiplet contributions are given, respectively, by
\begin{align}
&V_+^{(N)}(\mu)
=V_+\big(\{\mu_i\}_{i=1}^N\big)
=\prod_{i<j}^{N}\Big(2\sinh\frac{\mu_i-\mu_j}{2}\Big),\nonumber\\
&H_+^{(N_a,N_b)}(\mu,\nu)
=H_+\big(\{\mu_i\}_{i=1}^{N_a},\{\nu_j\}_{j=1}^{N_b}\big)
=\prod_{i=1}^{N_a}\prod_{j=1}^{N_b}\Big(2\cosh\frac{\mu_i-\nu_j}{2}\Big),
\label{VH}
\end{align}
whereas for orthosymplectic gauge groups, they are constructed from the functions
\begin{align}
&V_\pm^{(N)}(\mu)
=V_\pm\big(\{\mu_i\}_{i=1}^N\big)
=\prod_{i<j}^{N}\Big(2\sinh\frac{\mu_i-\mu_j}{2}\Big)\Big(2\sinh\frac{\mu_i+\mu_j}{2}\Big),\nonumber\\
&H_\pm^{(N_a,N_b)}(\mu,\nu)
=H_\pm\big(\{\mu_i\}_{i=1}^{N_a},\{\nu_j\}_{j=1}^{N_b}\big)
=\prod_{i=1}^{N_a}\prod_{j=1}^{N_b}\Big(2\cosh\frac{\mu_i-\nu_j}{2}\Big)\Big(2\cosh\frac{\mu_i+\nu_j}{2}\Big).
\label{VHpm}
\end{align}
Although the middle expressions provide more appropriate notation by regarding the variables as sets, we often use the first expressions as shorthand to avoid unnecessary notational complications.

\begin{table}[!t]
\begin{center}
\begin{tabular}{c|l}
gauge group&vector multiplets\\\hline
$\text{U}(N)$&
$\big[V_A^{(N)}(\mu)\big]^2$,\quad
$V_A^{(N)}(\mu)=V_+^{(N)}(\mu)$\\
$\text{O}(2N)$&
$2^{-N}\big[V_D^{(N)}(\mu)\big]^2$,\quad
$V_D^{(N)}(\mu)=V_\pm^{(N)}(\mu)$\\
$\text{O}(2N+1)$&
$2^{-N}\big[V_B^{(N)}(\mu)\big]^2$,\quad
$V_B^{(N)}(\mu)
=V_\pm^{(N)}(\mu)\prod_{i=1}^N(2\sinh\frac{\mu_i}{2})$\\
$\text{USp}(2N)$&
$2^{-N}\big[V_C^{(N)}(\mu)\big]^2$,\quad
$V_C^{(N)}(\mu)=V_\pm^{(N)}(\mu)\prod_{i=1}^N(2\sinh\mu_i)$
\end{tabular}\\[6pt]
\begin{tabular}{c|l}
gauge groups&hypermultiplets\\\hline
$\text{U}(N_a)\!\times\!\text{U}(N_b)$\!&
$\big[H_+^{(N_a,N_b)}(\mu,\nu)\big]^{-1}$\\
$\text{U}(N_a)\!\times\!\text{O}(2N_b)$,\!
$\text{U}(N_a)\!\times\!\text{USp}(2N_b)$,\!
$\text{O}(2N_a)\!\times\!\text{USp}(2N_b)$\!&
$\big[H_\pm^{(N_a,N_b)}(\mu,\nu)\big]^{-1}$\\
$\text{U}(N_a)\!\times\!\text{O}(2N_b+1)$,\!
$\text{USp}(2N_a)\!\times\!\text{O}(2N_b+1)$\!&
$\big[H_\pm^{(N_a,N_b)}(\mu,\nu)
\prod_{i=1}^{N_a}(2\cosh\frac{\mu_i}{2})\big]^{-1}$
\end{tabular}
\end{center}
\caption{Vector and hypermultiplet contributions for various gauge groups after localization.
Aside from the standard contributions of $[V_+^{(N)}(\mu)]^2$, $[H_+^{(N_a,N_b)}(\mu,\nu)]^{-1}$ or $2^{-N}[V_\pm^{(N)}(\mu)]^2$, $[H_\pm^{(N_a,N_b)}(\mu,\nu)]^{-1}$, the diagonal factors of products $\{1,\prod_i(2\sinh\frac{\mu_i}{2})^2,\prod_i(2\sinh\mu_i)^2\}$ and $\prod_i(2\cosh\frac{\mu_i}{2})^{-1}$ appear depending on the choice of the gauge groups.
Although our normalization for orthosymplectic gauge groups differs from that in \cite{GHN}, we adopt it because the effects of the orientifold are then simply described by the chiral projection operators $\hat\Pi_\pm$ \cite{H,MS1,O2,MS2,MN5}.}
\label{vectorhyper}
\end{table}

In this paper, we study the matrix models associated with the quivers listed in table \ref{quivers}, which constitute the most general classical affine Dynkin quivers admitting a gauge-theoretic interpretation, subject to the restrictions that triple-lined arrows are excluded and that, for double-lined arrows, the arrows point from orthosymplectic gauge groups to unitary gauge groups.
These generalizations naturally incorporate both the projections acting on the quivers and those acting on the gauge groups.
We explicitly construct the Fermi gas formalism for the resulting theories.
It is also conceptually interesting to investigate whether these theories share universal structures or hidden relations.

The standard construction of the Fermi gas formalism consists of three steps.
The first is to rewrite the integrand of the matrix model in terms of determinants.
This step essentially ensures that the fundamental degrees of freedom can be interpreted as free fermions.
In the second step, we combine the determinants into a single Fredholm determinant.
This indicates that the system retains the Fermi gas structure and is described by a single integral kernel.
Finally, in the third step, we can often introduce canonical operators to express the kernel in terms of quantum-mechanical operators.
These three steps can be carried out explicitly for the original ABJM theory.
However, when we consider its various generalizations, complications often arise at different stages of the construction.

At first sight, extending the analysis to all classical affine quivers in table \ref{quivers} may appear to involve only technical complications, without revealing any universal underlying structure.
We nevertheless find a universal pfaffian-determinant-pfaffian structure shared by all of these quivers except for those of type $\widehat A_n$.
This universal structure may be rooted in a connection between the interpretation of these quivers as projections of the circular quiver $\widehat A_n$ and the reduction of determinants to pfaffians for antisymmetric matrices.

In the first step, it is interesting to note that, just as the Cauchy determinant formula plays a crucial role in rewriting the integrand in terms of determinants \cite{MP}, the Schur pfaffian formula plays a corresponding role here, especially for matrix models of $\widehat B_n$ quivers.

We can then apply linear-algebraic identities to combine the determinants and pfaffians into a single Fredholm determinant as the second step.
In studying matrix models on $\widehat D_n$ quivers in \cite{ADF,MN4}, we first combine the $N\times N$ terminal determinants with the $2N\times 2N$ intermediate determinants into a single determinant and obtain an antisymmetric $2\times 2$ matrix-valued kernel in the determinant after elementary matrix operations.
Here we emphasize that, in our rederivation, the universal pfaffian-determinant-pfaffian structure is already present from the outset and is retained throughout our analysis.
This structure is also present in other quivers such as $\widehat B_n=B_n^{(1)}$ and $\widehat C_n=C_n^{(1)}$ and hence the same analysis applies there.
It seems that all the determinant identities used for the circular quiver $\widehat A_n$ have closely related generalizations for pfaffians in these quivers.
In contrast to the cyclic products of kernels for the $\widehat A_n$ quivers, pfaffians are defined for antisymmetric matrices, mixing the indices for rows and columns, and the multiplications are reflected at the terminal nodes of these quivers.

Finally, as the third step, this allows us to proceed to the construction of one-particle density operators in terms of canonical operators.
Although it is quite straightforward to write down the density operators for various quivers, the density operators do not necessarily have a well-behaved classical limit.
This question seems to relate to the rank deformations, as we explain below.

Before considering various rank deformations, we focus on configurations analogous to the equal-rank case.
However, due to the additional charges associated with orientifolds, it is difficult to impose the balanced condition exactly for orthosymplectic gauge groups.
More specifically, for unitary gauge groups $\text{U}(N)$, the balanced condition among nodes simply reduces to $2N=\sum_aN_a$, where the sum runs over the adjacent nodes.
This condition is equivalent to the algebraic classification to select out the affine Dynkin diagrams.
However, for orthogonal gauge groups $\text{O}(N)$ with neighboring $\text{USp}(N_a)$ gauge groups and for symplectic gauge groups $\text{USp}(N)$ with neighboring $\text{O}(N_a)$ gauge groups (where $N$ and $N_a$ here denote the dimensions of the fundamental representations rather than the matrix model ranks in table \ref{vectorhyper}), this condition is modified by the orientifold charges to \cite{DHK}
\begin{align}
2N=\pm 2+\sum_aN_a,
\label{balanced}
\end{align}
where the upper/lower sign is for $\text{O}(N)$/$\text{USp}(N)$ gauge groups.
Consequently, in most cases, the ranks cannot satisfy the balanced condition exactly.
Instead, we consider configurations satisfying an apparently balanced condition, obtained by neglecting the orientifold charges and imposing the same rank condition as in the unitary case.

The kernels appearing in the determinants and pfaffians can be expressed in terms of canonical operators.
They are typically written as matrix elements involving hyperbolic functions of the momentum operator such as $(2\cosh\frac{\hat p}{2})^{-1}$ or $(\tanh\frac{\hat p}{2})/(2i)$.
They are, however, combined with additional operators $\hat S=2\sinh\frac{\hat q}{2k}$ and $\hat C=2\cosh\frac{\hat q}{2k}$, whose classical limits as $\hbar=2\pi k\to 0$ are not immediately clear.
At first sight, this may undermine our expectation to construct density operators in terms of canonical operators, which are suitable for the classical analysis.

As a standard example, consider the $\widehat A_1$ quiver with gauge group $\text{O}(2N)\times\text{USp}(2N)$, which does not satisfy the balanced condition \eqref{balanced} and is studied extensively in \cite{MS1}.
Its density operator is given by
\begin{align}
\hat\rho=e^{\frac{i}{2\hbar}\hat q^2}
(\hat S\hat C)^{-1}
\frac{\hat\Pi_-}{2\cosh\frac{\hat p}{2}}
(\hat S\hat C)
e^{-\frac{i}{2\hbar}\hat q^2}
\frac{\hat\Pi_+}{2\cosh\frac{\hat p}{2}}.
\label{osprho}
\end{align}
Although the classical analysis may seem difficult at first sight, a helpful resolution was proposed in \cite{HMO1,MS1}.
It is important to note that, in some cases, these additional operators $\hat S$ and $\hat C$ cancel against each other, leaving a complementary projection operator $\hat P$ behind:
\begin{align}
(\hat S\hat C)^{-1}\frac{\hat\Pi_-}{2\cosh\frac{\hat p}{2}}(\hat S\hat C)
=-\frac{\hat\Pi_+}{2\cosh\frac{\hat p}{2}}\hat P,\quad
\hat P={\textstyle 1-|0\rangle\sqrt{k}\langle\!\langle 0
|\cosh\frac{\hat q}{2k}},
\label{SCproj}
\end{align}
where $|{q=0}\rangle$ and $\langle\!\langle{p=0}|$ are respectively coordinate and momentum eigenstates with zero eigenvalues.
It is not difficult to see that the operator $\hat P$ is indeed a projection operator.
As noted in \cite{HMO1,MS1}, the relation \eqref{SCproj} originates from the observation of a standard anticommutation relation $(2\cosh\frac{\hat p}{2})(\hat S\hat C)+(\hat S\hat C)(2\cosh\frac{\hat p}{2})=0$, where each operator may not be safely invertible.
We obtain it after fixing the remainder as a projection by evaluating the matrix elements.
This method is used in \eqref{proj} to obtain more similar relations for studying matrix models of table \ref{quivers}.

Subsequently, it was shown in \cite{MN5} that this density operator corresponds to the chiral projection $\hat\Pi_+$ of the density operator for the ABJM theory with gauge group $\text{U}(N)\times\text{U}(N+1)$.
This observation suggests interpreting the complementary projection operator $\hat P$ as encoding rank differences and motivates the expectation that these projection operators do not affect the leading behavior in the large-$N$ limit.
Thus, although matrix models satisfying the apparently balanced condition do not satisfy the balanced condition in the strict sense and may exhibit effects associated with fractional branes, we can still associate with them density operators that serve as representatives for theories related by rank deformations, with the contributions from the complementary projection operator $\hat P$ omitted.
We also propose that the appearance of the complementary projection operator $\hat P$ is closely related to the additional orientifold charges in \eqref{balanced} responsible for the violation of the strict balanced condition.

Hereafter, we refer to density operators obtained by dropping the contributions from projection operators as representative density operators.
In this paper, we explicitly construct both the full density operators and their representative forms.
The latter provide a natural starting point for a systematic analysis, in which the effects of the omitted projection operators can be incorporated through an expansion in the contributions of these rank-one projection operators.
We expect the representative density operators to provide a useful framework for classifying different theories and extracting not only the leading behavior but also subleading contributions in the large-$N$ expansion.
Indeed, an expansion based on the representative density operator was used in \cite{MS1} to study the nonperturbative effects in the $\widehat A_1$ quiver with gauge group $\text{O}(2N)\times\text{USp}(2N)$.

The $\widehat A_n$ and $\widehat D_n$ quivers with unitary gauge groups have been studied extensively in previous works.
Our aim is not merely to extend these constructions to additional quivers or orthosymplectic gauge groups, but to identify a universal hidden pfaffian-determinant-pfaffian algebraic structure that accommodates all the classical affine quivers other than $\widehat A_n$ and to understand the structure of these quivers through their representative density operators.

This paper is organized as follows.
In the next two sections, we discuss the two fundamental types of quivers, $\widehat A_n$ and $\widehat D_n$.
The Fermi gas formalism for these quivers with unitary gauge groups has been studied extensively in previous works and is not new.
We also consider these quivers with orthosymplectic gauge groups.
The orthosymplectic $\widehat A_n$ quivers are straightforward generalizations of the $\widehat A_1$ quiver studied in \cite{H,MS1,O2,MS2,MN5}.
To the best of our knowledge, the orthosymplectic $\widehat D_n$ quivers have not been studied previously, and their analysis also plays an important role in our subsequent treatment of  other quivers.
We then proceed to the $\widehat B_n$ and $\widehat C_n$ quivers in the following sections.
We find that the corresponding matrix models exhibit pfaffian-determinant-pfaffian structures similar to those found for the $\widehat D_n$ quivers.
Furthermore, by generalizing the manipulations leading to \eqref{SCproj}, we simplify the density operators to representative density operators, up to contributions from various complementary projection operators.
In section \ref{fractional}, we explain why we interpret the complementary projection operators as contributions from rank differences and neglect them in our analysis, using the density operators for the rank-deformed ABJM matrix model \cite{MM} as a guide.
Finally, we conclude with some future directions.

In appendix \ref{linearalg}, we collect some linear-algebraic formulas involving determinants and pfaffians, which are essential to our study of the pfaffian-determinant-pfaffian structure.
We also collect some quantum-mechanical formulas in appendix \ref{qm}, where we derive operator-exchange relations involving complementary projection operators analogous to $\hat P$.
These operators arise when commuting $\hat S$ and $\hat C$ through other operators.
The operators for the $\widehat D_n$ quivers with orthosymplectic gauge groups are collected in appendix \ref{DOSp}.

A recent work \cite{KN} is related to the present study and has some overlap with ours in its determinantal formulas.
We emphasize, however, that the matrix models studied in \cite{KN} are based on node-dependent $\beta$-deformations and are distinct from those considered here, which originate from \cite{GHN}.
The $\beta$-deformed models exhibit subleading contributions that differ from the Airy-function behavior found in previously studied M2-brane matrix models \cite{FHM}.
In the present work, we focus on the conventional matrix models of \cite{GHN} and their Fermi gas formulations.
In contrast, the density operators obtained in the present work do not exhibit the additional rational dependence on the canonical operators found in \cite{KN}.

We note that this paper involves various group-theoretical notations.
For affine quivers, we use the notations $\widehat A_n$, $\widehat D_n$, $\widehat B_n$ and $\widehat C_n$.
By contrast, the symbols $A$, $D$, $B$ and $C$ are also used to denote unitary and various orthosymplectic gauge groups.
These two uses of the notation should be clearly distinguished.

\subsection{Summary of results}\label{representative}

We briefly summarize the results found in this paper.
We consider the matrix models of all the classical affine Dynkin quivers in table \ref{quivers}, including $\widehat D_n=D_n^{(1)}$, $\widehat B_n=B_n^{(1)}$, $\widehat C_n=C_n^{(1)}$ as well as $A^{(2)}_{2n-1}$, $D^{(2)}_{n+1}$, with gauge groups having equal ranks determined by the marks, in the sense that we neglect the orientifold charges.
\begin{itemize}
\item
One of the main contributions of this work is to make explicit the underlying universal pfaffian-determinant-pfaffian structure in these matrix models and to exploit it to formulate a common framework for constructing Fermi-gas density operators across different quiver types.
\item
We construct the density operators explicitly for these matrix models by presenting the building-block operators out of which the density operator is constructed.
\item
In some cases the extra coordinate operators are canceled with only complementary projection operators left.
We propose to define representative density operators by neglecting these projection-operator contributions, which are expected to encode rank differences.
For some cases, these representative density operators are identical to one another.
\item
We show that, in the ABJM theory, the rank deformation can be implemented by inserting a projection operator into the undeformed density operator.
This provides support for our proposal that projection operators encode the contributions from fractional branes.
\end{itemize}
The interpretation of projection operators in terms of branes is reminiscent of the construction of D-brane solutions using projection operators in noncommutative field theories and string field theories \cite{GMS,HKLM,RSZ}.
It would be interesting to explore this connection further.

\begin{table}[!t]
\begin{align*}
\text{quivers}&\qquad\text{numberings}\\
\widehat A_n=A_n^{(1)}&\qquad
\backslash\!\!\backslash\!\!\!-\fbox{$0$}-\fbox{$1$}-\cdots-\fbox{$n-1$}-\fbox{$n$\vphantom{$0$}}-\!\!\!\backslash\!\!\backslash\\
\widehat D_n=D_n^{(1)}&\qquad
\!\!\begin{array}{r}\fbox{$1$}\rotatebox[origin=c]{-30}{$-$}\\[6pt]\fbox{$0$}\rotatebox[origin=c]{30}{$-$}\end{array}\!\!
\fbox{$2$}-\fbox{$3$}-\cdots-\fbox{$n-2$}
\!\!\begin{array}{l}\rotatebox[origin=c]{30}{$-$}\fbox{$n-1$}\\[6pt]\rotatebox[origin=c]{-30}{$-$}\fbox{$n$\vphantom{$0$}}\end{array}\\
\widehat B_n=B_n^{(1)}&\qquad
\!\!\begin{array}{r}\fbox{$1$}\rotatebox[origin=c]{-30}{$-$}\\[6pt]\fbox{$0$}\rotatebox[origin=c]{30}{$-$}\end{array}\!\!
\fbox{$2$}-\fbox{$3$}-\cdots-\fbox{$n-1$}=\!\!\!\rangle\,\,\fbox{$n$\vphantom{$0$}}\\
\widehat C_n=C_n^{(1)}&\qquad
\fbox{$0$}=\!\!\!\rangle\,\,\fbox{$1$}-\fbox{$2$}-\cdots-\fbox{$n-1$}=\!\!\!\!\!\langle\,\,\fbox{$n$\vphantom{$0$}}
\end{align*}
\caption{Node numberings for non-twisted Dynkin diagrams.}
\label{numbering}
\end{table}

Let us summarize the representative density operators for matrix models on these quivers that exhibit well-behaved classical limits. 
For the $\widehat D_n$ quivers, the Chern-Simons levels satisfy the constraint $k_0+k_1+2k_2+2k_3+\cdots+2k_{n-2}+k_{n-1}+k_n=0$ with the numberings of the nodes labeled in table \ref{numbering} and the coefficients of the marks denoted in table \ref{quivers}.
We parametrize them as
\begin{align}
\begin{array}{l}k_1=k(s_1-s_2),\\k_0=k(-s_1-s_2),\end{array}\;\;
k_2=k(s_2-s_3),\;\;
\cdots,\;\;
k_{n-2}=k(s_{n-2}-s_{n-1}),\;\;
\begin{array}{l}k_{n-1}=k(s_{n-1}-s_n),\\k_n=k(s_{n-1}+s_n).\end{array}
\label{Dnlevel}
\end{align}
For unitary gauge groups, the density operators are given by \cite{MN4}
\begin{align}
&\hat\rho\big|_\text{unitary}
=\frac{\tanh\frac{\hat p+s_1\hat q}{2}+\tanh\frac{\hat p-s_1\hat q}{2}}{2}
\bigg[\prod_{a=2}^{n-1}
\frac{1}{2\cosh\frac{\hat p+s_a\hat q}{2}}\bigg]
\nonumber\\
&\qquad\times\frac{\tanh\frac{\hat p+s_{n}\hat q}{2}+\tanh\frac{\hat p-s_{n}\hat q}{2}}{2}
\bigg[\prod_{a=2}^{n-1}
\frac{1}{2\cosh\frac{\hat p-s_a\hat q}{2}}\bigg].
\label{Ddensityunitary}
\end{align}
The operators in the square brackets are noncommutative, and their ordering is chosen so that the sequence of factors involving $s_a$, including the factors outside the square brackets, runs from $s_1$ through $s_n$ and then back to $s_1$.
In the classical limit, the coefficient $C$ of the leading cubic term of the grand potential $J(\mu)$ \eqref{grandpot} is given by
\begin{align}
C=\frac{1}{4\pi\hbar}\Area\Big\{(q,p)\Big|
\sum_{a=1}^n\frac{|p+s_aq|+|p-s_aq|}{2}-2|p|<1\Big\}.
\label{Darea}
\end{align}
Since the grand potentials for the $\widehat D_n$ quivers are given by $J(\mu)=\log\sqrt{\Det(1+e^\mu\hat\rho)}$, the phase-space area is divided by $4\pi\hbar$, rather than $2\pi\hbar$.
For orthosymplectic gauge groups, we consider odd $n$ and the alternating assignments shown below, for which the additional factors of $\hat S$ and $\hat C$ cancel in the representative density operator.
For the gauge-group assignments,
\begin{align}
&\begin{matrix}\fbox{$D$}\rotatebox[origin=c]{-30}{$-$}\\[6pt]\fbox{$D$}\rotatebox[origin=c]{30}{$-$}\end{matrix}
\fbox{$C$}\bigg[-\fbox{$D$}-\fbox{$C$}\bigg]^{\frac{n-5}{2}}
-\fbox{$D$}
\begin{matrix}\rotatebox[origin=c]{30}{$-$}\fbox{$C$}\\[6pt]\rotatebox[origin=c]{-30}{$-$}\fbox{$C$}\end{matrix}\;,
\end{align}
and
\begin{align}
&\begin{matrix}\fbox{$B$}\rotatebox[origin=c]{-30}{$-$}\\[6pt]\fbox{$B$}\rotatebox[origin=c]{30}{$-$}\end{matrix}
\fbox{$C$}\bigg[-\fbox{$D$}-\fbox{$C$}\bigg]^{\frac{n-5}{2}}-\fbox{$D$}
\begin{matrix}\rotatebox[origin=c]{30}{$-$}\fbox{$C$}\\[6pt]\rotatebox[origin=c]{-30}{$-$}\fbox{$C$}\end{matrix}\;,
\end{align}
both the representative density operators are given by
\begin{align}
\hat\rho\simeq\hat\rho\big|_\text{unitary}\hat\Pi_\pm,
\label{DPi+}
\end{align}
where both quivers with orthosymplectic gauge groups are related to their cousin with unitary gauge groups by the chiral projections $\hat\Pi_\pm$.
This is similar to the results for $\widehat A_n$ quivers in \cite{MS2,MN5}, where it was shown that the $\widehat A_1$ quivers with orthosymplectic gauge groups are always the chiral projections $\hat\Pi_\pm$ of corresponding quivers with unitary gauge groups.
It is natural to expect that the chiral projections $\hat\Pi_\pm$ effectively halve the phase-space area, introducing an additional factor of $1/2$ relative to the unitary result in \eqref{Darea}, since they identify phase-space points related by $(q,p)\mapsto(-q,-p)$.
Hereafter, throughout this paper, we use the symbol $\simeq$ exclusively to denote relations obtained by omitting the complementary projection operators.

For odd $n$, we consider the following three types of $\widehat B_n$ quivers with gauge groups
\begin{align}
&\begin{matrix}\fbox{$D$}\rotatebox[origin=c]{-30}{$-$}\\[10pt]\fbox{$D$}\rotatebox[origin=c]{30}{$-$}\end{matrix}\fbox{$C$}
\bigg[-\fbox{$D$}-\fbox{$C$}\bigg]^{\frac{n-3}{2}}
=\!\!\!\rangle\,\,\fbox{$A$}\;,\qquad
\begin{matrix}\fbox{$B$}\rotatebox[origin=c]{-30}{$-$}\\[10pt]\fbox{$B$}\rotatebox[origin=c]{30}{$-$}\end{matrix}\fbox{$C$}
\bigg[-\fbox{$D$}-\fbox{$C$}\bigg]^{\frac{n-3}{2}}
=\!\!\!\rangle\,\,\fbox{$A$}\;,
\nonumber\\
&\begin{matrix}\fbox{$C$}\rotatebox[origin=c]{-30}{$-$}\\[10pt]\fbox{$C$}\rotatebox[origin=c]{30}{$-$}\end{matrix}\fbox{$D$}
\bigg[-\fbox{$C$}-\fbox{$D$}\bigg]^{\frac{n-3}{2}}
=\!\!\!\rangle\,\,\fbox{$A$}\;.
\end{align}
We parameterize their Chern-Simons levels as
\begin{align}
\begin{array}{l}k_1=k(s_1-s_2),\\k_0=k(-s_1-s_2),\end{array}\;\;
k_2=k(s_2-s_3),\;\;
\cdots,\;\;
k_{n-1}=k(s_{n-1}-s_{n}),\;\;
k_n=ks_n.
\label{Blevel}
\end{align}
For all three types of $\widehat B_n$ quivers, the representative density operators admit well-defined classical limits and take the same form,
\begin{align}
\hat\rho\simeq
\frac{\tanh\frac{\hat p+s_1\hat q}{2}+\tanh\frac{\hat p-s_1\hat q}{2}}{2}
\bigg[\prod_{a=2}^n\frac{1}{2\cosh\frac{\hat p+s_a\hat q}{2}}\bigg]
{\textstyle\tanh\frac{\hat p}{2}}
\bigg[\prod_{a=2}^n\frac{1}{2\cosh\frac{\hat p-s_a\hat q}{2}}\bigg]\hat\Pi_\pm.
\label{Bdensity}
\end{align}
In the classical limit, the chiral projection $\hat\Pi_\pm$ is expected to reduce the effective phase-space area by a factor of two.
Accordingly, we expect the coefficient $C$ of the leading cubic term of the grand potential $J(\mu)=\log\sqrt{\Det(1+e^\mu\hat\rho)}$ to be given by
\begin{align}
C=\frac{1}{8\pi\hbar}\Area\Big\{(q,p)\Big|
\sum_{a=1}^n\frac{|p+s_aq|+|p-s_aq|}{2}-|p|<1\Big\}.
\label{Barea}
\end{align}

For the $\widehat C_n$ quivers, we parameterize the levels as
\begin{align}
k_0=-2ks_1,\;\;
k_1=k(s_1-s_2),\;\;
\cdots,\;\;
k_{n-1}=k(s_{n-1}-s_{n}),\;\;
k_n=2ks_n.
\label{Clevel}
\end{align}
For the $\widehat C_{n\in 2{\mathbb N}}$ quiver with the gauge group
\begin{align}
\fbox{$D$}=\!\!\!\rangle\,\,\fbox{$A$}\bigg[-\fbox{$A$}\bigg]^{n-2}=\!\!\!\!\!\langle\,\,\fbox{$C$}\;,
\end{align}
the representative density operator has a positive classical limit, given by
\begin{align}
\hat\rho\simeq
\bigg[\prod_{a=1}^n\frac{1}{2\cosh\frac{\hat p+s_a\hat q}{2}}\bigg]
\bigg[\prod_{a=1}^n
\frac{1}{2\cosh\frac{\hat p-s_a\hat q}{2}}\bigg].
\label{Cdensity}
\end{align}
In the classical limit, the coefficient $C$ of the leading cubic term of the grand potential $J(\mu)=\log\sqrt{\Det(1+e^\mu\hat\rho)}$ is
\begin{align}
C=\frac{1}{4\pi\hbar}\Area\Big\{(q,p)\Big|
\sum_{a=1}^n\frac{|p+s_aq|+|p-s_aq|}{2}<1\Big\}.
\label{Carea}
\end{align}

It is interesting to note that all the Fermi areas in \eqref{Darea}, \eqref{Barea} and \eqref{Carea} are invariant under the corresponding Weyl groups.
The Weyl group is generated by the simple reflections associated with the nodes, whose actions on the parameters $s_i$ are given as follows.
For $\widehat D_n$ quivers, the Weyl groups are generated by
\begin{align}
s_1\leftrightarrow s_2,\quad
s_2\leftrightarrow s_3,\quad
\cdots,\quad
s_{n-1}\leftrightarrow s_n,\quad
s_{n-1}\leftrightarrow-s_n,
\end{align}
while they are generated by
\begin{align}
s_1\leftrightarrow s_2,\quad
s_2\leftrightarrow s_3,\quad
\cdots,\quad
s_{n-1}\leftrightarrow s_n,\quad
s_n\leftrightarrow-s_n,
\end{align}
for $\widehat B_n$ and $\widehat C_n$ quivers.
All the expressions in \eqref{Darea}, \eqref{Barea} and \eqref{Carea} are invariant under exchanging two of $s_a$ or changing their signs.

\section{$\widehat A_n$}

In this section, we construct the Fermi gas formalism for matrix models associated with $\widehat A_n$ quivers.
The case with unitary gauge groups was studied in detail in the original work \cite{MP}.
For orthosymplectic gauge groups, the basic method is a straightforward generalization of that for the ${\cal N}=5$ orthosymplectic theory associated with the $\widehat A_1$ quiver \cite{H,MS1,O2,MS2,MN5}.
Thus, this section mostly reviews previous results and fixes our notation, with the exception of the introduction of the notion of a ``representative'' density operator at the end of the section.

Here, we recall an important technique for orthosymplectic gauge groups, introduced in \cite{MS1} and also reviewed in the introduction.
When the balanced condition \eqref{balanced} is not satisfied, the density operator \eqref{osprho} contains additional factors of $\hat S=2\sinh\frac{\hat q}{2k}$ and $\hat C=2\cosh\frac{\hat q}{2k}$, whose classical limit as $\hbar=2\pi k\to 0$ is not immediately clear.
These factors, however, can be made to cancel at the expense of introducing a complementary projection operator $\hat P$ \eqref{SCproj}.
It was subsequently shown in \cite{MS2,MN5} that, for gauge group $\text{O}(2N)\times\text{USp}(2N)$, the density operator is given by the chiral projection $\hat\Pi_+$ of the density operator for the ABJM theory with gauge group $\text{U}(N)\times\text{U}(N+1)$.
As we will see below, the cancellation mechanism for $\hat S$ and $\hat C$ works similarly when the number of nodes is increased to that of a general $\widehat A_n$ quiver with odd $n$.
This motivates us to introduce a ``representative'' density operator obtained by omitting these complementary projection operators.
We expect that the omitted contributions do not affect the leading behavior in the large-$N$ limit, and that their effects can be studied through an expansion in the contributions of the complementary projection operators.

Let us begin with unitary gauge groups before turning to orthosymplectic gauge groups. 
The matrix model with unitary gauge groups provides the most basic case and is given by
\begin{align}
Z(N)=\int\prod_{a=0}^n\frac{D^N\lambda^{(a)}}{N!}
\frac{\prod_{a=0}^n\big[V_+^{(N)}(\lambda^{(a)})\big]^2}
{\prod_{a=0}^nH_+^{(N,N)}(\lambda^{(a)},\lambda^{(a+1)})},
\end{align}
with the cyclic identification $\lambda_i^{(n+1)}=\lambda_i^{(0)}$.
The integration measure is given by
\begin{align}
D\lambda_i^{(a)}=\frac{d\lambda_i^{(a)}}{2\pi}e^{\frac{ik_a}{4\pi}(\lambda_i^{(a)})^2},
\label{dunitary}
\end{align}
and the various factors $V_+$ and $H_+$ are defined in \eqref{VH}.
The levels satisfy the constraint $\sum_ak_a=0$ and we parameterize them as
\begin{align}
k_a=k(s_a-s_{a+1}).
\label{Alevel}
\end{align}
As explained in the introduction, the construction of the Fermi gas formalism involves three steps: rewriting the integrand in terms of determinants, expressing the matrix elements in terms of canonical operators, and combining the determinants using linear-algebraic identities.

To this end, we focus on a building block obtained by separating the squared contributions from the vector multiplets and combining them with the contributions from the hypermultiplets,
\begin{align}
\frac{V_+^{(N)}(\mu)V_+^{(N)}(\nu)}{H_+^{(N,N)}(\mu,\nu)}
=\det\bigg(\frac{1}{2\cosh\frac{\mu_i-\nu_j}{2}}\bigg)_{\begin{subarray}{c}1\le i\le N\\1\le j\le N\end{subarray}},
\label{Adet}
\end{align}
where we apply the Cauchy determinant identity \eqref{Cauchy} by substituting $x_i=e^{\mu_i}$ and $y_j=e^{\nu_j}$.
Hereafter, we introduce the shorthand notation
\begin{align}
\det\big(M\big)_{\begin{subarray}{c}1\le i\le N\\1\le j\le N\end{subarray}}=\det_{N\times N}M_{i,j},
\end{align}
where we always use $i$ (and $I$) for row indices and $j$ (and $J$) for column indices.
We also use notations such as $\det_{N\times N}M(\mu,\nu)$ to specify the sets of integration variables associated with the determinant.
For our purposes, specifying the sets of integration variables is more important than displaying the explicit row and column indices.
Although the determinants can now be combined using Andr\'eief identity \eqref{Andreief}, we postpone this step until after expressing their matrix elements in terms of canonical operators and discussing the orthosymplectic cases.
This allows us to treat the various cases in a parallel manner.

For the expression in canonical operators, it is convenient to rescale the integration variables according to $\mu\to\mu/k$ and $\nu\to\nu/k$, and to distribute the factors of $1/k$ arising from the integration measures $D\mu$ or $D\nu$ into determinants.
Using the quantum-mechanical formulas in \eqref{sech}, we obtain
\begin{align}
\frac{V_+^{(N)}(\mu)V_+^{(N)}(\nu)}{H_+^{(N,N)}(\mu,\nu)}
\to\det_{N\times N}\bigg(\frac{1}{k}\frac{1}{2\cosh\frac{\mu_i-\nu_j}{2k}}\bigg)
=\det_{N\times N}\bigg(\langle\mu_i|\frac{1}{2\cosh\frac{\hat p}{2}}|\nu_j\rangle\bigg).
\label{Acosh}
\end{align}
The quantum-mechanical notations, such as the canonical operators $(\hat q,\hat p)$ and the brackets of eigenstates, are summarized in appendix \ref{qm}.

We also denote the expressions in \eqref{Adet} and \eqref{Acosh} by
\begin{align}
\cdots-\fbox{$A$}-\fbox{$A$}-\cdots
=\frac{V_+^{(N)}(\mu)V_+^{(N)}(\nu)}{H_+^{(N,N)}(\mu,\nu)}
\to\det_{N\times N}
\langle\mu_i|\frac{1}{2\cosh\frac{\hat p}{2}}|\nu_j\rangle,
\end{align}
where $A$ in the nodes denotes the unitary gauge group $\text{U}(N)$ we choose for the theory.
With this notation, as explained above, we halve the contributions from the nodes connected to the ellipsis.

The Fermi gas formulations for orthosymplectic gauge groups have already been studied in \cite{H,MS1,O2,MS2,MN5}.
Introducing the reflection operator $\hat R$ defined by $\hat R|q\rangle=|{-q}\rangle$ and the projection operators $\hat \Pi_\pm=(\hat I\pm\hat R)/2$, we obtain the corresponding operators,
\begin{align}
&\cdots-\fbox{$D$}-\fbox{$C$}-\cdots
=\frac{V_\pm^{(N)}(\mu)V_\pm^{(N)}(\nu)
\prod_{j=1}^N(2\sinh\nu_j)}{2^NH_\pm^{(N,N)}(\mu,\nu)}
\nonumber\\
&\qquad\qquad=\det_{N\times N}
\bigg(\frac{2\sinh\nu_j}{2(2\cosh\mu_i+2\cosh\nu_j)}\bigg)
\to\det_{N\times N}
\langle\mu_i|\frac{i}{2\sinh\frac{\hat p}{2}}\hat\Pi_-|\nu_j\rangle,\\
&\cdots-\fbox{$B$}-\fbox{$C$}-\cdots
=\frac{V_\pm^{(N)}(\mu)\prod_{i=1}^N(2\sinh\frac{\mu_i}{2})
V_\pm^{(N)}(\nu)\prod_{j=1}^N(2\sinh\nu_j)}
{2^NH_\pm^{(N,N)}(\mu,\nu)\prod_{j=1}^N(2\cosh\frac{\nu_j}{2})}
\nonumber\\
&\qquad\qquad=\det_{N\times N}
\bigg(\frac{(2\sinh\frac{\mu_i}{2})(2\sinh\frac{\nu_j}{2})}
{2(2\cosh\mu_i+2\cosh\nu_j)}\bigg)
\to\det_{N\times N}\langle\mu_i|\frac{\hat\Pi_-}{2\cosh\frac{\hat p}{2}}|\nu_j\rangle.
\end{align}
Here we use the product-to-sum formulas $(2\sinh\frac{\mu_i-\nu_j}{2})(2\sinh\frac{\mu_i+\nu_j}{2})=2\cosh\mu_i-2\cosh\nu_j$ and $(2\cosh\frac{\mu_i-\nu_j}{2})(2\cosh\frac{\mu_i+\nu_j}{2})=2\cosh\mu_i+2\cosh\nu_j$ to express the factors in terms of $2\cosh\mu_i$ and $2\cosh\nu_j$, and then apply the Cauchy determinant formula \eqref{Cauchy} with $x_i=2\cosh\mu_i$ and $y_j=2\cosh\nu_j$.
We subsequently absorb the diagonal factors in table \ref{vectorhyper} into the determinants.

To summarize the results obtained so far, we introduce a notation for the operators corresponding to each factor of the determinant,
\begin{align}
&\hat{\cal O}_{A-A}(\hat p)
=\frac{1}{2\cosh\frac{\hat p}{2}},
\nonumber\\
&
\hat{\cal O}_{D-C}(\hat p)
=\frac{i}{2\sinh\frac{\hat p}{2}}\hat\Pi_-
=\frac{1}{\hat C}\frac{\hat\Pi_+}{2\cosh\frac{\hat p}{2}}\hat S
=\frac{1}{\hat S}\frac{\hat\Pi_-}{2\cosh\frac{\hat p}{2}}\hat C,\quad
\hat{\cal O}_{B-C}(\hat p)
=\frac{\hat\Pi_-}{2\cosh\frac{\hat p}{2}}.
\label{Ablock}
\end{align}
Here, we have introduced the notation
\begin{align}
\hat S=2\sinh\frac{\hat q}{2k},\quad
\hat C=2\cosh\frac{\hat q}{2k},
\label{SCextra}
\end{align}
for the expressions.
Using the transformations under transposition \eqref{transpose}, we directly obtain
\begin{align}
\hat{\cal O}_{C-D}(\hat p)
=\frac{-i}{2\sinh\frac{\hat p}{2}}\hat\Pi_+
=\hat C\frac{\hat\Pi_-}{2\cosh\frac{\hat p}{2}}\frac{1}{\hat S}
=\hat S\frac{\hat\Pi_+}{2\cosh\frac{\hat p}{2}}\frac{1}{\hat C},
\quad
\hat{\cal O}_{C-B}(\hat p)
=\frac{\hat\Pi_-}{2\cosh\frac{\hat p}{2}},
\label{AblockT}
\end{align}
instead of computing the matrix elements separately.

Using these factors, we can construct the Fermi gas formalism straightforwardly.
Although the factors represent different expressions depending on whether the gauge groups are unitary or orthosymplectic, 
the matrix model can be written schematically as
\begin{align}
Z(N)=\int\frac{D^N\mu}{N!}\frac{D^N\kappa}{N!}\cdots
\frac{D^N\lambda}{N!}\frac{D^N\nu}{N!}
\det_{N\times N}M(\mu,\kappa)\cdots\det_{N\times N}L(\lambda,\nu)\det_{N\times N}N(\nu,\mu).
\end{align}
Now we can use Andr\'eief identity \eqref{Andreief} to combine all the determinants into a single determinant, choosing the order in which they are combined.
Furthermore, applying \eqref{fredholm}, we can rewrite the grand canonical partition function
\begin{align}
\Xi(\kappa)=\sum_{N=0}^\infty\kappa^NZ(N),
\label{grandpf}
\end{align}
as the Fredholm determinant
\begin{align}
\Xi(\kappa)=\Det(1+\kappa\rho),
\end{align}
where the integral kernel is given by the product of the kernels appearing in the determinants,
\begin{align}
\rho=MK\cdots LN.
\end{align}
Here, the products are understood as integrations over the common variables with the measures specified in \eqref{dunitary}.
As explained after \eqref{Andreief}, Andr\'eief identity essentially states that integrating a product of two determinants of operator matrix elements yields the determinant of the matrix elements of the product of the corresponding operators.
Thus, the density operator is finally given by $\hat\rho=\hat M\hat K\cdots\hat L\hat N$, after suitable rescaling by $k$ and rewriting in terms of canonical operators.
The freedom to choose the order in which the determinants are combined reflects the associativity of the operator product.
Cyclic permutations of the resulting product are also allowed at the level of the Fredholm determinant.

For unitary gauge groups, the quiver
\begin{align}
\backslash\!\!\backslash\!\!\!-\fbox{$A$}-\fbox{$A$}-\cdots-\fbox{$A$}-\fbox{$A$}-\!\!\!\backslash\!\!\backslash\;,
\end{align}
obtained by identifying its two ends gives the density operator
\begin{align}
\hat\rho
=\overset{0}{\bullet}\frac{1}{2\cosh\frac{\hat p}{2}}
\overset{1}{\bullet}\frac{1}{2\cosh\frac{\hat p}{2}}
\overset{2}{\bullet}\cdots
\overset{n}{\bullet}\frac{1}{2\cosh\frac{\hat p}{2}},
\end{align}
where $\overset{a}{\bullet}$ denotes the Fresnel factor
\begin{align}
\overset{a}{\bullet}=e^{\frac{ik_a}{4\pi k^2}\hat q^2}=e^{\frac{i(s_a-s_{a+1})}{4\pi k}\hat q^2}.
\label{fresnel}
\end{align}
Conjugation by the Fresnel factors shifts the momentum operator as
\begin{align}
e^{-\frac{is_a}{4\pi k}\hat q^2}\hat{\cal O}(\hat p)e^{\frac{is_a}{4\pi k}\hat q^2}
=\hat{\cal O}(\hat p+s_a\hat q).
\label{Fresnelshift}
\end{align}
Hence, substituting the parameterization \eqref{Alevel}, we obtain
\begin{align}
\hat\rho\big|_\text{unitary}
=\frac{1}{2\cosh\frac{\hat p+s_0\hat q}{2}}
\frac{1}{2\cosh\frac{\hat p+s_1\hat q}{2}}
\frac{1}{2\cosh\frac{\hat p+s_2\hat q}{2}}\cdots
\frac{1}{2\cosh\frac{\hat p+s_n\hat q}{2}}.
\label{Adensity}
\end{align}
This reproduces the standard result of \cite{MP}.

For $\widehat A_{2n-1}$ quivers with alternating $B=\text{O}(2N+1)$ and $C=\text{USp}(2N)$ gauge groups,
\begin{align}
\backslash\!\!\backslash\!\!\!-\fbox{$B$}-\fbox{$C$}-\cdots-\fbox{$B$}-\fbox{$C$}-\!\!\!\backslash\!\!\backslash\;,
\end{align}
we obtain
\begin{align}
\hat\rho
=\frac{\hat\Pi_-}{2\cosh\frac{\hat p+s_0\hat q}{2}}\cdot
\frac{\hat\Pi_-}{2\cosh\frac{\hat p+s_1\hat q}{2}}\cdot
\frac{\hat\Pi_-}{2\cosh\frac{\hat p+s_2\hat q}{2}}\cdots
\frac{\hat\Pi_-}{2\cosh\frac{\hat p+s_{2n-1}\hat q}{2}},
\label{ab}
\end{align}
from the operator building blocks $\hat{\cal O}_{B-C}$ and $\hat{\cal O}_{C-B}$ constructed in \eqref{Ablock} and \eqref{AblockT}.
The chiral projection operators in \eqref{ab} can be combined into a single projection operator using the reflection property \eqref{transpose} and the evenness of the hyperbolic cosine,
\begin{align}
\hat\rho=\hat\rho\Big|_{\begin{subarray}{l}\text{unitary}\\n\to 2n-1\end{subarray}}\hat\Pi_-.
\label{piminus}
\end{align}
Thus, the density operator of the quiver with alternating $B$ and $C$ gauge groups is obtained simply by applying a chiral projection to the density operator of the corresponding unitary quiver \cite{H}, without introducing any additional factors of $\hat S$ or $\hat C$ defined in \eqref{SCextra}.
This is consistent with the fact that this configuration satisfies the balanced condition \eqref{balanced} for orthosymplectic gauge groups \cite{DHK}.

For $\widehat A_{2n-1}$ quivers with alternating $D=\text{O}(2N)$ and $C=\text{USp}(2N)$ gauge groups,
\begin{align}
\backslash\!\!\backslash\!\!\!-\fbox{$D$}-\fbox{$C$}-\cdots-\fbox{$D$}-\fbox{$C$}-\!\!\!\backslash\!\!\backslash\;,
\end{align}
we obtain
\begin{align}
\hat\rho
=\frac{1}{\hat S}\frac{\hat\Pi_-}{2\cosh\frac{\hat p+s_0\hat q}{2}}\hat C
\cdot
\hat S\frac{\hat\Pi_+}{2\cosh\frac{\hat p+s_1\hat q}{2}}\frac{1}{\hat C}
\cdot
\frac{1}{\hat S}\frac{\hat\Pi_-}{2\cosh\frac{\hat p+s_2\hat q}{2}}\hat C
\cdots
\hat S\frac{\hat\Pi_+}{2\cosh\frac{\hat p+s_{2n-1}\hat q}{2}}\frac{1}{\hat C}.
\label{ad}
\end{align}
Note that, among the equivalent expressions in \eqref{Ablock} and \eqref{AblockT}, we have chosen the forms of $\hat{\cal O}_{D-C}$ and $\hat{\cal O}_{C-D}$ that are most convenient for the following simplification.
Since $\hat S$ is odd and $\hat C$ is even under the reflection $\hat R$ \eqref{transpose}, they satisfy $\hat\Pi_\pm\hat S=\hat S\hat\Pi_\mp$ and $\hat\Pi_\pm\hat C=\hat C\hat\Pi_\pm$.
These relations will be used repeatedly in the following.

In \cite{MS1}, a useful identity for rearranging the additional factors of $\hat S$ and $\hat C$ was introduced,
\begin{align}
\frac{1}{\hat S\hat C}\frac{\hat\Pi_-}{2\cosh\frac{\hat p}{2}}\hat S\hat C
=-\frac{\hat\Pi_+}{2\cosh\frac{\hat p}{2}}\hat P,
\label{SCcancel}
\end{align}
where
\begin{align}
\hat P={\textstyle \hat I-|0\rangle\sqrt{k}\langle\!\langle 0|\cosh\frac{\hat q}{2k}},
\label{SCprojection}
\end{align}
is defined in terms of the coordinate and momentum eigenstates with zero eigenvalues, $|0\rangle=|{q=0}\rangle$ and $\langle\!\langle 0|=\langle\!\langle{p=0}|$.
The rank-one operator $\hat I-\hat P$ is itself a projection, as can be verified using $\langle\!\langle 0|\cosh\frac{\hat q}{2k}|0\rangle=1/\sqrt{k}$.
Consequently, its complement $\hat P$ is also a projection, satisfying $\hat P^2=\hat P$.
If we replace the complementary projection operator $\hat P$ by the identity operator $\hat I$, we obtain
\begin{align}
\frac{1}{\hat S\hat C}\frac{\hat\Pi_-}{2\cosh\frac{\hat p}{2}}\hat S\hat C
\simeq-\frac{\hat\Pi_+}{2\cosh\frac{\hat p}{2}}.
\end{align}
Note that the Fresnel factors $\overset{a}{\bullet}$ and the factors $\hat S$ and $\hat C$ are all functions of $\hat q$ and therefore commute with one another.
The simplified density operator obtained by neglecting the complementary projection operator $\hat P$ was used in \cite{MS1} as a starting point for a systematic study of the large-$N$ expansion.
Applying this simplification repeatedly before performing the shifts induced by the Fresnel factors, we find that, up to terms involving the complementary projection operators, the density operator reduces to
$\hat\rho\simeq(-1)^n\hat\rho\Big|_{\begin{subarray}{l}\text{unitary}\\n\to 2n-1\end{subarray}}\hat\Pi_+$.

As already pointed out in \cite{MS1}, an ambiguity arises in this computation even for the $\widehat A_1$ quiver.
One may wonder why, after cyclically rearranging the factors, we do not instead use $(\hat S\hat C)\big[\hat\Pi_+/(2\cosh\frac{\hat p}{2})\big](\hat S\hat C)^{-1}\simeq-\big[\hat\Pi_-/(2\cosh\frac{\hat p}{2})\big]$, which appears to lead to the opposite chiral projection $\hat\Pi_-$.
We do not have a definitive explanation for this ambiguity.
Nevertheless, we adopt the former manipulation, which leads to $\hat\Pi_+$, since this choice is consistent with the result of \cite{MN5}, as discussed below.
This agreement provides a consistency check, although it does not resolve the ambiguity in the operator manipulations.
A similar ambiguity arises in the manipulation of \eqref{ab}: by inserting $\hat I=(\hat S\hat C)(\hat S\hat C)^{-1}$ and rearranging the factors cyclically using the corresponding identities, we can also obtain the opposite chiral projection $\hat\Pi_+$.
We also encounter this ambiguity for the $\widehat D_n$ and $\widehat B_n$ quivers below.
So far, however, we have not encountered an analogous ambiguity in our constructions of the $\widehat C_n$ quivers.
A more complete understanding of the ambiguity in the choice of chiral projection is left for future work.

In \cite{MN5}, it was shown that the density operator of the $\widehat A_1$ quiver with gauge group $\text{O}(2N)\times\text{USp}(2N)$ is obtained by applying the chiral projection $\hat\Pi_+$ to that of the corresponding ABJM theory with unitary gauge group $\text{U}(N)\times\text{U}(N+1)$.
Studies of the Fermi gas formalism \cite{MP} indicate that the leading large-$N$ behavior is determined by the classical limit of the density operator of the theory without rank deformation. Furthermore, the analysis of its rank deformations in the open-string formalism \cite{MM} shows that the rank-deformed grand canonical partition function is expressed as the undeformed result multiplied by certain matrix elements of the same density operator.
These matrix elements contribute only at subleading order.

This suggests that the complementary projection operator $\hat P$ (as well as other projection operators arising from similar manipulations in \eqref{proj}) may encode contributions from fractional branes.
Such contributions are therefore expected to be subleading relative to those of the regular M2-branes in the large-$N$ limit.
For this reason, we propose to define a ``representative'' density operator by replacing the complementary projection operators, including $\hat P$ in \eqref{SCprojection}, with the identity operator $\hat I$.
We expect that this representative density operator captures the leading large-$N$ behavior and serves as a starting point for a systematic study of the large-$N$ expansion.
Our interpretation of the complementary projection operators as encoding fractional-brane contributions is further supported by the analysis in section \ref{fractional}, where we show, using the open-string formalism of the ABJM matrix model, that the effects of fractional branes can be expressed in terms of projection operators.

\section{$\widehat D_n$}\label{D}

In this section, we turn to the Fermi gas formalism for $\widehat D_n$ quivers.
The Fermi gas formalism for the matrix models associated with these quivers was developed in \cite{ADF,MN4,KuboN}, although the underlying structure was not made explicit in the original derivations.
Here, we rederive the formalism in a way that clarifies the mechanism behind these results and facilitates its application to other quivers.
In particular, our rederivation reveals the underlying pfaffian structure from the outset, leading to a pfaffian-determinant-pfaffian structure in which pfaffians appear at the two ends and determinants in between.

To the best of our knowledge, the density operators for $\widehat D_n$ quivers with orthosymplectic gauge groups have not been constructed in the literature.
Unlike the previous case of $\widehat A_n$ quivers, the additional operators introduced in \eqref{SCextra} appear in a more complicated manner.
For this reason, in studying the representative density operators, we need to derive more elementary identities than the original one \eqref{SCcancel}, as presented in \eqref{proj}, so that they can be applied to various configurations.

Let us start with unitary gauge groups.
The matrix model for the $\widehat D_n$ quiver is given by
\begin{align}
&Z(N)=\int\frac{D^N\mu}{N!}\frac{D^N\bar\mu}{N!}
\frac{D^{2N}\kappa}{(2N)!}\cdots\frac{D^{2N}\lambda}{(2N)!}
\frac{D^N\nu}{N!}\frac{D^N\bar\nu}{N!}\nonumber\\
&\quad\times\frac{
\big[V_+^{(N)}(\mu)\big]^2
\big[V_+^{(N)}(\bar\mu)\big]^2
\big[V_+^{(2N)}(\kappa)\big]^2\cdots
\big[V_+^{(2N)}(\lambda)\big]^2
\big[V_+^{(N)}(\nu)\big]^2
\big[V_+^{(N)}(\bar\nu)\big]^2}{
H_+^{(N,2N)}(\mu,\kappa)
H_+^{(N,2N)}(\bar\mu,\kappa)\cdots
H_+^{(2N,N)}(\lambda,\nu)
H_+^{(2N,N)}(\lambda,\bar\nu)},
\end{align}
where the various factors are defined in \eqref{VH}.
The integration measures are
\begin{align}
\begin{array}{l}
\displaystyle
D\mu_i=\frac{d\mu_i}{2\pi}e^{\frac{ik_\mu}{4\pi}\mu_i^2},\\[6pt]
\displaystyle
D\bar\mu_i=\frac{d\bar\mu_i}{2\pi}e^{\frac{ik_{\bar\mu}}{4\pi}\bar\mu_i^2},
\end{array}\;\;
D\kappa_I=\frac{d\kappa_I}{2\pi}e^{\frac{ik_\kappa}{4\pi}\kappa_I^2},\;\;
\cdots,\;\;
D\lambda_I=\frac{d\lambda_I}{2\pi}e^{\frac{ik_\lambda}{4\pi}\lambda_I^2},\;\;
\begin{array}{l}
\displaystyle
D\nu_i=\frac{d\nu_i}{2\pi}e^{\frac{ik_\nu}{4\pi}\nu_i^2},\\[6pt]
\displaystyle
D\bar\nu_i=\frac{d\bar\nu_i}{2\pi}e^{\frac{ik_{\bar\nu}}{4\pi}\bar\nu_i^2},
\end{array}
\label{Dint}
\end{align}
and the levels satisfy the constraint $k_\mu+k_{\bar\mu}+2k_\kappa+\cdots+2k_\lambda+k_\nu+k_{\bar\nu}=0$.

The first step in constructing the Fermi gas formalism is to rewrite the products in the integrand as determinants.
The middle factor is precisely the same determinant as that appearing for the $\widehat A_n$ quivers in \eqref{Adet}, with $N$ replaced by $2N$ and the indices $(i,j)$ correspondingly replaced by $(I,J)$:
\begin{align}
\cdots-\fbox{$A$}-\fbox{$A$}-\cdots\;
=\frac{V_+^{(2N)}(\mu)V_+^{(2N)}(\nu)}{H_+^{(2N,2N)}(\mu,\nu)}
=\det_{2N\times 2N}
\Big(\frac{1}{2\cosh\frac{\mu_I-\nu_J}{2}}\Big),
\end{align}
with $A=\text{U}(2N)$.
Our main concern is therefore the two branching ends.
In \cite{ADF,MN4}, it was shown that, upon introducing the collective variables $\widetilde\mu_J$ and $\widetilde\nu_J$ 
\begin{align}
\widetilde\mu_J=\begin{cases}\mu_J,&1\le J\le N,\\\bar\mu_{J-N},&1\le J-N\le N,\end{cases}\quad
\widetilde\nu_J=\begin{cases}\nu_J,&1\le J\le N,\\\bar\nu_{J-N},&1\le J-N\le N,\end{cases}
\label{Dtildemunu}
\end{align}
the terminal factors can be expressed as
\begin{align}
&\cdots-\fbox{$A$}
\begin{matrix}\rotatebox[origin=c]{30}{$-$}\fbox{$A$}\\[6pt]\rotatebox[origin=c]{-30}{$-$}\fbox{$A$}\end{matrix}\;
=\frac{\big[V_+^{(2N)}(\lambda)\big]\big[V_+^{(N)}(\nu)\big]^2
\big[V_+^{(N)}(\bar\nu)\big]^2}
{H_+^{(2N,N)}(\lambda,\nu)
H_+^{(2N,N)}(\lambda,\bar\nu)}
\nonumber\\
&\qquad
=\frac{V_+^{(2N)}(\lambda)V_+^{(2N)}(\widetilde\nu)}
{H_+^{(2N,2N)}(\lambda,\widetilde\nu)}
\frac{\prod_{i<j}^N(2\sinh\frac{\nu_i-\nu_j}{2})\prod_{i<j}^N(2\sinh\frac{\bar\nu_i-\bar\nu_j}{2})}{\prod_{i=1}^N\prod_{j=1}^N(2\sinh\frac{\nu_i-\bar\nu_j}{2})}
\nonumber\\
&\qquad
=(-1)^{\frac{1}{2}N(N-1)}
\det_{2N\times 2N}\Big(\frac{1}{2\cosh\frac{\lambda_I-\widetilde\nu_J}{2}}\Big)
\det_{N\times N}\Big(\frac{1}{2\sinh\frac{\nu_i-\bar\nu_j}{2}}\Big),
\end{align}
where $A$ denotes $\text{U}(2N)$ or $\text{U}(N)$, depending on the mark on the corresponding node in the quiver.
For the second determinant, we apply the Cauchy determinant formula \eqref{Cauchy} with $x_i=e^{\nu_i}$ and $y_j=-e^{\bar\nu_j}$.
After rescaling the integration variables by $1/k$, we identify the building-block operators,
\begin{align}
\hat{\cal O}_{A-A}=\frac{1}{2\cosh\frac{\hat p}{2}},\quad
\hat{\cal O}_{A<\begin{subarray}{l}A\\A\end{subarray}}
=\frac{1}{2\cosh\frac{\hat p}{2}},\quad
\hat{\cal O}_{\begin{subarray}{l}A\\A\end{subarray}}
=\frac{\tanh\frac{\hat p}{2}}{2i},
\label{Dblockunitary}
\end{align}
for
\begin{align}
\cdots-\fbox{$A$}-\fbox{$A$}-\cdots\;
&\to\det_{2N\times 2N}\langle\mu_I|\hat{\cal O}_{A-A}|\nu_J\rangle,
\nonumber\\
\cdots-\fbox{$A$}
\begin{matrix}\rotatebox[origin=c]{30}{$-$}\fbox{$A$}\\[6pt]\rotatebox[origin=c]{-30}{$-$}\fbox{$A$}\end{matrix}\;
&\to(-1)^{\frac{1}{2}N(N-1)}
\det_{2N\times 2N}\langle\lambda_I|\hat{\cal O}_{A<\begin{subarray}{l}A\\A\end{subarray}}|\widetilde\nu_J\rangle
\det_{N\times N}\langle\nu_i|\hat{\cal O}_{\begin{subarray}{l}A\\A\end{subarray}}|\bar\nu_j\rangle.
\end{align}
These operators are expressed in terms of the momentum operator $\hat p$, which is subsequently shifted by the Fresnel factors $\overset{a}{\bullet}$ according to \eqref{Fresnelshift}.

The operator formalism described here applies to orthosymplectic gauge groups as well.
For orthosymplectic gauge groups, the matrix model is obtained by replacing $V_+$ and $H_+$ in \eqref{VH} with $V_\pm$ and $H_\pm$, respectively, as defined in \eqref{VHpm}.
In addition to the common diagonal factor involving a power of $2$, the gauge-group-dependent diagonal factors listed in table \ref{vectorhyper} arise.
We leave these additional factors aside for the moment and take them into account later.
The middle determinant then becomes
\begin{align}
\cdots-\fbox{\phantom{$A$}}-\fbox{\phantom{$A$}}-\cdots\;
=\frac{V_\pm^{(2N)}(\mu)V_\pm^{(2N)}(\nu)}{2^{2N}H_\pm^{(2N,2N)}(\mu,\nu)}
=\det_{2N\times 2N}\Big(\frac{1}{2(2\cosh\mu_I+2\cosh\nu_J)}\Big),
\end{align}
while the terminal factors take the form
\begin{align}
&\cdots-\fbox{\phantom{$A$}}
\begin{matrix}\rotatebox[origin=c]{30}{$-$}\fbox{\phantom{$A$}}\\[6pt]\rotatebox[origin=c]{-30}{$-$}\fbox{\phantom{$A$}}\end{matrix}\;
=\frac{\big[V_\pm^{(2N)}(\lambda)\big]\big[V_\pm^{(N)}(\nu)\big]^2\big[V_\pm^{(N)}(\bar\nu)\big]^2}{2^{3N}H_\pm^{(2N,N)}(\lambda,\nu)H_\pm^{(2N,N)}(\lambda,\bar\nu)}
\nonumber\\
&\qquad=(-1)^{\frac{1}{2}N(N-1)}
\det_{2N\times 2N}
\Big(\frac{1}{2(2\cosh\lambda_I+2\cosh\widetilde\nu_J)}\Big)
\det_{N\times N}
\Big(\frac{1}{2(2\cosh\nu_i-2\cosh\bar\nu_j)}\Big).
\end{align}
In brane constructions of gauge theories, orthogonal and symplectic gauge groups typically appear alternately.
Since there are many possible combinations of $D$, $B$ and $C$ gauge groups, we collect the corresponding building blocks in \eqref{Dblock}, incorporating the diagonal factors listed in table \ref{vectorhyper} and expressing the resulting factors in operator form $\hat{\cal O}_{X<\begin{subarray}{l}Y\\Z\end{subarray}}$ and $\hat{\cal O}_{\begin{subarray}{l}Y\\Z\end{subarray}}$.

To summarize, the partition function can be written schematically as
\begin{align}
&Z(N)=\int\frac{D^N\mu}{N!}\frac{D^N\bar\mu}{N!}
\frac{D^{2N}\kappa}{(2N)!}\cdots\frac{D^{2N}\lambda}{(2N)!}
\frac{D^N\nu}{N!}\frac{D^N\bar\nu}{N!}\nonumber\\
&\quad\times
\det_{N\times N}M(\mu,\bar\mu)
\det_{2N\times 2N}\widetilde K(\widetilde\mu,\kappa)\cdots
\det_{2N\times 2N}\widetilde L(\lambda,\widetilde\nu)
\det_{N\times N}N(\nu,\bar\nu),
\label{Ddet}
\end{align}
with the integration measure given in \eqref{Dint}.
Since $\widetilde\mu$ and $\widetilde\nu$ are formal combinations of the two sets of variables $(\mu,\bar\mu)$ and $(\nu,\bar\nu)$, as defined in \eqref{Dtildemunu}, the matrices $\widetilde K(\widetilde\mu,\kappa)$, $\widetilde L(\lambda,\widetilde\nu)$ (and those in-between) have twice the dimension, combining the two sets of variables,
\begin{align}
\widetilde K(\widetilde\mu,\kappa)=\begin{pmatrix}K(\mu,\kappa)\\K(\bar\mu,\kappa)\end{pmatrix},\quad
\widetilde L(\lambda,\widetilde\nu)=\begin{pmatrix}L(\lambda,\nu)&L(\lambda,\bar\nu)\end{pmatrix}.
\label{KLtilde}
\end{align}

The matrix model was studied in \cite{ADF,MN4}.
In \cite{MN4}, it was shown that the grand canonical partition function defined in \eqref{grandpf} is given by the square root of a Fredholm determinant,
\begin{align}
\Xi(\kappa)=\sqrt{\Det(1+\kappa\rho)},
\end{align}
for the $\widehat D_n$ quivers, where the integral kernel takes the compact form
\begin{align}
\rho=-\widetilde M\widetilde K\cdots\widetilde L\widetilde N\widetilde L^\text{T}\cdots\widetilde K^\text{T},
\label{Ddensity}
\end{align}
or, more explicitly
\begin{align}
\rho=-\widetilde M(\widetilde\mu)\widetilde K(\widetilde\mu,\kappa)\cdots\widetilde L(\lambda,\widetilde\nu)\widetilde N(\widetilde\nu)\widetilde L^\text{T}(\widetilde\nu,\lambda)\cdots\widetilde K^\text{T}(\kappa,\widetilde\mu),
\label{Ddensitykernel}
\end{align}
where products are understood as integrations over the common variables.
In addition to the matrices $\widetilde K(\widetilde\mu,\kappa)$ and $\widetilde L(\lambda,\widetilde\nu)$ in \eqref{KLtilde}, we introduce the matrices $\widetilde M(\widetilde\mu)$ and $\widetilde N(\widetilde\nu)$,
\begin{align}
\widetilde M(\widetilde\mu)=\begin{pmatrix}0&M(\mu,\bar\mu)\\M(\bar\mu,\mu)&0\end{pmatrix},\quad
\widetilde N(\widetilde\nu)=\begin{pmatrix}0&N(\nu,\bar\nu)\\N(\bar\nu,\nu)&0\end{pmatrix},
\label{MNtilde}
\end{align}
where $M(\bar\mu,\mu)$ and $N(\bar\nu,\nu)$ are defined by $M(\bar\mu,\mu)=-M(\mu,\bar\mu)^\text{T}$ and $N(\bar\nu,\nu)=-N(\nu,\bar\nu)^\text{T}$, so that the doubled matrices $\widetilde M(\widetilde\mu)$ and $\widetilde N(\widetilde\nu)$ are antisymmetric.
Since these matrices are antisymmetric and enter the expressions through pfaffians, it is natural to treat their two sets of indices on an equal footing.

The ordering of the row and column indices in the branching matrices is important for identifying the corresponding operators.
At the right end of the quiver, the matrix $\widetilde L(\lambda,\widetilde\nu)$ in \eqref{Ddensitykernel} is defined by the matrix elements of $\hat{\cal O}_{X<\begin{subarray}{l}Y\\Z\end{subarray}}$ given in appendix \ref{DOSp}.
At the left end, on the other hand, the branched variables $\widetilde\mu$ label the row index of $\widetilde K(\widetilde\mu,\kappa)$, while the intermediate variables $\kappa$ label its column index.
Consequently, $\widetilde K(\widetilde\mu,\kappa)$ corresponds to the transposed operator $\big(\hat{\cal O}_{X<\begin{subarray}{l}Y\\Z\end{subarray}}\big)^\text{T}$, whereas its transpose $\widetilde K^\text{T}(\kappa,\widetilde\mu)$ corresponds to $\hat{\cal O}_{X<\begin{subarray}{l}Y\\Z\end{subarray}}$.
By contrast, both $\widetilde M(\widetilde\mu)$ and $\widetilde N(\widetilde\nu)$ have off-diagonal blocks corresponding to $\hat{\cal O}_{\begin{subarray}{l}Y\\Z\end{subarray}}$ and $\hat{\cal O}_{\begin{subarray}{l}Z\\Y\end{subarray}}$, which are related by $\hat{\cal O}_{\begin{subarray}{l}Z\\Y\end{subarray}}
=-\big(\hat{\cal O}_{\begin{subarray}{l}Y\\Z\end{subarray}}\big)^\text{T}$.
Both off-diagonal blocks contribute through matrix multiplication.

We note that, in the original derivation of \cite{MN4}, the doubled antisymmetric matrices $\widetilde M$, $\widetilde N$ emerge only after a lengthy calculation involving repeated applications of the bordered version of the Andr\'eief identity \eqref{Andreief} and elementary matrix operations.
In contrast, here, we rederive the same result in a different way, using a formulation that exploits the antisymmetric matrices $\widetilde M$ and $\widetilde N$ explicitly at the outset and is better suited to the subsequent analysis of affine $\widehat B_n$ and $\widehat C_n$ quivers.
In our rederivation, we first rewrite the determinants as pfaffians,
\begin{align}
\det_{N\times N}M(\mu,\bar\mu)=(-1)^{\frac{1}{2}N(N-1)}\underset{2N}{\pf}\widetilde M(\widetilde\mu),
\quad
\det_{N\times N}N(\nu,\bar\nu)=(-1)^{\frac{1}{2}N(N-1)}\underset{2N}{\pf}\widetilde N(\widetilde\nu).
\end{align}
With this rewriting, the matrix model \eqref{Ddet} becomes
\begin{align}
&Z(N)=\int\frac{D^N\mu}{N!}\frac{D^N\bar\mu}{N!}
\frac{D^{2N}\kappa}{(2N)!}\cdots\frac{D^{2N}\lambda}{(2N)!}
\frac{D^N\nu}{N!}\frac{D^N\bar\nu}{N!}\nonumber\\
&\quad\times
\underset{2N}{\pf}\widetilde M({\widetilde\mu})
\det_{2N\times 2N}\widetilde K({\widetilde\mu,\kappa})\cdots
\det_{2N\times 2N}\widetilde L({\lambda,\widetilde\nu})
\underset{2N}{\pf}\widetilde N({\widetilde\nu}).
\label{Dpfdetpf}
\end{align}
In other words, the pfaffians appear at the two ends of the expression, with determinants in between, giving rise to the pfaffian-determinant-pfaffian structure that we will preserve throughout the subsequent calculations.

A key ingredient is the original de Bruijn identity \eqref{deBruijn} and its block version \eqref{blockdeBruijn}, which allow pfaffians to retain their form when combined with determinants.
Just as the determinants in the $\widehat A_n$ quivers can be combined in different orders using Andr\'eief identity, the pfaffians and determinants here can also be combined in different orders using the corresponding identities.
Depending on the order in which we apply these identities, we can rewrite the matrix model in any of the forms,
\begin{align}
Z(N)&=\int\frac{D^N\mu}{N!}\frac{D^N\bar\mu}{N!}
\underset{2N}{\pf}(\widetilde M)({\widetilde\mu})
\underset{2N}{\pf}(\widetilde K\cdots\widetilde L\widetilde N\widetilde L^\text{T}\cdots\widetilde K^\text{T})({\widetilde\mu})
\nonumber\\
&=\int\frac{D^{2N}\kappa}{(2N)!}
\underset{2N}{\pf}(\widetilde K^\text{T}\widetilde M\widetilde K)(\kappa)
\underset{2N}{\pf}(\cdots\widetilde L\widetilde N\widetilde L^\text{T}\cdots)(\kappa)
\nonumber\\
&=\cdots\nonumber\\
&=\int\frac{D^N\nu}{N!}\frac{D^N\bar\nu}{N!}
\underset{2N}{\pf}(\widetilde L^\text{T}\cdots\widetilde K^\text{T}\widetilde M\widetilde K\cdots\widetilde L)({\widetilde\nu})
\underset{2N}{\pf}(\widetilde N)({\widetilde\nu}).
\end{align}
We can then use either the original pfaffian-pfaffian identity \eqref{pfpf} or its block version \eqref{blockpfpf} to combine the two pfaffian factors into the desired Fredholm determinant, with the density operator given by \eqref{Ddensity}.
In contrast to the derivation in \cite{MN4}, our computation preserves the pfaffian-determinant-pfaffian structure systematically at every stage.

To illustrate the resulting density operators, consider the $\widehat D_5$ quiver with the levels \eqref{Dnlevel},
\begin{align}
\begin{array}{l}
k_1=k(s_1-s_2),\\
k_0=k(-s_1-s_2),
\end{array}\quad
k_2=k(s_2-s_3),\quad
k_3=k(s_3-s_4),\quad
\begin{array}{l}
k_4=k(s_4-s_5),\\
k_5=k(s_4+s_5).
\end{array}
\label{Dlevel}
\end{align}
For unitary gauge groups considered in \cite{MN4}, the quiver
\begin{align}
&\begin{matrix}\fbox{$A$}\rotatebox[origin=c]{-30}{$-$}\\[6pt]\fbox{$A$}\rotatebox[origin=c]{30}{$-$}\end{matrix}
\fbox{$A$}-\fbox{$A$}
\begin{matrix}\rotatebox[origin=c]{30}{$-$}\fbox{$A$}\\[6pt]\rotatebox[origin=c]{-30}{$-$}\fbox{$A$}\end{matrix}
\end{align}
gives the density operator \eqref{Ddensity} in the form
\begin{align}
\hat\rho\big|_\text{unitary}
&=-\hat{\cal O}_{\begin{subarray}{l}A\\A\end{subarray}}
\hat{\cal O}_{A<\begin{subarray}{l}A\\A\end{subarray}}^\text{T}
\hat{\cal O}_{A-A}
\hat{\cal O}_{A<\begin{subarray}{l}A\\A\end{subarray}}
\hat{\cal O}_{\begin{subarray}{l}A\\A\end{subarray}}
\hat{\cal O}_{A<\begin{subarray}{l}A\\A\end{subarray}}^\text{T}
\hat{\cal O}_{A-A}
\hat{\cal O}_{A<\begin{subarray}{l}A\\A\end{subarray}}
\nonumber\\
&=-\bigg[\overset{0}{\bullet}
\frac{\tanh\frac{\hat p}{2}}{2i}\overset{1}{\bullet}
+\overset{1}{\bullet}
\frac{\tanh\frac{\hat p}{2}}{2i}\overset{0}{\bullet}\bigg]
\frac{1}{2\cosh\frac{\hat p}{2}}\overset{2}{\bullet}
\frac{1}{2\cosh\frac{\hat p}{2}}\overset{3}{\bullet}
\frac{1}{2\cosh\frac{\hat p}{2}}\nonumber\\
&\qquad\times
\bigg[\overset{4}{\bullet}
\frac{\tanh\frac{\hat p}{2}}{2i}\overset{5}{\bullet}
+\overset{5}{\bullet}
\frac{\tanh\frac{\hat p}{2}}{2i}\overset{4}{\bullet}\bigg]
\frac{1}{2\cosh\frac{\hat p}{2}}\overset{3}{\bullet}
\frac{1}{2\cosh\frac{\hat p}{2}}\overset{2}{\bullet}
\frac{1}{2\cosh\frac{\hat p}{2}},
\end{align}
where $\overset{a}{\bullet}$ denotes the Fresnel factor defined in \eqref{fresnel}.
Note that the two nonvanishing blocks of $\widetilde M$ or $\widetilde N$, namely $M(\mu,\bar\mu)$ and $M(\bar\mu,\mu)$ or $N(\nu,\bar\nu)$ and $N(\bar\nu,\nu)$, have identical operator expressions $\tanh\frac{\hat p}{2}/(2i)$.
Both blocks contribute to the density operator through the
two possible paths in the contraction of block indices at
each branching node.

Substituting the parametrization of the levels \eqref{Dlevel} into the Fresnel factor $\overset{a}{\bullet}$, we obtain the simplified density operator
\begin{align}
&\hat\rho\big|_\text{unitary}
=\bigg[\frac{\tanh\frac{\hat p+s_1\hat q}{2}}{2}
+\frac{\tanh\frac{\hat p-s_1\hat q}{2}}{2}\bigg]
\frac{1}{2\cosh\frac{\hat p+s_2\hat q}{2}}
\frac{1}{2\cosh\frac{\hat p+s_3\hat q}{2}}
\frac{1}{2\cosh\frac{\hat p+s_4\hat q}{2}}\nonumber\\
&\qquad\qquad\times
\bigg[\frac{\tanh\frac{\hat p+s_5\hat q}{2}}{2}
+\frac{\tanh\frac{\hat p-s_5\hat q}{2}}{2}\bigg]
\frac{1}{2\cosh\frac{\hat p-s_4\hat q}{2}}
\frac{1}{2\cosh\frac{\hat p-s_3\hat q}{2}}
\frac{1}{2\cosh\frac{\hat p-s_2\hat q}{2}}.
\end{align}
The Fresnel factors in the parametrization of \eqref{Dlevel} act at the left and right endpoints, through conjugations by $e^{\pm\frac{is_1}{4\pi k}\hat q^2}$ and $e^{\pm\frac{is_5}{4\pi k}\hat q^2}$, respectively.
The two nodes in each of the pairs $(\overset{0}{\bullet},\overset{1}{\bullet})$ and $(\overset{4}{\bullet},\overset{5}{\bullet})$ contribute with opposite signs, so both conjugations must be
taken into account.
Along the return path, the Chern-Simons levels appear in the reverse order.
For example, while the forward path involves $k_2=k(s_2-s_3)$ followed by $k_3=k(s_3-s_4)$, the return path involves $k_3=k(-s_4+s_3)$ followed by $k_2=k(-s_3+s_2)$.
Consequently, the conjugations at the intermediate nodes are performed with the opposite signs, resulting in opposite momentum shifts in the corresponding hyperbolic cosine factors along the return path.

In the classical limit, using the identity
\begin{align}
\frac{\tanh\frac{p+sq}{2}+\tanh\frac{p-sq}{2}}{2}
=\frac{2\sinh p}{(2\cosh\frac{p+sq}{2})(2\cosh\frac{p-sq}{2})},
\end{align}
we can express the density function as
\begin{align}
\rho\big|_\text{unitary}
=\frac{(2\sinh p)^2}{\prod_{a=1}^5(2\cosh\frac{p+s_aq}{2})(2\cosh\frac{p-s_aq}{2})},
\end{align}
which is manifestly invariant under the Weyl group of type $D_5$.

For orthosymplectic gauge groups, orthogonal and symplectic gauge groups must alternate.
Consider the quiver
\begin{align}
&\begin{matrix}\fbox{$D$}\rotatebox[origin=c]{-30}{$-$}\\[6pt]\fbox{$D$}\rotatebox[origin=c]{30}{$-$}\end{matrix}
\fbox{$C$}-\fbox{$D$}
\begin{matrix}\rotatebox[origin=c]{30}{$-$}\fbox{$C$}\\[6pt]\rotatebox[origin=c]{-30}{$-$}\fbox{$C$}\end{matrix}\;.
\end{align}
The density operator
$\hat\rho=-\hat{\cal O}_{\begin{subarray}{l}D\\D\end{subarray}}
\hat{\cal O}_{C<\begin{subarray}{l}D\\D\end{subarray}}^\text{T}
\hat{\cal O}_{C-D}
\hat{\cal O}_{D<\begin{subarray}{l}C\\C\end{subarray}}
\hat{\cal O}_{\begin{subarray}{l}C\\C\end{subarray}}
\hat{\cal O}_{D<\begin{subarray}{l}C\\C\end{subarray}}^\text{T}
\hat{\cal O}_{D-C}
\hat{\cal O}_{C<\begin{subarray}{l}D\\D\end{subarray}}$ \eqref{Ddensity} can be constructed from the building-block operators in \eqref{Dblock}.
Since these building-block operators admit multiple expressions, we can choose among the forms listed in
\begin{align}
&-\!
\begin{bmatrix}
\frac{1}{\hat C}\frac{\tanh\frac{\hat p}{2}}{2i}\hat\Pi_-\frac{1}{\hat S}\\
\frac{1}{\hat S}\frac{\tanh\frac{\hat p}{2}}{2i}\hat\Pi_+\frac{1}{\hat C}
\end{bmatrix}\!
\begin{bmatrix}
\frac{1}{\hat C}\frac{\hat\Pi_+}{2\cosh\frac{\hat p}{2}}\hat S\\
\frac{1}{\hat S}\frac{\hat\Pi_-}{2\cosh\frac{\hat p}{2}}\hat C\\
\end{bmatrix}\!
\begin{bmatrix}
\hat C\frac{\hat\Pi_-}{2\cosh\frac{\hat p}{2}}\frac{1}{\hat S}\\
\hat S\frac{\hat\Pi_+}{2\cosh\frac{\hat p}{2}}\frac{1}{\hat C}
\end{bmatrix}\!
\begin{bmatrix}
\frac{1}{\hat C}\frac{\hat\Pi_+}{2\cosh\frac{\hat p}{2}}\hat S\\
\frac{1}{\hat S}\frac{\hat\Pi_-}{2\cosh\frac{\hat p}{2}}\hat C\\
\end{bmatrix}\nonumber\\
&\;\;\;\times\!\begin{bmatrix}
\hat C\frac{\tanh\frac{\hat p}{2}}{2i}\hat\Pi_+\hat S\\
\hat S\frac{\tanh\frac{\hat p}{2}}{2i}\hat\Pi_-\hat C
\end{bmatrix}\!
\begin{bmatrix}
\hat C\frac{\hat\Pi_-}{2\cosh\frac{\hat p}{2}}\frac{1}{\hat S}\\
\hat S\frac{\hat\Pi_+}{2\cosh\frac{\hat p}{2}}\frac{1}{\hat C}
\end{bmatrix}\!
\begin{bmatrix}
\frac{1}{\hat C}\frac{\hat\Pi_+}{2\cosh\frac{\hat p}{2}}\hat S\\
\frac{1}{\hat S}\frac{\hat\Pi_-}{2\cosh\frac{\hat p}{2}}\hat C\\
\end{bmatrix}\!
\begin{bmatrix}
\hat C\frac{\hat\Pi_-}{2\cosh\frac{\hat p}{2}}\frac{1}{\hat S}\\
\hat S\frac{\hat\Pi_+}{2\cosh\frac{\hat p}{2}}\frac{1}{\hat C}
\end{bmatrix},
\label{sqbracket}
\end{align}
where each square bracket gives two equivalent expressions for the corresponding building-block operator.
Then, the density operator can be constructed using either of the two expressions
\begin{align}
\hat\rho&=-\bigg[\overset{0}{\bullet}
\frac{1}{\hat C}\frac{\tanh\frac{\hat p}{2}}{2i}\hat\Pi_-\frac{1}{\hat S}
\overset{1}{\bullet}+\overset{1}{\bullet}
\frac{1}{\hat C}\frac{\tanh\frac{\hat p}{2}}{2i}\hat\Pi_-\frac{1}{\hat S}
\overset{0}{\bullet}\bigg]
\frac{1}{\hat C}\frac{\hat\Pi_+}{2\cosh\frac{\hat p}{2}}\hat S
\overset{2}{\bullet}
\hat C\frac{\hat\Pi_-}{2\cosh\frac{\hat p}{2}}\frac{1}{\hat S}
\overset{3}{\bullet}
\frac{1}{\hat C}\frac{\hat\Pi_+}{2\cosh\frac{\hat p}{2}}\hat S
\nonumber\\
&\;\times
\bigg[\overset{4}{\bullet}
\hat C\frac{\tanh\frac{\hat p}{2}}{2i}\hat\Pi_+\hat S
\overset{5}{\bullet}+\overset{5}{\bullet}
\hat C\frac{\tanh\frac{\hat p}{2}}{2i}\hat\Pi_+\hat S
\overset{4}{\bullet}\bigg]
\hat C\frac{\hat\Pi_-}{2\cosh\frac{\hat p}{2}}\frac{1}{\hat S}
\overset{3}{\bullet}
\frac{1}{\hat C}\frac{\hat\Pi_+}{2\cosh\frac{\hat p}{2}}\hat S
\overset{2}{\bullet}
\hat C\frac{\hat\Pi_-}{2\cosh\frac{\hat p}{2}}\frac{1}{\hat S},
\label{DCDC+}\\
\hat\rho&=-\bigg[\overset{0}{\bullet}
\frac{1}{\hat S}\frac{\tanh\frac{\hat p}{2}}{2i}\hat\Pi_+\frac{1}{\hat C}
\overset{1}{\bullet}+\overset{1}{\bullet}
\frac{1}{\hat S}\frac{\tanh\frac{\hat p}{2}}{2i}\hat\Pi_+\frac{1}{\hat C}
\overset{0}{\bullet}\bigg]
\frac{1}{\hat S}\frac{\hat\Pi_-}{2\cosh\frac{\hat p}{2}}\hat C
\overset{2}{\bullet}
\hat S\frac{\hat\Pi_+}{2\cosh\frac{\hat p}{2}}\frac{1}{\hat C}
\overset{3}{\bullet}
\frac{1}{\hat S}\frac{\hat\Pi_-}{2\cosh\frac{\hat p}{2}}\hat C
\nonumber\\
&\;\times
\bigg[\overset{4}{\bullet}
\hat S\frac{\tanh\frac{\hat p}{2}}{2i}\hat\Pi_-\hat C
\overset{5}{\bullet}+\overset{5}{\bullet}
\hat S\frac{\tanh\frac{\hat p}{2}}{2i}\hat\Pi_-\hat C
\overset{4}{\bullet}\bigg]
\hat S\frac{\hat\Pi_+}{2\cosh\frac{\hat p}{2}}\frac{1}{\hat C}
\overset{3}{\bullet}
\frac{1}{\hat S}\frac{\hat\Pi_-}{2\cosh\frac{\hat p}{2}}\hat C
\overset{2}{\bullet}
\hat S\frac{\hat\Pi_+}{2\cosh\frac{\hat p}{2}}\frac{1}{\hat C},
\label{DCDC-}
\end{align}
or a combination of them.
For convenience in the later construction of representative density operators, however, we consistently choose either the upper or the lower expression throughout the product in each square bracket in \eqref{sqbracket}.

At the end of the previous section, we introduced the notion of a representative density operator by setting aside contributions from the complementary projection operators, which are expected to encode fractional-brane effects and to be irrelevant to the leading large-$N$ behavior.
We now apply the same analysis to derive representative density operators for these quivers.
For this purpose, we use the additional identities in \eqref{proj}, or more efficiently \eqref{efficientproj}, to rearrange the factors of $\hat S$ and $\hat C$ iteratively, omitting the complementary projection-operator contributions.
Throughout this computation, we avoid moving factors of $\hat S$ or $\hat C$ across $\tanh\frac{\hat p}{2}/(2i)$, since moving an isolated factor of $\hat S$ or $\hat C$ across $\tanh\frac{\hat p}{2}/(2i)$ would transform $\tanh\frac{\hat p}{2}$ into $\coth\frac{\hat p}{2}$.
We then apply the identities in \eqref{efficientproj}, conjugated by $\hat S\hat C$ or $(\hat S\hat C)^{-1}$, to eliminate the additional coordinate operators $\hat S$ and $\hat C$ iteratively while preserving the factor $(2\cosh\frac{\hat p}{2})^{-1}$, with an additional minus sign at each step.
We then obtain $\hat\rho\simeq\hat\rho\big|_\text{unitary}\hat\Pi_\pm$, with the choice of chiral projection depending on whether we use \eqref{DCDC+} or \eqref{DCDC-}.
Thus, the representative density operator is obtained by applying the chiral projections $\hat\Pi_\pm$ to the unitary result.
As in the $\widehat A_1$ case discussed above, the choice of chiral projection $\hat\Pi_\pm$ remains ambiguous.

Similarly, consider
\begin{align}
&\begin{matrix}\fbox{$B$}\rotatebox[origin=c]{-30}{$-$}\\[6pt]\fbox{$B$}\rotatebox[origin=c]{30}{$-$}\end{matrix}
\fbox{$C$}-\fbox{$D$}
\begin{matrix}\rotatebox[origin=c]{30}{$-$}\fbox{$C$}\\[6pt]\rotatebox[origin=c]{-30}{$-$}\fbox{$C$}\end{matrix}\;,
\end{align}
for which the density operator
$\hat\rho=-\hat{\cal O}_{\begin{subarray}{l}B\\B\end{subarray}}
\hat{\cal O}_{C<\begin{subarray}{l}B\\B\end{subarray}}^\text{T}
\hat{\cal O}_{C-D}
\hat{\cal O}_{D<\begin{subarray}{l}C\\C\end{subarray}}
\hat{\cal O}_{\begin{subarray}{l}C\\C\end{subarray}}
\hat{\cal O}_{D<\begin{subarray}{l}C\\C\end{subarray}}^\text{T}
\hat{\cal O}_{D-C}
\hat{\cal O}_{C<\begin{subarray}{l}B\\B\end{subarray}}$
\eqref{Ddensity} is
\begin{align}
&\hat\rho=-\bigg[\overset{0}{\bullet}
\frac{\hat S}{\hat C}\frac{\tanh\frac{\hat p}{2}}{2i}\hat\Pi_-
\overset{1}{\bullet}+\overset{1}{\bullet}
\frac{\hat S}{\hat C}\frac{\tanh\frac{\hat p}{2}}{2i}\hat\Pi_-
\overset{0}{\bullet}\bigg]
\frac{\hat\Pi_-}{2\cosh\frac{\hat p}{2}}\frac{1}{\hat C}
\overset{2}{\bullet}
\hat C\frac{\hat\Pi_-}{2\cosh\frac{\hat p}{2}}\frac{1}{\hat S}
\overset{3}{\bullet}
\frac{1}{\hat C}\frac{\hat\Pi_+}{2\cosh\frac{\hat p}{2}}\hat S
\nonumber\\
&\;\;\;\times
\bigg[\overset{4}{\bullet}
\hat C\frac{\tanh\frac{\hat p}{2}}{2i}\hat\Pi_+\hat S
\overset{5}{\bullet}+\overset{5}{\bullet}
\hat C\frac{\tanh\frac{\hat p}{2}}{2i}\hat\Pi_+\hat S
\overset{4}{\bullet}\bigg]
\hat C\frac{\hat\Pi_-}{2\cosh\frac{\hat p}{2}}\frac{1}{\hat S}
\overset{3}{\bullet}
\frac{1}{\hat C}\frac{\hat\Pi_+}{2\cosh\frac{\hat p}{2}}\hat S
\overset{2}{\bullet}
\frac{1}{\hat C}\frac{\hat\Pi_-}{2\cosh\frac{\hat p}{2}},
\end{align}
or
\begin{align}
&\hat\rho=-\bigg[\overset{0}{\bullet}
\frac{\tanh\frac{\hat p}{2}}{2i}\hat\Pi_+\frac{\hat S}{\hat C}
\overset{1}{\bullet}+\overset{1}{\bullet}
\frac{\tanh\frac{\hat p}{2}}{2i}\hat\Pi_+\frac{\hat S}{\hat C}
\overset{0}{\bullet}\bigg]
\frac{\hat\Pi_-}{2\cosh\frac{\hat p}{2}}\frac{1}{\hat C}
\overset{2}{\bullet}
\hat S\frac{\hat\Pi_+}{2\cosh\frac{\hat p}{2}}\frac{1}{\hat C}
\overset{3}{\bullet}
\frac{1}{\hat S}\frac{\hat\Pi_-}{2\cosh\frac{\hat p}{2}}\hat C
\nonumber\\
&\;\;\;\times
\bigg[\overset{4}{\bullet}
\hat S\frac{\tanh\frac{\hat p}{2}}{2i}\hat\Pi_-\hat C
\overset{5}{\bullet}+\overset{5}{\bullet}
\hat S\frac{\tanh\frac{\hat p}{2}}{2i}\hat\Pi_-\hat C
\overset{4}{\bullet}\bigg]
\hat S\frac{\hat\Pi_+}{2\cosh\frac{\hat p}{2}}\frac{1}{\hat C}
\overset{3}{\bullet}
\frac{1}{\hat S}\frac{\hat\Pi_-}{2\cosh\frac{\hat p}{2}}\hat C
\overset{2}{\bullet}
\frac{1}{\hat C}\frac{\hat\Pi_-}{2\cosh\frac{\hat p}{2}}.
\end{align}
For the construction of representative density operators, the last identity in \eqref{efficientproj} also plays an important role.
In particular, it allows us to eliminate the apparently remaining factors of $\hat S$ and $\hat C$, together with the intervening factor $(2\cosh\frac{\hat p}{2})^{-1}$, as illustrated by
$\frac{\hat S}{\hat C}\frac{1}{2\cosh\frac{\hat p}{2}}
\frac{\hat S}{\hat C}
=\hat S[\frac{1}{\hat C}\frac{1}{2\cosh\frac{\hat p}{2}}\hat S]\frac{1}{\hat C}
\simeq\hat S\frac{i}{2\sinh\frac{\hat p}{2}}\frac{1}{\hat C}
\simeq\frac{1}{2\cosh\frac{\hat p}{2}}$.
Here, the equivalences hold up to contributions from the complementary projection operators.
Neglecting these contributions, we again obtain $\hat\rho\simeq\hat\rho\big|_\text{unitary}\hat\Pi_\pm$.
These results can also be generalized to longer $\widehat D_n$ quivers with odd $n$, as given in \eqref{DPi+}.

\section{$\widehat B_n$}

We now turn to the matrix models for $\widehat B_n$ quivers.
In the $\widehat A_n$ and $\widehat D_n$ constructions, the Cauchy determinant formula \eqref{Cauchy} played a crucial role.
For $\widehat B_n$ quivers, we find that the terminal contribution associated with the single-node side of the double-lined arrow can also be rewritten in pfaffian form by using the Schur pfaffian formula \eqref{Schur}.
In contrast to the $\widehat D_n$ case, where the pfaffian emerges only after rewriting a determinant, the pfaffian appears directly in this reformulation of the $\widehat B_n$ matrix model.

By rewriting the determinant associated with the branching side as a pfaffian, we can recast the matrix models in the same pfaffian-determinant-pfaffian form as for $\widehat D_n$ quivers.
We can therefore combine the pfaffians and determinants into a single density operator by following the same procedure as in the $\widehat D_n$ case.
This seems to be consistent with the interpretation of the orthosymplectic quivers of types $\widehat D_n$, $\widehat B_n$ and $\widehat C_n$ considered here as projections of unitary quivers of type $\widehat A_n$.

The main additional challenge is to express the pfaffian kernel in terms of canonical operators.
We find it useful to keep its denominator intact and expand its numerator into two terms, which we treat separately.
The other building blocks admit several equivalent operator expressions, allowing us to choose the forms best suited to simplifying these two terms.
We spell out the details below.
As we will see, different gauge-group assignments on the branching side can also lead to the same representative density operator.

As shown in \cite{GHN}, the gauge group associated with the single-node side of the double-lined arrow in the $\widehat B_n$ quivers (the right side in table \ref{quivers}) must be unitary, whereas those associated with the branching side must be orthosymplectic.
Although the diagonal factors in table \ref{vectorhyper} depend on the choice of orthosymplectic gauge groups, we temporarily absorb them into the integration measure by a suitable redefinition.
The matrix model is then given schematically as
\begin{align}
&Z(N)=\int\frac{D^N\mu}{2^NN!}\frac{D^N\bar\mu}{2^NN!}\frac{D^{2N}\kappa}{2^{2N}(2N)!}\cdots\frac{D^{2N}\lambda}{2^{2N}(2N)!}\frac{D^{2N}\nu}{(2N)!}
\nonumber\\
&\quad\times
\frac{\big[V_\pm^{(N)}(\mu)\big]^2
\big[V_\pm^{(N)}(\bar\mu)\big]^2
\big[V_\pm^{(2N)}(\kappa)\big]^2\cdots
\big[V_\pm^{(2N)}(\lambda)\big]^2
\big[V_+^{(2N)}(\nu)\big]^2}
{H_\pm^{(N,2N)}(\mu,\kappa)
H_\pm^{(N,2N)}(\bar\mu,\kappa)\cdots
H_\pm^{(2N,2N)}(\lambda,\nu)}.
\label{Bmm}
\end{align}
The integration measures are given by
\begin{align}
\begin{array}{l}
\displaystyle
D\mu_i=\frac{d\mu_i}{2\pi}e^{\frac{ik_\mu}{4\pi}\mu_i^2},\\[6pt]
\displaystyle
D\bar\mu_i=\frac{d\bar\mu_i}{2\pi}e^{\frac{ik_{\bar\mu}}{4\pi}\bar\mu_i^2},
\end{array}\;\;
D\kappa_I=\frac{d\kappa_I}{2\pi}e^{\frac{ik_\kappa}{4\pi}\kappa_I^2},\;\;
\cdots,\;\;
D\lambda_I=\frac{d\lambda_I}{2\pi}e^{\frac{ik_\lambda}{4\pi}\lambda_I^2},\;\;
D\nu_I=\frac{d\nu_I}{2\pi}e^{\frac{ik_\nu}{4\pi}\nu_I^2},
\end{align}
and the levels satisfy the constraint $k_\mu+k_{\bar\mu}+2k_\kappa+\cdots+2k_\lambda+2k_\nu=0$.

To construct the Fermi gas formalism for this matrix model, we first note that the determinant associated with the middle product and that associated with the left terminal product are identical to those appearing for the $\widehat A_n$ and $\widehat D_n$ quivers, respectively.
We can therefore focus on the remaining right terminal product, which is given by
\begin{align}
&\cdots-\fbox{\phantom{$A$}}=\!\!\!\rangle\,\,\fbox{$A$}\;
=\frac{\big[V_\pm^{(2N)}(\lambda)\big]
\big[V_+^{(2N)}(\nu)\big]^2}
{2^NH_\pm^{(2N,2N)}(\lambda,\nu)}
=\frac{V_\pm^{(2N)}(\lambda)V_\pm^{(2N)}(\nu)}
{2^{2N}H_\pm^{(2N,2N)}(\lambda,\nu)}
\frac{2^N\prod_{I<J}^{2N}\sinh\frac{\nu_I-\nu_J}{2}}
{\prod_{I<J}^{2N}\sinh\frac{\nu_I+\nu_J}{2}}
\nonumber\\
&\qquad\qquad=\det_{2N\times 2N}\Big(\frac{1}{2(2\cosh\lambda_I+2\cosh\nu_J)}\Big)
\underset{2N}{\pf}\Big(\frac{2\sinh\frac{\nu_I-\nu_J}{2}}{\sinh\frac{\nu_I+\nu_J}{2}}\Big).
\end{align}
Here, in addition to the Cauchy determinant formula \eqref{Cauchy}, we have used the Schur pfaffian formula \eqref{Schur}.
More explicitly, substituting $x_I=e^{\nu_I}$ into \eqref{Schur}, we obtain
\begin{align}
\underset{2N}{\pf}\frac{\sinh\frac{\nu_I-\nu_J}{2}}{\sinh\frac{\nu_I+\nu_J}{2}}
=\prod_{I<J}^{2N}\frac{\sinh\frac{\nu_I-\nu_J}{2}}{\sinh\frac{\nu_I+\nu_J}{2}}.
\end{align}
Whereas the pfaffian for $\widehat D_n$ quivers emerges only after rewriting a determinant, it appears from the outset in the present case for $\widehat B_n$ quivers.

To summarize, the partition function can be written schematically as
\begin{align}
&Z(N)=\int\frac{D^N\mu}{N!}\frac{D^N\bar\mu}{N!}
\frac{D^{2N}\kappa}{(2N)!}\cdots\frac{D^{2N}\lambda}{(2N)!}
\frac{D^{2N}\nu}{(2N)!}\nonumber\\
&\quad\times
(-1)^{\frac{1}{2}N(N-1)}\det_{N\times N}M(\mu,\bar\mu)
\det_{2N\times 2N}\widetilde K(\widetilde\mu,\kappa)\cdots
\det_{2N\times 2N}\widetilde L(\lambda,\nu)
\underset{2N}{\pf}\widetilde N(\nu).
\end{align}
By rewriting the determinant associated with the left branching nodes as a pfaffian, we can bring this expression into exactly the same form as that for $\widehat D_n$ quivers in \eqref{Dpfdetpf},
\begin{align}
&Z(N)=\int\frac{D^N\mu}{N!}\frac{D^N\bar\mu}{N!}
\frac{D^{2N}\kappa}{(2N)!}\cdots\frac{D^{2N}\lambda}{(2N)!}
\frac{D^{2N}\nu}{(2N)!}\nonumber\\
&\quad\times
\underset{2N}{\pf}\widetilde M(\widetilde\mu)
\det_{2N\times 2N}\widetilde K(\widetilde\mu,\kappa)\cdots
\det_{2N\times 2N}\widetilde L(\lambda,\nu)
\underset{2N}{\pf}\widetilde N(\nu),
\end{align}
except that the symmetry factors for the $2N$-variable integrations are $(2N)!$.
Thus, we once again obtain the pfaffian-determinant-pfaffian structure.
We can therefore proceed as in the $\widehat D_n$ case and combine the pfaffians and determinants into a single density operator \eqref{Ddensity}.

The contributions for the different choices of gauge groups on the branching side are given respectively as
\begin{align}
&\cdots-\fbox{$D$}=\!\!\!\rangle\,\,\fbox{$A$}\;
=\frac{V_\pm^{(2N)}(\lambda)
\big[V_+^{(2N)}(\nu)\big]^2}
{2^NH_\pm^{(2N,2N)}(\lambda,\nu)}\nonumber\\
&\qquad\qquad=\det_{2N\times 2N}
\bigg(\frac{1}{2(2\cosh\lambda_I+2\cosh\nu_J)}\bigg)
\underset{2N}{\pf}
\bigg(\frac{2\sinh\frac{\nu_I-\nu_J}{2}}{\sinh\frac{\nu_I+\nu_J}{2}}\bigg)\nonumber\\
&\qquad\qquad\to\det_{2N\times 2N}
\langle\lambda_I|\hat{\cal O}_{D\,=\!\!\!\rangle\,A}|\nu_J\rangle
\underset{2N}{\pf}
\langle\nu_I|\hat{\cal O}_{A}|\nu_J\rangle,\\
&\cdots-\fbox{$B$}=\!\!\!\rangle\,\,\fbox{$A$}\;
=\frac{V_\pm^{(2N)}(\lambda)
\prod_{I=1}^{2N}(2\sinh\frac{\lambda_I}{2})
\big[V_+^{(2N)}(\nu)\big]^2}
{2^NH_\pm^{(2N,2N)}(\lambda,\nu)\prod_{J=1}^{2N}2\cosh\frac{\nu_J}{2}}\nonumber\\
&\qquad\qquad=\det_{2N\times 2N}\bigg(\frac{2\sinh\frac{\lambda_I}{2}}{2(2\cosh\lambda_I+2\cosh\nu_J)(2\cosh\frac{\nu_J}{2})}\bigg)
\underset{2N}{\pf}
\bigg(\frac{2\sinh\frac{\nu_I-\nu_J}{2}}{\sinh\frac{\nu_I+\nu_J}{2}}\bigg)\nonumber\\
&\qquad\qquad\to\det_{2N\times 2N}
\langle\lambda_I|\hat{\cal O}_{B\,=\!\!\!\rangle\,A}|\nu_J\rangle
\underset{2N}{\pf}
\langle\nu_I|\hat{\cal O}_{A}|\nu_J\rangle,\\
&\cdots-\fbox{$C$}=\!\!\!\rangle\,\,\fbox{$A$}\;
=\frac{V_\pm^{(2N)}(\lambda)
\prod_{I=1}^{2N}(2\sinh\lambda_I)
\big[V_+^{(2N)}(\nu)\big]^2}
{2^NH_\pm^{(2N,2N)}(\lambda,\nu)}\nonumber\\
&\qquad\qquad=\det_{2N\times 2N}
\bigg(\frac{2\sinh\lambda_I}{2(2\cosh\lambda_I+2\cosh\nu_J)}\bigg)
\underset{2N}{\pf}
\bigg(\frac{2\sinh\frac{\nu_I-\nu_J}{2}}{\sinh\frac{\nu_I+\nu_J}{2}}\bigg)\nonumber\\
&\qquad\qquad\to\det_{2N\times 2N}
\langle\lambda_I|\hat{\cal O}_{C\,=\!\!\!\rangle\,A}|\nu_J\rangle
\underset{2N}{\pf}
\langle\nu_I|\hat{\cal O}_{A}|\nu_J\rangle,
\end{align}
where various operators are defined as
\begin{align}
&\hat{\cal O}_{D\,=\!\!\!\rangle\,A}
=\frac{1}{\hat S}\frac{\hat\Pi_-}{2\cosh\frac{\hat p}{2}}\frac{1}{\hat S}
=\frac{1}{\hat C}\frac{\hat\Pi_+}{2\cosh\frac{\hat p}{2}}\frac{1}{\hat C},
\nonumber\\
&\hat{\cal O}_{B\,=\!\!\!\rangle\,A}
=\frac{\hat\Pi_-}{2\cosh\frac{\hat p}{2}}\frac{1}{\hat S\hat C},\quad
\hat{\cal O}_{C\,=\!\!\!\rangle\,A}
=\frac{-i}{2\sinh\frac{\hat p}{2}}\hat\Pi_+
=\hat C\frac{\hat\Pi_-}{2\cosh\frac{\hat p}{2}}\frac{1}{\hat S}
=\hat S\frac{\hat\Pi_+}{2\cosh\frac{\hat p}{2}}\frac{1}{\hat C},
\nonumber\\
&\hat{\cal O}_{A}
=\hat S\frac{\tanh\frac{\hat p}{2}}{2i}\hat C\hat R
+\hat C\frac{\tanh\frac{\hat p}{2}}{2i}\hat S\hat R.
\label{Boperator}
\end{align}
Here, for the nodes of mark $2$, the labels $A$, $D$, $B$ and $C$ denote the gauge groups $\text{U}(2N)$, $\text{O}(4N)$, $\text{O}(4N+1)$ and $\text{USp}(4N)$, respectively. 
It is interesting that the Schur pfaffian formula enters naturally into this construction and ultimately gives rise to $\hat{\cal O}_{A}$.
Using these building-block operators, we can construct the density operators for the $\widehat B_n$ quivers.

As in the cases of $\widehat A_n$ and $\widehat D_n$ quivers, let us use \eqref{proj} and study the representative density operators by neglecting the complementary projection operators.
The situation is, however, more subtle.
The main complication is that the building block $\hat{\cal O}_{A}$ consists of two terms, which must be simplified separately.
The adjacent building blocks, however, admit multiple equivalent expressions, allowing us to choose suitable forms for simplifying each term when applying the relations in \eqref{proj} or \eqref{efficientproj}.

For example, consider the $\widehat B_3$ quiver with gauge groups
\begin{align}
&\begin{matrix}\fbox{$C$}\rotatebox[origin=c]{-30}{$-$}\\[10pt]\fbox{$C$}\rotatebox[origin=c]{30}{$-$}\end{matrix}\fbox{$D$}=\!\!\!\rangle\,\,\fbox{$A$}\;,
\label{CCDA}
\end{align}
where the Chern-Simons levels are parametrized as in \eqref{Blevel}.
As noted above, $\hat{\cal O}_{A}$ contains two terms.
We therefore choose appropriate expressions for the adjacent building blocks for each of these terms.
Neglecting the Fresnel factors $\overset{a}{\bullet}$, the density operator $\hat\rho=-\hat{\cal O}_{\begin{subarray}{l}C\\C\end{subarray}}\hat{\cal O}_{D<\begin{subarray}{l}C\\C\end{subarray}}^\text{T}\hat{\cal O}_{D\,=\!\!\!\rangle\,A}\hat{\cal O}_{A}\hat{\cal O}_{D\,=\!\!\!\rangle\,A}^\text{T}\hat{\cal O}_{D<\begin{subarray}{l}C\\C\end{subarray}}$ \eqref{Ddensity} consists of the following terms:
\begin{align}
-\!\begin{bmatrix}
\hat S\frac{\tanh\frac{\hat p}{2}}{2i}\hat\Pi_-\hat C\\
\rotatebox[origin=c]{90}{$=$}\\
\hat C\frac{\tanh\frac{\hat p}{2}}{2i}\hat\Pi_+\hat S
\end{bmatrix}\!
\begin{bmatrix}
\hat S\frac{\hat\Pi_+}{2\cosh\frac{\hat p}{2}}\frac{1}{\hat C}\\
\rotatebox[origin=c]{90}{$=$}\\
\hat C\frac{\hat\Pi_-}{2\cosh\frac{\hat p}{2}}\frac{1}{\hat S}
\end{bmatrix}\!
\begin{bmatrix}
\frac{1}{\hat S}\frac{\hat\Pi_-}{2\cosh\frac{\hat p}{2}}\frac{1}{\hat S}\\
\rotatebox[origin=c]{90}{$=$}\\
\frac{1}{\hat C}\frac{\hat\Pi_+}{2\cosh\frac{\hat p}{2}}\frac{1}{\hat C}
\end{bmatrix}\!\left[\!\!\!
\begin{bmatrix}
\hat S\frac{\tanh\frac{\hat p}{2}}{2i}\hat C\hat R\\
+\\
\hat C\frac{\tanh\frac{\hat p}{2}}{2i}\hat S\hat R
\end{bmatrix}\!\!\!\right]\!
\begin{bmatrix}
\frac{1}{\hat C}\frac{\hat\Pi_+}{2\cosh\frac{\hat p}{2}}\frac{1}{\hat C}\\
\rotatebox[origin=c]{90}{$=$}\\
\frac{1}{\hat S}\frac{\hat\Pi_-}{2\cosh\frac{\hat p}{2}}\frac{1}{\hat S}
\end{bmatrix}\!
\begin{bmatrix}
\frac{1}{\hat S}\frac{\hat\Pi_-}{2\cosh\frac{\hat p}{2}}\hat C\\
\rotatebox[origin=c]{90}{$=$}\\
\frac{1}{\hat C}\frac{\hat\Pi_+}{2\cosh\frac{\hat p}{2}}\hat S
\end{bmatrix},
\end{align}
where the double square bracket denotes the building block operator $\hat{\cal O}_{A}$.
We now apply a single similarity transformation with $\hat C^{-1}$ and $\hat C$ to the entire density operator.
Choosing appropriate expressions for the remaining building blocks and using the efficient relations \eqref{efficientproj}, which implement \eqref{proj} with the complementary projection operators omitted, the two terms arising from $\hat{\cal O}_{A}$ reduce, respectively, to
\begin{align}
\frac{\hat S}{\hat C}\frac{\tanh\frac{\hat p+s_1\hat q}{2}+\tanh\frac{\hat p-s_1\hat q}{2}}{2}\hat\Pi_-
\frac{1}{2\cosh\frac{\hat p+s_2\hat q}{2}}
\frac{1}{2\cosh\frac{\hat p+s_3\hat q}{2}}
&\frac{\tanh\frac{\hat p}{2}}{2}\hat R
\frac{1}{2\cosh\frac{\hat p-s_3\hat q}{2}}
\frac{1}{2\cosh\frac{\hat p-s_2\hat q}{2}}\frac{\hat C}{\hat S},\nonumber\\
-\frac{\tanh\frac{\hat p+s_1\hat q}{2}+\tanh\frac{\hat p-s_1\hat q}{2}}{2}\hat\Pi_+
\frac{1}{2\cosh\frac{\hat p+s_2\hat q}{2}}
\frac{1}{2\cosh\frac{\hat p+s_3\hat q}{2}}
&\frac{\tanh\frac{\hat p}{2}}{2}\hat R
\frac{1}{2\cosh\frac{\hat p-s_3\hat q}{2}}
\frac{1}{2\cosh\frac{\hat p-s_2\hat q}{2}}.
\label{twoterms}
\end{align}
By moving the factor $\hat S/\hat C$ in the first term from the left to the right, using \eqref{efficientproj} and \eqref{efficienttanhproj}, together with $(\hat S/\hat C)\hat R=-\hat R(\hat S/\hat C)$ and $(\hat S/\hat C)\hat\Pi_-=\hat\Pi_+(\hat S/\hat C)$, the two terms combine to give
\begin{align}
\hat\rho\simeq
-2\frac{\tanh\frac{\hat p+s_1\hat q}{2}+\tanh\frac{\hat p-s_1\hat q}{2}}{2}\hat\Pi_+
\frac{1}{2\cosh\frac{\hat p+s_2\hat q}{2}}
\frac{1}{2\cosh\frac{\hat p+s_3\hat q}{2}}
\frac{\tanh\frac{\hat p}{2}}{2}\hat R
\frac{1}{2\cosh\frac{\hat p-s_3\hat q}{2}}
\frac{1}{2\cosh\frac{\hat p-s_2\hat q}{2}}.
\end{align}
Finally, moving $\hat\Pi_+$ and $\hat R$ to the far right, we obtain the representative density operator
\begin{align}
\hat\rho
\simeq\frac{\tanh\frac{\hat p+s_1\hat q}{2}
+\tanh\frac{\hat p-s_1\hat q}{2}}{2}
\frac{1}{2\cosh\frac{\hat p+s_2\hat q}{2}}
\frac{1}{2\cosh\frac{\hat p+s_3\hat q}{2}}
{\textstyle\tanh\frac{\hat p}{2}}
\frac{1}{2\cosh\frac{\hat p-s_3\hat q}{2}}
\frac{1}{2\cosh\frac{\hat p-s_2\hat q}{2}}\hat\Pi_-.
\label{B3}
\end{align}
Here, we have used the reflection property
$\hat\Pi_-\hat R=-\hat\Pi_-$.
As in the manipulation of \eqref{ab}, by inserting $\hat I=(\hat S/\hat C)^{-1}(\hat S/\hat C)$ and cyclically rearranging the factors using the corresponding identities, we can also obtain the opposite chiral projection $\hat\Pi_+$.
Similarly, for the gauge-group assignment
\begin{align}
&\begin{matrix}\fbox{$D$}\rotatebox[origin=c]{-30}{$-$}\\[10pt]\fbox{$D$}\rotatebox[origin=c]{30}{$-$}\end{matrix}\fbox{$C$}=\!\!\!\rangle\,\,\fbox{$A$}\;,
\label{DDCA}
\end{align}
the density operator $\hat\rho=-\hat{\cal O}_{\begin{subarray}{l}D\\D\end{subarray}}\hat{\cal O}_{C<\begin{subarray}{l}D\\D\end{subarray}}^\text{T}\hat{\cal O}_{C\,=\!\!\!\rangle\,A}\hat{\cal O}_{A}\hat{\cal O}_{C\,=\!\!\!\rangle\,A}^\text{T}\hat{\cal O}_{C<\begin{subarray}{l}D\\D\end{subarray}}$ is given by
\begin{align}
-\!\begin{bmatrix}
\frac{1}{\hat C}\frac{\tanh\frac{\hat p}{2}}{2i}\hat\Pi_-\frac{1}{\hat S}\\
\rotatebox[origin=c]{90}{$=$}\\
\frac{1}{\hat S}\frac{\tanh\frac{\hat p}{2}}{2i}\hat\Pi_+\frac{1}{\hat C}
\end{bmatrix}\!
\begin{bmatrix}
\frac{1}{\hat C}\frac{\hat\Pi_+}{2\cosh\frac{\hat p}{2}}\hat S\\
\rotatebox[origin=c]{90}{$=$}\\
\frac{1}{\hat S}\frac{\hat\Pi_-}{2\cosh\frac{\hat p}{2}}\hat C
\end{bmatrix}\!
\begin{bmatrix}
\hat C\frac{\hat\Pi_-}{2\cosh\frac{\hat p}{2}}\frac{1}{\hat S}\\
\rotatebox[origin=c]{90}{$=$}\\
\hat S\frac{\hat\Pi_+}{2\cosh\frac{\hat p}{2}}\frac{1}{\hat C}
\end{bmatrix}\!\left[\!\!\!
\begin{bmatrix}
\hat S\frac{\tanh\frac{\hat p}{2}}{2i}\hat C\hat R\\
+\\
\hat C\frac{\tanh\frac{\hat p}{2}}{2i}\hat S\hat R
\end{bmatrix}\!\!\!\right]\!
\begin{bmatrix}
\frac{1}{\hat C}\frac{\hat\Pi_+}{2\cosh\frac{\hat p}{2}}\hat S\\
\rotatebox[origin=c]{90}{$=$}\\
\frac{1}{\hat S}\frac{\hat\Pi_-}{2\cosh\frac{\hat p}{2}}\hat C
\end{bmatrix}\!
\begin{bmatrix}
\hat C\frac{\hat\Pi_-}{2\cosh\frac{\hat p}{2}}\frac{1}{\hat S}\\
\rotatebox[origin=c]{90}{$=$}\\
\hat S\frac{\hat\Pi_+}{2\cosh\frac{\hat p}{2}}\frac{1}{\hat C}
\end{bmatrix}.
\end{align}
Applying a similarity transformation with $\hat S$ and $\hat S^{-1}$ to the entire density operator leads to the same two terms as in \eqref{twoterms}, up to the omitted complementary projection-operator contributions, and hence to the same representative density operator \eqref{B3}.
For the gauge-group assignment
\begin{align}
&\begin{matrix}\fbox{$B$}\rotatebox[origin=c]{-30}{$-$}\\[10pt]\fbox{$B$}\rotatebox[origin=c]{30}{$-$}\end{matrix}\fbox{$C$}=\!\!\!\rangle\,\,\fbox{$A$}\;,
\label{BBCA}
\end{align}
the contribution of the density operator $\hat\rho=-\hat{\cal O}_{\begin{subarray}{l}B\\B\end{subarray}}\hat{\cal O}_{C<\begin{subarray}{l}B\\B\end{subarray}}^\text{T}\hat{\cal O}_{C\,=\!\!\!\rangle\,A}\hat{\cal O}_{A}\hat{\cal O}_{C\,=\!\!\!\rangle\,A}^\text{T}\hat{\cal O}_{C<\begin{subarray}{l}B\\B\end{subarray}}$,
\begin{align}
-\!\begin{bmatrix}
\frac{\hat S}{\hat C}\frac{\tanh\frac{\hat p}{2}}{2i}\hat\Pi_-\\
\rotatebox[origin=c]{90}{$=$}\\
\frac{\tanh\frac{\hat p}{2}}{2i}\hat\Pi_+\frac{\hat S}{\hat C}
\end{bmatrix}\!
{\textstyle\frac{\hat\Pi_-}{2\cosh\frac{\hat p}{2}}\frac{1}{\hat C}}\!
\begin{bmatrix}
\hat C\frac{\hat\Pi_-}{2\cosh\frac{\hat p}{2}}\frac{1}{\hat S}\\
\rotatebox[origin=c]{90}{$=$}\\
\hat S\frac{\hat\Pi_+}{2\cosh\frac{\hat p}{2}}\frac{1}{\hat C}
\end{bmatrix}\!\left[\!\!\!
\begin{bmatrix}
\hat S\frac{\tanh\frac{\hat p}{2}}{2i}\hat C\hat R\\
+\\
\hat C\frac{\tanh\frac{\hat p}{2}}{2i}\hat S\hat R
\end{bmatrix}\!\!\!\right]\!
\begin{bmatrix}
\frac{1}{\hat C}\frac{\hat\Pi_+}{2\cosh\frac{\hat p}{2}}\hat S\\
\rotatebox[origin=c]{90}{$=$}\\
\frac{1}{\hat S}\frac{\hat\Pi_-}{2\cosh\frac{\hat p}{2}}\hat C
\end{bmatrix}\!
{\textstyle\frac{1}{\hat C}\frac{\hat\Pi_-}{2\cosh\frac{\hat p}{2}}},
\end{align}
likewise gives the same representative density operator \eqref{B3}.
It is remarkable that, despite their different gauge-group assignments, the quivers in \eqref{CCDA}, \eqref{DDCA}, and \eqref{BBCA} share the same representative density operator \eqref{B3}.
The notion of a representative density operator suggests the possibility of classifying theories into universality classes on the basis of their representative density operators.

\section{$\widehat C_n$}

We now turn to the matrix models for $\widehat C_n$ quivers.
A useful feature of these quivers is that the contributions from the orthosymplectic gauge groups at the two terminal nodes can be handled by extending the corresponding sets of integration variables to include their reflected copies.
Enforcing the reflection constraints through delta-function integrations produces determinant factors at both terminal nodes.
These determinants can then be rewritten as pfaffians, yielding the same pfaffian-determinant-pfaffian structure as in the $\widehat D_n$ case.
We can therefore obtain the density operator by following the same procedure as for the $\widehat D_n$ quivers.

In the $\widehat C_n$ quivers, the middle nodes correspond to unitary gauge groups, whereas the two terminal nodes can be chosen independently from among the orthosymplectic gauge groups $D=\text{O}(2N)$, $B=\text{O}(2N+1)$ and $C=\text{USp}(2N)$.
Although the diagonal factors in table \ref{vectorhyper} depend on the choices of orthosymplectic gauge groups, we temporarily absorb them into the integration measures by suitably redefining the measures and set them aside.
The matrix model is then given by
\begin{align}
Z(N)=\int\frac{D^N\mu}{2^NN!}\frac{D^{2N}\kappa}{(2N)!}\cdots\frac{D^{2N}\lambda}{(2N)!}\frac{D^N\nu}{2^NN!}
\frac{\big[V_\pm^{(N)}(\mu)\big]^2
\big[V_+^{(2N)}(\kappa)\big]^2\cdots
\big[V_+^{(2N)}(\lambda)\big]^2
\big[V_\pm^{(N)}(\nu)\big]^2}
{H_\pm^{(N,2N)}(\mu,\kappa)\cdots 
H_\pm^{(2N,N)}(\lambda,\nu)}.
\label{Cmm}
\end{align}
The Chern-Simons levels appearing in the integration measures
\begin{align}
D\mu_i=\frac{d\mu_i}{2\pi}e^{\frac{ik_\mu}{4\pi}\mu_i^2},\;\;
D\kappa_I=\frac{d\kappa_I}{2\pi}e^{\frac{ik_\kappa}{4\pi}\kappa_I^2},\;\;
\cdots,\;\;
D\lambda_I=\frac{d\lambda_I}{2\pi}e^{\frac{ik_\lambda}{4\pi}\lambda_I^2},\;\;
D\nu_i=\frac{d\nu_i}{2\pi}e^{\frac{ik_\nu}{4\pi}\nu_i^2},
\end{align}
satisfy the constraint $k_\mu+2k_\kappa+\cdots+2k_\lambda+k_\nu=0$ and are parametrized as in \eqref{Clevel}.
For later use, we set $s_\mu=s_1$ and $s_\nu=s_n$, so that
\begin{align}
k_\mu=-2ks_\mu,\quad
k_\nu=2ks_\nu.
\end{align}

As in the $\widehat A_n$ case, the middle products take the same form.
Since the two terminal contributions have the same structure, we focus on the right terminal.
For this purpose, we introduce extended sets of integration variables,
\begin{align}
\widetilde\mu_J=\begin{cases}\mu_J,&1\le J\le N,\\-\mu_{J-N},&1\le J-N\le N,\end{cases}\quad
\widetilde\nu_J=\begin{cases}\nu_J,&1\le J\le N,\\-\nu_{J-N},&1\le J-N\le N.\end{cases}
\label{Ctildemunu}
\end{align}
In terms of these extended variables, the contribution from the right terminal $\cdots-\fbox{$A$}=\!\!\!\!\!\langle\,\,\fbox{\phantom{$A$}}$ can be rewritten as
\begin{align}
&\frac{\big[V_+^{(2N)}(\lambda)\big]
\big[V_\pm^{(N)}(\nu)\big]^2}
{2^NH_\pm^{(2N,N)}(\lambda,\nu)}
=\frac{(-1)^{\frac{1}{2}N(N-1)}}
{2^N\prod_{j=1}^N(2\sinh\nu_j)}
\frac{\big[V_+^{(2N)}(\lambda)\big]
\big[V_+^{(2N)}(\widetilde\nu)\big]}
{H_+^{(2N,2N)}(\lambda,\widetilde\nu)}
\Big|_{\widetilde\nu=(\nu,-\nu)}\nonumber\\
&\qquad\qquad=\frac{(-1)^{\frac{1}{2}N(N-1)}}
{2^N\prod_{j=1}^N(2\sinh\nu_j)}
\det_{2N\times 2N}
\Big(\frac{1}{2\cosh\frac{\lambda_I-\widetilde\nu_J}{2}}\Big)
\Big|_{\widetilde\nu=(\nu,-\nu)},
\label{Cdet}
\end{align}
where the vertical bars $|$ indicate the substitutions specified in \eqref{Ctildemunu}.
Then, the partition function can be written schematically as
\begin{align}
Z(N)=\int\frac{D^N\mu}{N!}
\frac{D^{2N}\kappa}{(2N)!}\cdots\frac{D^{2N}\lambda}{(2N)!}
\frac{D^N\nu}{N!}
\det_{2N\times 2N}K(\widetilde\mu,\kappa)\Big|_{\widetilde\mu=(\mu,-\mu)}\cdots
\det_{2N\times 2N}L(\lambda,\widetilde\nu)\Big|_{\widetilde\nu=(\nu,-\nu)}.
\label{Cmm0}
\end{align}

We can implement the substitutions in \eqref{Ctildemunu} by introducing delta-function integrations.
In particular, the right-terminal contribution \eqref{Cdet} can be rewritten as 
\begin{align}
\frac{\big[V_+^{(2N)}(\lambda)\big]
\big[V_\pm^{(N)}(\nu)\big]^2}
{2^NH_\pm^{(2N,N)}(\lambda,\nu)}
=(-1)^{\frac{1}{2}N(N-1)}\int\frac{d^N\bar\nu}{N!(2\pi)^N}
\det_{2N\times 2N}
\Big(\frac{1}{2\cosh\frac{\lambda_I-\widetilde\nu_J}{2}}\Big)
\det_{N\times N}\Big(\frac{2\pi\delta(\nu_i+\bar\nu_j)}{2(2\sinh\nu_i)}\Big).
\label{rightdelta}
\end{align}
Here, we do not impose the restriction \eqref{Ctildemunu} on the extended set of variables $\widetilde\nu=(\nu,\bar\nu)$ a priori.
Instead, the restriction is enforced by the delta-function integrations.
More precisely, applying a bordered form of the Andr\'eief identity \eqref{Andreief} to the delta-function determinant imposes the constraints $\bar\nu_j=-\nu_j$ and reduces \eqref{rightdelta} to \eqref{Cdet}.
The left-terminal contribution can be treated analogously.

Under the delta-function constraints, the Fresnel factors in the integration measures
\begin{align}
D\mu=\frac{d\mu}{2\pi}e^{-\frac{2iks_\mu}{4\pi}\mu^2},\quad
\frac{d\bar\mu}{2\pi},\quad
D\nu=\frac{d\nu}{2\pi}e^{\frac{2iks_\nu}{4\pi}\nu^2},\quad
\frac{d\bar\nu}{2\pi},
\end{align}
can be split equally between each variable and its reflected copy as
\begin{align}
D\mu=\frac{d\mu}{2\pi}e^{-\frac{iks_\mu}{4\pi}\mu^2},\quad
D\bar\mu=\frac{d\bar\mu}{2\pi}e^{-\frac{iks_\mu}{4\pi}\bar\mu^2},\quad
D\nu=\frac{d\nu}{2\pi}e^{\frac{iks_\nu}{4\pi}\nu^2},\quad
D\bar\nu=\frac{d\bar\nu}{2\pi}e^{\frac{iks_\nu}{4\pi}\bar\nu^2}.
\end{align}
With these integration measures, the matrix model \eqref{Cmm0} can be rewritten in the same form as \eqref{Ddet},
\begin{align}
&Z(N)=\int\frac{D^N\mu}{N!}\frac{D^N\bar\mu}{N!}
\frac{D^{2N}\kappa}{(2N)!}\cdots\frac{D^{2N}\lambda}{(2N)!}\frac{D^N\nu}{N!}\frac{D^N\bar\nu}{N!}\nonumber\\
&\quad\times\det_{N\times N}M(\mu,\bar\mu)
\det_{2N\times 2N}\widetilde K(\widetilde\mu,\kappa)\cdots
\det_{2N\times 2N}\widetilde L(\lambda,\widetilde\nu)
\det_{N\times N}N(\nu,\bar\nu),
\label{CmmD}
\end{align}
where $\widetilde\mu=(\mu,\bar\mu)$ and $\widetilde\nu=(\nu,\bar\nu)$, and $M(\mu,\bar\mu)$ and $N(\nu,\bar\nu)$ are the endpoint kernels determined by the delta-function constraints and the corresponding choices of gauge groups.

Having rewritten the matrix model \eqref{Cmm} in the form \eqref{CmmD}, whose terminal nodes have the same structure as those in the $\widehat D_n$ quivers, we can further recast it into our standard pfaffian-determinant-pfaffian form, as in \eqref{Dpfdetpf},
\begin{align}
&Z(N)=\int\frac{D^N\mu}{N!}\frac{D^N\bar\mu}{N!}
\frac{D^{2N}\kappa}{(2N)!}\cdots\frac{D^{2N}\lambda}{(2N)!}\frac{D^N\nu}{N!}\frac{D^N\bar\nu}{N!}\nonumber\\
&\quad\times\underset{2N}{\pf}\widetilde M(\widetilde\mu)
\det_{2N\times 2N}\widetilde K(\widetilde\mu,\kappa)\cdots
\det_{2N\times 2N}\widetilde L(\lambda,\widetilde\nu)\underset{2N}{\pf}\widetilde N(\widetilde\nu).
\label{Cmmpf}
\end{align}
To do so, we extend the matrices $M$ and $N$ to the doubled matrices $\widetilde M$ and $\widetilde N$, respectively, as in \eqref{MNtilde}, so that both extended matrices are antisymmetric.
We can then read off the density operator directly from \eqref{Ddensity}.

The expression in \eqref{Cdet} without additional diagonal factors corresponds to the case with the orthogonal gauge group $D=\text{O}(2N)$, while the other cases can be treated in essentially the same way.
From these expressions, we can read off the building blocks by rescaling the integration variables by $1/k$.
We summarize the results as follows:
\begin{align}
&\cdots-\fbox{$A$}=\!\!\!\!\!\langle\,\,\fbox{$D$}\;
=(-1)^{\frac{1}{2}N(N-1)}\det_{2N\times 2N}
\Big(\frac{1}{2\cosh\frac{\lambda_I-\widetilde\nu_J}{2}}\Big)
\det_{N\times N}
\Big(\frac{2\pi\delta(\nu_i+\bar\nu_j)}{2(2\sinh\nu_i)}\Big)\nonumber\\
&\qquad\qquad\to(-1)^{\frac{1}{2}N(N-1)}\det_{2N\times 2N}\langle\lambda_I|\hat{\cal O}_{A\,=\!\!\!\langle\,D}|\widetilde\nu_J\rangle
\det_{N\times N}
\langle\nu_i|\hat{\cal O}_{D}|\bar\nu_j\rangle,\\
&\cdots-\fbox{$A$}=\!\!\!\!\!\langle\,\,\fbox{$B$}\;
=(-1)^{\frac{1}{2}N(N-1)}
\det_{2N\times 2N}
\Big(\frac{1}{(2\cosh\frac{\lambda_I}{2})
(2\cosh\frac{\lambda_I-\widetilde\nu_J}{2})}\Big)
\det_{N\times N}\Big(\frac{\tanh\frac{\nu_i}{2}}{2}2\pi\delta(\nu_i+\bar\nu_j)\Big)\nonumber\\
&\qquad\qquad\to(-1)^{\frac{1}{2}N(N-1)}\det_{2N\times 2N}
\langle\lambda_I|\hat{\cal O}_{A\,=\!\!\!\langle\,B}|\widetilde\nu_J\rangle
\det_{N\times N}
\langle\nu_i|\hat{\cal O}_{B}|\bar\nu_j\rangle,\\
&\cdots-\fbox{$A$}=\!\!\!\!\!\langle\,\,\fbox{$C$}\;
=(-1)^{\frac{1}{2}N(N-1)}\det_{2N\times 2N}
\Big(\frac{1}{2\cosh\frac{\lambda_I-\widetilde\nu_J}{2}}\Big)
\det_{N\times N}
\Big(\frac{2\sinh\nu_i}{2}2\pi\delta(\nu_i+\bar\nu_j)\Big)\nonumber\\
&\qquad\qquad\to(-1)^{\frac{1}{2}N(N-1)}\det_{2N\times 2N}
\langle\lambda_I|\hat{\cal O}_{A\,=\!\!\!\langle\,C}|\widetilde\nu_J\rangle
\det_{N\times N}
\langle\nu_i|\hat{\cal O}_{C}|\bar\nu_j\rangle,
\end{align}
where the operators are defined by
\begin{align}
&\hat{\cal O}_{A\,=\!\!\!\langle\,D}
=\hat{\cal O}_{A\,=\!\!\!\langle\,C}
=\frac{1}{2\cosh\frac{\hat p}{2}},\quad
\hat{\cal O}_{A\,=\!\!\!\langle\,B}
=\frac{1}{\hat C}\frac{1}{2\cosh\frac{\hat p}{2}},
\nonumber\\
&\hat{\cal O}_{D}
=\frac{1}{2\hat S\hat C}\hat R,\quad
\hat{\cal O}_{B}
=\frac{\hat S}{2\hat C}\hat R,\quad
\hat{\cal O}_{C}
=\frac{\hat S\hat C}{2}\hat R.
\label{Coperator}
\end{align}
The gauge groups at the left and right terminal nodes can be chosen independently.
After obtaining the building-block operators in \eqref{Coperator}, we find the density operator from \eqref{Ddensity} by substituting \eqref{Coperator}.

As an example, consider the $\widehat C_2$ quiver with gauge groups
\begin{align}
\fbox{$D$}=\!\!\!\rangle\,\,\fbox{$A$}=\!\!\!\!\!\langle\,\,\fbox{$C$},
\end{align}
where the Chern-Simons levels are parametrized as in \eqref{Clevel}.
The corresponding density operator $\hat\rho=-\hat{\cal O}_{D}\hat{\cal O}_{A\,=\!\!\!\langle\,D}^\text{T}\hat{\cal O}_{A\,=\!\!\!\langle\,C}\hat{\cal O}_{C}\hat{\cal O}_{A\,=\!\!\!\langle\,C}^\text{T}\hat{\cal O}_{A\,=\!\!\!\langle\,D}$ is given by
\begin{align}
\hat\rho
&=-\bigg(\frac{1}{2\hat S\hat C}\hat R-\hat R\frac{1}{2\hat S\hat C}\bigg)
\frac{1}{2\cosh\frac{\hat p+s_1\hat q}{2}}
\frac{1}{2\cosh\frac{\hat p+s_2\hat q}{2}}
\bigg(\frac{\hat S\hat C}{2}\hat R-\hat R\frac{\hat S\hat C}{2}\bigg)
\frac{1}{2\cosh\frac{\hat p-s_2\hat q}{2}}
\frac{1}{2\cosh\frac{\hat p-s_1\hat q}{2}}.
\end{align}
Using the anticommutation relations between $\hat R$ and $\hat S\hat C$, we can simplify the endpoint factors.
The overall minus sign is then canceled by the minus sign generated when the two reflection operators are brought together.
By applying \eqref{efficientproj} iteratively and dropping the complementary projection operators, we obtain the representative density operator
\begin{align}
\hat\rho
\simeq\frac{1}{2\cosh\frac{\hat p+s_1\hat q}{2}}
\frac{1}{2\cosh\frac{\hat p+s_2\hat q}{2}}
\frac{1}{2\cosh\frac{\hat p-s_2\hat q}{2}}
\frac{1}{2\cosh\frac{\hat p-s_1\hat q}{2}}.
\end{align}
More general results are presented in \eqref{Cdensity}.

Having constructed both the full and representative density operators for the $\widehat B_n$ and $\widehat C_n$ quivers, we now have a unified framework based on the pfaffian-determinant-pfaffian structure.
Together with the building-block operators \eqref{Dblockunitary}, \eqref{Boperator} and \eqref{Coperator}, this framework can also be applied to the twisted quivers $A^{(2)}_{2n-1}$ and $D^{(2)}_{n+1}$ in table \ref{quivers}.
In particular, the two terminal nodes of $A^{(2)}_{2n-1}$ also appear in the $\widehat D_n$ and $\widehat C_n$ quivers, whereas both terminal nodes of $D^{(2)}_{n+1}$ appear in the $\widehat B_n$ quivers.
Although the formalism itself extends straightforwardly, obtaining compact expressions for the corresponding representative density operators can be more involved, as it may require cancellations among additional $\hat S$ and $\hat C$ factors.
Rather than pursuing these explicit expressions further, we turn in the next section to the interpretation of the complementary projection operators. In particular, we revisit our proposal that they encode contributions from fractional branes.

\section{Fractional branes as projections}\label{fractional}

In this section, we use the ABJM theory with gauge group $\text{U}(N_1)\times\text{U}(N_2)$, where the relative rank $M=N_2-N_1$ is nonnegative, to explore the possibility that the complementary projection operators in \eqref{proj} represent contributions from fractional branes.
We restrict ourselves to $0\le M\le k/2$ for convergence.

Two formulations for incorporating relative ranks into the ABJM theory have been developed.
In the open-string formalism, the density operator is supplemented by a finite-dimensional determinant \cite{MM}, in a manner similar to the treatment of Wilson loop insertions \cite{HHMO}.
In contrast, the closed-string formalism modifies the density operator itself \cite{AHS,HO,Hmirror}, which appears to correspond to a change in the background.
More specifically, the closed-string formalism seems to encode relative ranks through the cancellation of poles in the integrand \cite{KM}, whereas the operator interpretation underlying the open-string formalism has been less explicit.
Here, we show that the effects of relative ranks in the open-string formalism can be represented by projection operators.

The partition function of the ABJM theory with unequal ranks is given by
\begin{align}
Z(N_1,N_2)
=\int\frac{D^{N_1}\mu}{N_1!}\frac{D^{N_2}\nu}{N_2!}
\frac{\prod_{i<j}^{N_1}(2\sinh\frac{\mu_i-\mu_j}{2})^2
\prod_{i<j}^{N_2}(2\sinh\frac{\nu_i-\nu_j}{2})^2}
{\prod_{i=1}^{N_1}\prod_{j=1}^{N_2}(2\cosh\frac{\mu_i-\nu_j}{2})^2},
\end{align}
with $D\mu=(d\mu/2\pi)e^{\frac{ik}{4\pi}\mu^2}$ and $D\nu=(d\nu/2\pi)e^{-\frac{ik}{4\pi}\nu^2}$.
Depending on the convention, the partition function may be multiplied by a numerical phase factor, such as $i^{-\frac{1}{2}(N_1^2-N_2^2)}$.
The grand partition function, defined in \eqref{grandpf}, can be expressed as a block Fredholm determinant \cite{MM},
\begin{align}
\Xi(\kappa)=\Det\begin{pmatrix}1+\kappa PQ&\kappa PE_a\\F_lQ&F_lE_a\end{pmatrix},
\label{blockdet}
\end{align}
up to convention-dependent phase factors in the grand partition function and the fugacity.
Here, the kernels and functions are defined by
\begin{align}
P(\mu,\nu)=\frac{1}{2\cosh\frac{\mu-\nu}{2}},\quad
Q(\nu,\mu)=\frac{1}{2\cosh\frac{\nu-\mu}{2}},\quad
F_l(\nu)=e^{l\nu},\quad
E_a(\nu)=e^{a\nu},
\end{align}
with $\{a_i\}_{i=1}^M=\{-(M-\frac{1}{2}),-(M-\frac{3}{2}),\cdots,-\frac{1}{2}\}$ and $\{l_j\}_{j=1}^M=\{M-\frac{1}{2},M-\frac{3}{2},\cdots,\frac{1}{2}\}$.
The sets $\{a_i\}_{i=1}^M$ and $\{l_j\}_{j=1}^M$ can be formally interpreted as the arm and leg lengths of the empty Young diagram, measured from the shifted diagonal line.
Products of kernels and functions are understood as convolutions with respect to $D\mu$ or $D\nu$, as appropriate.

The block determinant \eqref{blockdet} acts on the direct sum of an infinite-dimensional function space and a finite-dimensional space labeled by $\{l_j\}$ and $\{a_i\}$.
It can therefore be evaluated using the Schur-complement identity
\begin{align}
\det\begin{pmatrix}A&B\\C&D\end{pmatrix}
=\det A\,\det(D-CA^{-1}B),
\label{det}
\end{align}
with the determinants understood in the appropriate finite- or infinite-dimensional sense.
In the usual implementation of the open-string formalism \cite{MM}, one chooses $A=1+\kappa PQ$, thereby separating the infinite-dimensional contribution from the finite-dimensional determinant associated with the relative ranks,
\begin{align}
\Xi(\kappa)=\Det(1+\kappa PQ)\,\det(F_l(1+\kappa QP)^{-1}E_a).
\end{align}

Instead, we can reorder the blocks by simultaneously exchanging the block rows and columns, obtaining
\begin{align}
\Xi(\kappa)=\Det\begin{pmatrix}F_lE_a&F_lQ\\
\kappa PE_a&1+\kappa PQ\end{pmatrix}.
\end{align}
We denote by $FE$ the finite-dimensional matrix with elements $(FE)_{la}=F_lE_a$ and assume that it is invertible for the arm
and leg lengths under consideration.
Choosing $A=FE$ in the Schur-complement formula \eqref{det},
we obtain
\begin{align}
\frac{\Xi(\kappa)}{\Xi(0)}
=\Det\big(1+\kappa PQ-\kappa PE_a((FE)^{-1})_{al}F_lQ\big)
=\Det\big(1+\kappa P[1-E_a((FE)^{-1})_{al}F_l]Q\big),
\end{align}
where repeated indices $a$ and $l$ are summed.
Here we have separated the finite-dimensional factor $\Xi(0)=\det(FE)$, which is independent of the fugacity and gives the partition function of the lowest-rank theory, $\text{U}(0)\times\text{U}(M)$.

We thus introduce the operator
\begin{align}
{\cal P}=1-E_a((FE)^{-1})_{al}F_l.
\end{align}
To see that this is a projection operator, we first note that
\begin{align}
\big[E_a((FE)^{-1})_{al}F_l\big]^2
=E_a((FE)^{-1})_{al'}(FE)_{l'a'}((FE)^{-1})_{a'l}F_l
=E_a((FE)^{-1})_{al}F_l.
\end{align}
Thus, both $E_a((FE)^{-1})_{al}F_l$ and its complement
${\cal P}$ are projection operators.
The dependence on relative ranks in the open-string formalism can be represented through a complementary projection operator.

Motivated by this observation, in our analysis of classical affine quivers we interpret the complementary projection operators that arise when rearranging the factors involving $\hat S$ or $\hat C$ using \eqref{proj} as contributions from fractional branes, or equivalently, as encoding relative ranks.
From this perspective, the representative density operators obtained by omitting these contributions can be viewed as density operators without the effects of rank deformations.

We emphasize that this interpretation is a proposal motivated by the ABJM example, rather than a general identification established for all the quivers considered here.
A more precise understanding of the relation between complementary projection operators and fractional branes is left for future work.

\section{Conclusion}

In this paper, we have developed the Fermi gas formalism for Chern-Simons matrix models associated with affine Dynkin quivers of classical type, and have explicitly derived the density operators for the $\widehat D_n$, $\widehat B_n$ and $\widehat C_n$ quivers.
Although we do not give explicit expressions for the density operators of the twisted affine quivers $A^{(2)}_{2n-1}$ and $D^{(2)}_{n+1}$, the building-block operators in \eqref{Dblockunitary}, \eqref{Boperator} and \eqref{Coperator}, together with the pfaffian-determinant-pfaffian structure, apply to these quivers as well.
Their density operators are obtained simply by substituting the corresponding building-block operators into \eqref{Ddensity}.
Furthermore, the commutation relations \eqref{proj} allow us to collect the additional operators in \eqref{SCextra} into complementary projection operators.
This motivates us to introduce representative density operators by omitting the contributions from these complementary projection operators.
We expect these representative density operators to provide a useful framework for analyzing the classical limits and leading large-$N$ behavior of the corresponding theories, as well as for systematically studying their large-$N$ expansions.
In section \ref{representative}, we explicitly list representative density operators for several quivers and gauge-group assignments.
We conclude by outlining four questions concerning representative density operators, followed by other directions for future research.

First, we cannot always obtain a representative density operator that is free of the additional operators $\hat S$ and $\hat C$ appearing in \eqref{SCextra}.
As can be seen from \eqref{proj}, commuting these operators through the other factors preserves their total powers.
However, for certain quivers and gauge-group assignments, these powers do not cancel.
It would be interesting to understand the physical significance of this failure to obtain a density operator free of $\hat S$ and $\hat C$, and in particular, to clarify whether it signals an imbalance between the orthogonal and symplectic gauge groups.

Second, even when all factors of $\hat S$ and $\hat C$ cancel, the resulting representative density operator does not necessarily have a well-behaved classical limit.
We have therefore deliberately left out of the examples in section \ref{representative} cases in which the representative density operators do not exhibit such a limit.
For example, consider the quiver
\begin{align}
&\begin{matrix}\fbox{$B$}\rotatebox[origin=c]{-30}{$-$}\\[6pt]\fbox{$B$}\rotatebox[origin=c]{30}{$-$}\end{matrix}
\fbox{$C$}-\fbox{$B$}
\begin{matrix}\rotatebox[origin=c]{30}{$-$}\fbox{$C$}\\[6pt]\rotatebox[origin=c]{-30}{$-$}\fbox{$C$}\end{matrix}\;,
\end{align}
with the levels specified by \eqref{Dlevel}.
The corresponding density operator is given by
\begin{align}
\hat\rho&=-\bigg[\overset{0}{\bullet}
\frac{\hat S}{\hat C}\frac{\tanh\frac{\hat p}{2}}{2i}\hat\Pi_-
\overset{1}{\bullet}+\overset{1}{\bullet}
\frac{\hat S}{\hat C}\frac{\tanh\frac{\hat p}{2}}{2i}\hat\Pi_-
\overset{0}{\bullet}\bigg]
\frac{\hat\Pi_-}{2\cosh\frac{\hat p}{2}}\frac{1}{\hat C}
\overset{2}{\bullet}
\frac{\hat\Pi_-}{2\cosh\frac{\hat p}{2}}
\overset{3}{\bullet}
\frac{\hat\Pi_-}{2\cosh\frac{\hat p}{2}}
\nonumber\\
&\qquad\times
\bigg[\overset{4}{\bullet}
\hat C\frac{\tanh\frac{\hat p}{2}}{2i}\hat\Pi_+\hat S
\overset{5}{\bullet}+\overset{5}{\bullet}
\hat C\frac{\tanh\frac{\hat p}{2}}{2i}\hat\Pi_+\hat S
\overset{4}{\bullet}\bigg]
\frac{\hat\Pi_-}{2\cosh\frac{\hat p}{2}}
\overset{3}{\bullet}
\frac{\hat\Pi_-}{2\cosh\frac{\hat p}{2}}
\overset{2}{\bullet}
\frac{1}{\hat C}\frac{\hat\Pi_-}{2\cosh\frac{\hat p}{2}}\nonumber\\
&=-\bigg[\overset{0}{\bullet}
\frac{\tanh\frac{\hat p}{2}}{2i}\hat\Pi_+\frac{\hat S}{\hat C}
\overset{1}{\bullet}+\overset{1}{\bullet}
\frac{\tanh\frac{\hat p}{2}}{2i}\hat\Pi_+\frac{\hat S}{\hat C}
\overset{0}{\bullet}\bigg]
\frac{\hat\Pi_-}{2\cosh\frac{\hat p}{2}}\frac{1}{\hat C}
\overset{2}{\bullet}
\frac{\hat\Pi_-}{2\cosh\frac{\hat p}{2}}
\overset{3}{\bullet}
\frac{\hat\Pi_-}{2\cosh\frac{\hat p}{2}}
\nonumber\\
&\qquad\times
\bigg[\overset{4}{\bullet}
\hat S\frac{\tanh\frac{\hat p}{2}}{2i}\hat\Pi_-\hat C
\overset{5}{\bullet}+\overset{5}{\bullet}
\hat S\frac{\tanh\frac{\hat p}{2}}{2i}\hat\Pi_-\hat C
\overset{4}{\bullet}\bigg]
\frac{\hat\Pi_-}{2\cosh\frac{\hat p}{2}}
\overset{3}{\bullet}
\frac{\hat\Pi_-}{2\cosh\frac{\hat p}{2}}
\overset{2}{\bullet}
\frac{1}{\hat C}\frac{\hat\Pi_-}{2\cosh\frac{\hat p}{2}}.
\end{align}
As in the other $\widehat D_5$ quivers discussed in section \ref{D}, we bring the density operator into its representative form and obtain
\begin{align}
&\hat\rho\simeq
\frac{\tanh\frac{\hat p+s_1\hat q}{2}
+\tanh\frac{\hat p-s_1\hat q}{2}}{2}
\frac{1}{2\cosh\frac{\hat p+s_2\hat q}{2}}
\frac{1}{2\sinh\frac{\hat p+s_3\hat q}{2}}
\frac{1}{2\sinh\frac{\hat p+s_4\hat q}{2}}\nonumber\\
&\qquad\times
\frac{\tanh\frac{\hat p+s_5\hat q}{2}
+\tanh\frac{\hat p-s_5\hat q}{2}}{2}
\frac{1}{2\sinh\frac{\hat p-s_4\hat q}{2}}
\frac{1}{2\sinh\frac{\hat p-s_3\hat q}{2}}
\frac{1}{2\cosh\frac{\hat p-s_2\hat q}{2}}
\hat\Pi_\pm.
\end{align}
In certain asymptotic regions of phase space, the corresponding classical density function becomes negative, which complicates its interpretation as a classical density.
Understanding the classical limit for such gauge-group assignments remains an important open problem.
A separate unresolved issue is the ambiguity in the choice between the two chiral projections $\hat\Pi_\pm$, as discussed in \cite{MS1}.
This ambiguity deserves further clarification.

Third, when a representative density operator exists and has a well-behaved classical limit, we expect its classical limit to capture the leading large-$N$ behavior of the corresponding theory.
We also expect representative density operators to provide a useful framework for classifying different theories.
In particular, different gauge-group assignments may lead to the same representative density operator, suggesting a possible way of organizing these theories into equivalence classes at the level of their leading large-$N$ behavior.
These expectations, however, require further investigation and a more systematic justification.

Fourth, and more conceptually, we would like to understand the physical interpretation of the representative density operators.
In the ABJM theory, the rank-deformed partition functions in the open-string formalism are constructed using the undeformed density operator, which thus plays the role of a representative density operator.
It would be interesting to identify quiver theories whose density operators coincide precisely with these representative density operators.
It would also be interesting to explore possible connections between our proposal that projection operators encode fractional-brane contributions and the construction of D-brane solutions using projection operators in noncommutative field theories and string field theories \cite{GMS,HKLM,RSZ}.

In the original work \cite{GHN}, where the matrix models studied in this paper were introduced, the authors analyzed these models using folding and unfolding techniques rather than the Fermi gas formalism.
It would be interesting to clarify the relation between these two approaches and explore how insights from one approach could be used to develop the other.
Indeed, the representative density operators for the folding/unfolding pairs exhibit intriguing similarities: the operator for the $\widehat B_n$ quiver in \eqref{Bdensity} resembles that for the $\widehat D_n$ quiver in \eqref{Ddensityunitary}, while the operator for the $\widehat C_n$ quiver in \eqref{Cdensity} resembles that for the $\widehat A_n$ quiver in \eqref{Adensity}.
Also, for the $\widehat D_n$ quivers with unitary gauge groups, the coefficient of $N^{3/2}$ in the large-$N$ free energy \eqref{Zperturbative}, determined by $C$ in \eqref{Darea}, bears a resemblance to the corresponding result of the large-$N$ matrix-model analysis in \cite{CHJ}.
Through the AdS$_4$/CFT$_3$ correspondence, the latter result is related to the conjectural volume formula for the tri-Sasaki-Einstein manifold proposed in \cite{CHJ}.
These observations may provide useful clues for establishing a more precise connection between the folding/unfolding approach and the Fermi gas formalism, which we leave for future work.

One motivation for extending the analysis to more general quivers is to uncover their hidden integrability structures, including the closed-string Painlev\'e description of the partition function \cite{BGT,M,MY,BGKNT,MN9} and the open-string KP/Toda description of the Wilson-loop correlation functions \cite{JT,2pt,2DTL}.
It would be interesting to determine whether the quiver theories considered in this paper admit such integrable structures.

\appendix

\section{Linear-algebraic formulas}\label{linearalg}

\subsection{Determinant formulas}

In this appendix, we summarize several determinant formulas that are useful for developing the Fermi gas formalism for matrix models associated with affine Dynkin quivers.

\noindent
{\bf Formula [Cauchy].}
\begin{align}
\det_{N\times N}\bigg(\frac{1}{x_i+y_j}\bigg)
=\frac{\prod_{i<j}^N(x_i-x_j)\prod_{i<j}^N(y_i-y_j)}
{\prod_{i=1}^N\prod_{j=1}^N(x_i+y_j)}.
\label{Cauchy}
\end{align}

Assume $n\le N$.
We denote the set $\{1,2,\cdots,N\}$ by $[N]$ and let $\binom{[N]}{n}$ denote the set of all $n$-element subsets of $[N]$.

\noindent
{\bf Formula [Cauchy-Binet].}
Let $A$ be an $n\times N$ matrix and $B$ an $N\times n$ matrix.
For $I\in\binom{[N]}{n}$, let $A_{[n],I}$ denote the $n\times n$ submatrix of $A$ consisting of all rows and the columns indexed by $I$, and let $B_{I,[n]}$ denote the $n\times n$ submatrix of $B$ consisting of the rows indexed by $I$ and all columns.
Then
\begin{align}
\sum_{I\in\binom{[N]}{n}}\det A_{[n],I}\det B_{I,[n]}=\det (AB).
\label{CauchyBinet}
\end{align}

The corresponding integral formula is known as Andr\'eief identity.

\noindent
{\bf Formula [Andr\'eief identity].}
Let $\{A_i(x)\}_{i=1}^N$ and $\{B_j(x)\}_{j=1}^N$ be two families of integrable functions.
Then
\begin{align}
\int\frac{D^Nx}{N!}
\det\big[A_i(x_k)\big]_{i,k=1}^N
\det\big[B_j(x_k)\big]_{k,j=1}^N
=\det\bigg[\int DxA_i(x)B_j(x)\bigg]_{i,j=1}^N,
\label{Andreief}
\end{align}
where $Dx$ denotes an integration measure.

In the quantum-mechanical operator formalism, Andr\'eief identity takes a particularly useful form.
Define
\begin{align}
\Delta_{\hat{\cal O}}(x,y)
=\det_{N\times N}\langle x_i|\hat{\cal O}|y_j\rangle,\quad
Dz=\frac{dz}{2\pi}.
\end{align}
Then, Andr\'eief identity implies
\begin{align}
\int\frac{D^Nz}{N!}
\Delta_{\hat{\cal O}_1}(x,z)
\Delta_{\hat{\cal O}_2}(z,y)
=\Delta_{\hat{\cal O}_1\hat{\cal O}_2}(x,y).
\label{operatorprod}
\end{align}
Namely, integrating a product of two determinants of operator matrix elements reduces to the determinant of the matrix elements of the product of the two operators.
Consequently, when constructing the final density operator, we can replace a sequence of determinant kernels by the corresponding product of operators.

\noindent
{\bf Formula [Fredholm determinant].}
Let $K(x,y)$ be an integral kernel.
The Fredholm determinant admits the expansion
\begin{align}
\sum_{N=0}^\infty\kappa^N
\int\frac{D^Nx}{N!}\det K(x_i,x_j)
=\Det(1+\kappa K).
\label{fredholm}
\end{align}

\subsection{Pfaffian formulas}

Several determinant identities presented in the previous subsection have pfaffian analogues.
Here we collect several useful pfaffian formulas for developing the Fermi gas formalism.
To fix the notation, we first recall the definition of the pfaffian.

\noindent
{\bf Definition [pfaffian].}
Let $A$ be a $2N\times 2N$ antisymmetric matrix, $A^\text{T}=-A$.
Its pfaffian is defined by
\begin{align}
\pf A
=\frac{1}{2^N N!}
\sum_{\sigma\in S_{2N}}
\operatorname{sgn}(\sigma)
\prod_{i=1}^N
A_{\sigma(2i-1),\sigma(2i)}.
\label{pfdef}
\end{align}

For a $2N\times 2N$ antisymmetric matrix $A$ and an $N\times N$ matrix $B$, the pfaffian satisfies
\begin{align}
(\pf A)^2=\det A,\quad
\pf\begin{pmatrix}O_N&B\\-B^\text{T}&O_N\end{pmatrix}
=(-1)^{\frac{1}{2}N(N-1)}\det B.
\label{Pfdet}
\end{align}
As an analogue of the Cauchy determinant formula \eqref{Cauchy}, we also have the following pfaffian identity \cite{K} due to Schur.

\noindent
{\bf Formula [Schur].}
\begin{align}
\underset{2N}{\pf}\bigg(\frac{x_i-x_j}{x_ix_j-1}\bigg)
=\prod_{i<j}^{2N}\frac{x_i-x_j}{x_ix_j-1}.
\label{Schur}
\end{align}

Pfaffians also satisfy an identity \cite{IW} analogous to the Cauchy-Binet identity \eqref{CauchyBinet}.

\noindent
{\bf Formula [Ishikawa-Wakayama].}
Assume that $n$ is even.
Let $A$ be an $N\times N$ antisymmetric matrix and $B$ an $n\times N$ matrix.
For $I\in\binom{[N]}{n}$, let $A_I$ denote the $n\times n$ principal submatrix of $A$ indexed by $I$, and let $B_{[n],I}$ denote the $n\times n$ submatrix of $B$ consisting of all rows and the columns indexed by $I$.
Then
\begin{align}
\sum_{I\in\binom{[N]}{n}}\det B_{[n],I}\pf A_I
=\pf(BAB^\text{T}).
\end{align}

The corresponding integral identity, analogous to the Andr\'eief identity \eqref{Andreief}, is given by the following formula, generally attributed to de Bruijn \cite{dB}.

\noindent
{\bf Formula [de Bruijn identity].}
Let $A(x,x')$ be an integrable antisymmetric scalar kernel satisfying $A(x,x')=-A(x',x)$, and let $\{B_k(x)\}_{k=1}^{2N}$ be a family of integrable functions.
Then
\begin{align}
\int\frac{D^{2N}x}{(2N)!}
\det\big[B_k(x_i)\big]_{k,i=1}^{2N}
\pf\big[A(x_i,x_j)\big]_{i,j=1}^{2N}
=\pf\bigg[\int DxDx'B_k(x)A(x,x')B_l(x')\bigg]_{k,l=1}^{2N}.
\label{deBruijn}
\end{align}

For matrix models associated with affine Dynkin quivers, the Andr\'eief identity \eqref{Andreief} and the de Bruijn identity \eqref{deBruijn} (as well as the block generalizations discussed in the next subsection) are useful for combining determinants and pfaffians under integration.
As illustrated in \eqref{operatorprod} for the Andr\'eief identity, the de Bruijn identity \eqref{deBruijn} (and the block generalizations) can also be expressed in terms of operator products.
The following identity allows us to combine a product of two pfaffians into a single Fredholm determinant.

\noindent
{\bf Formula [pfaffian-pfaffian identity].}
Let $A(x,x')$ and $B(x,x')$ be antisymmetric scalar kernels satisfying $A(x,x')=-A(x',x)$ and $B(x,x')=-B(x',x)$.
Then, subject to the appropriate convergence assumptions,
\begin{align}
\sum_{N=0}^\infty\kappa^N
\int\frac{D^{2N}x}{(2N)!}
\pf\big[A(x_i,x_j)\big]_{i,j=1}^{2N}
\pf\big[B(x_i,x_j)\big]_{i,j=1}^{2N}
=\sqrt{\Det(1-\kappa AB)}.
\label{pfpf}
\end{align}

This identity is understood in the same sense as the Fredholm determinant \eqref{fredholm}.
On the left-hand side, the matrix elements in the pfaffians are the kernels $A(x_i,x_j)$ and $B(x_i,x_j)$ with $i,j\in[2N]$ and the pfaffians are finite-dimensional.
After integration, the resulting contractions can be organized in terms of the Fredholm determinant on the right-hand side.
In its expansion, traces of powers of the product kernel $AB$ appear, with all kernel products and traces defined using the integration measure $Dx$.
Since this pfaffian-pfaffian identity may be less familiar than the other identities presented above, we provide further explanation and a proof in a later subsection.

In the main text, we observe a universal pfaffian-determinant-pfaffian structure in the matrix models of the $\widehat D_n$, $\widehat B_n$, and $\widehat C_n$ quivers.
For these matrix models, we can combine multiple determinants using Andr\'eief identity \eqref{Andreief} and absorb the neighboring determinants into the terminal pfaffian by the de Bruijn identity \eqref{deBruijn}.
The resulting product of two pfaffians can then be rewritten as a Fredholm determinant using the pfaffian-pfaffian identity \eqref{pfpf}.
Thus, once the universal pfaffian-determinant-pfaffian structure has been obtained, all the matrix models of the $\widehat D_n$, $\widehat B_n$, and $\widehat C_n$ quivers can be treated within a common framework.

\subsection{Block decomposition}

The integral identities discussed so far have block generalizations.
In this subsection, we present their explicit expressions and explain how they follow from the original integral identities.
These arguments apply to many integral identities generally, although special care is needed with the sign factors.

So far, we have considered ordinary scalar kernels,
\begin{align}
\big[A(x_i,x_j)\big]_{i,j=1}^{2N}
=\big[A(x^{(i)},x^{(j)})\big]_{(i,j)\in[2N]\times[2N]},
\end{align}
without any additional matrix-valued structure.
For later use, we use superscripts rather than subscripts to label the variables, $x^{(i)}$, for simplicity and often omit them when they are not essential.
For applications to quivers, we often need analogous formulas for kernels with a $2\times 2$ block structure
\begin{align}
A&=\begin{pmatrix}A_{11}(x_1,x'_1)&A_{12}(x_1,x'_2)\\
A_{21}(x_2,x'_1)&A_{22}(x_2,x'_2)\end{pmatrix}\nonumber\\
&=\begin{pmatrix}
\big[A_{11}(x_1^{(i_1)},x_1^{(j_1)})\big]
_{(i_1,j_1)\in[N_1]\times[N_1]}&
\big[A_{12}(x_1^{(i_1)},x_2^{(j_2)})\big]
_{(i_1,j_2)\in[N_1]\times[N_2]}\\
\big[A_{21}(x_2^{(i_2)},x_1^{(j_1)})\big]
_{(i_2,j_1)\in[N_2]\times[N_1]}&
\big[A_{22}(x_2^{(i_2)},x_2^{(j_2)})\big]
_{(i_2,j_2)\in[N_2]\times[N_2]}
\end{pmatrix}.
\label{Aextend}
\end{align}
Here, we split the set of variables $\{x^{(i)}\}_{i=1}^{2N}$ into two subsets $\{x_1^{(i_1)}\}_{i_1=1}^{N_1}\sqcup\{x_2^{(i_2)}\}_{i_2=1}^{N_2}$ with $2N=N_1+N_2$.
The kernels in different blocks may be different, provided that the full $2N\times 2N$ matrix is antisymmetric.
In particular, the diagonal blocks must be antisymmetric, and the off-diagonal blocks must satisfy the corresponding transpose relation.
Similarly, we split the family of functions as
\begin{align}
B&=\begin{pmatrix}B_1^{(k)}(x_1)
&B_2^{(k)}(x_2)\end{pmatrix}\nonumber\\
&=\begin{pmatrix}\big[B_1^{(k)}(x_1^{(i_1)})\big]
_{(k,i_1)\in[2N]\times[N_1]}
&\big[B_2^{(k)}(x_2^{(i_2)})\big]
_{(k,i_2)\in[2N]\times[N_2]}\end{pmatrix}.
\label{Bextend}
\end{align}

A block-kernel version of the de Bruijn identity \eqref{deBruijn} was discussed in \cite{BK}.
For our purposes, we use a summed form that includes contributions from all possible splittings of the $2N$ variables
into two sets, with $N_1+N_2=2N$.
In our application, we need the special case in which $A_{11}=A_{22}=0$.
In this case, the block pfaffian vanishes unless $N_1=N_2=N$.
Consequently, only the term with this splitting contributes and the sum over $(N_1,N_2)$ reduces to a single term.

\noindent
{\bf Formula [block de Bruijn identity].}
For a given nonnegative integer $N$, in the above setting, we have
\begin{align}
&\sum_{\substack{N_1,N_2\ge 0\\N_1+N_2=2N}}
\int\frac{D^{N_1}{x_1}}{N_1!}\frac{D^{N_2}{x_2}}{N_2!}
\det_{2N\times 2N}
\begin{pmatrix}B_1^{(k)}(x_1)
&B_2^{(k)}(x_2)\end{pmatrix}
\underset{2N}{\pf}
\begin{pmatrix}A_{11}(x_1,x'_1)&A_{12}(x_1,x'_2)\\
A_{21}(x_2,x'_1)&A_{22}(x_2,x'_2)\end{pmatrix}\nonumber\\
&\quad=\underset{2N}{\pf}
\left[\begin{pmatrix}B_1^{(k)}&B_2^{(k)}\end{pmatrix}
\begin{pmatrix}A_{11}&A_{12}\\A_{21}&A_{22}\end{pmatrix}
\begin{pmatrix}B_1^{(l)}\\B_2^{(l)}\end{pmatrix}\right]
_{(k,l)\in[2N]\times[2N]}.
\label{blockdeBruijn}
\end{align}
Each matrix element on the right-hand side is obtained from the displayed matrix product, with integration over the contracted variables using the measures $Dx_1$ and $Dx_2$.

The pfaffian-pfaffian identity \eqref{pfpf} also admits a block generalization analogous to the generalization from \eqref{deBruijn} to \eqref{blockdeBruijn}.

\noindent
{\bf Formula [block pfaffian-pfaffian identity].}
Let $A$ and $B$ be antisymmetric block kernels of the form \eqref{Aextend}.
Then
\begin{align}
&\sum_{N=0}^\infty\kappa^{N}\!\!
\sum_{\substack{N_1,N_2\ge 0\\N_1+N_2=2N}}
\int\frac{D^{N_1}x_1}{N_1!}\frac{D^{N_2}x_2}{N_2!}
\underset{2N}{\pf}
\begin{pmatrix}A_{11}(x_1,x'_1)&A_{12}(x_1,x'_2)\\
A_{21}(x_2,x'_1)&A_{22}(x_2,x'_2)\end{pmatrix}
\underset{2N}{\pf}
\begin{pmatrix}B_{11}(x_1,x'_1)&B_{12}(x_1,x'_2)\\
B_{21}(x_2,x'_1)&B_{22}(x_2,x'_2)\end{pmatrix}
\nonumber\\
&\quad=\sqrt{\Det(1-\kappa AB)}.
\label{blockpfpf}
\end{align}
Here, the block kernels $A$ and $B$ are regarded as operators on the direct sum of the two function spaces, ${\mathcal H}_1\oplus{\mathcal H}_2$, with their product defined by matrix multiplication, including integration over the intermediate variables.
The Fredholm determinant is also understood on this direct sum space.

In the analysis of the $\widehat D_n$, $\widehat B_n$ and $\widehat C_n$ quiver matrix models, we encounter the special case in which the diagonal blocks vanish, $A_{11}=A_{22}=0$ or $B_{11}=B_{22}=0$.
In this case, the pfaffians vanish unless $N_1=N_2$, since each variable of type $x_1$ must be paired with one of type $x_2$.
Consequently, the double sum in \eqref{blockpfpf} reduces to a single sum over $N_1=N_2=N$.

The key point of our approach is to rewrite the integrand in terms of pfaffians at an early stage and then combine the resulting pfaffian-determinant-pfaffian structure using the identities presented above.
This provides a unified framework that applies naturally to quivers of types $\widehat B_n$ and $\widehat C_n$, as well as $\widehat D_n$.

For comparison, the following two formulas were listed in \cite{MN4} in constructing the Fermi gas formalism for matrix models of $\widehat D_n$ quivers.

\noindent
{\bf Formula.}
Let $B_1^{(k)}(x_i)$ and $B_2^{(k)}(x_i)$ be two families of functions.
Then,
\begin{align}
\int\frac{D^Nx}{N!}
\det\begin{pmatrix}B_1^{(k)}(x_i)\;\;B_2^{(k)}(x_i)\end{pmatrix}
=(-1)^{\frac{1}{2}N(N-1)}\pf\bigg[\int Dx\big(B_1^{(k)}(x)B_2^{(l)}(x)-B_2^{(k)}(x)B_1^{(l)}(x)\big)\bigg].
\label{detdB}
\end{align}

\noindent
{\bf Formula.}
Let $A_{ab}(x,x')$, with $a,b=1,2$, be the blocks of an antisymmetric kernel.
Let $A$ be the resulting $2N\times2N$ antisymmetric matrix consisting of four $N\times N$ blocks $A_{ab}$.
Then,
\begin{align}
\sum_{N=0}^\infty\kappa^N\int\frac{D^Nx}{N!}(-1)^{\frac{1}{2}N(N-1)}\pf A=\sqrt{\Det(1-\kappa JA)},\quad
J=\begin{pmatrix}0&1\\-1&0\end{pmatrix}.
\label{onepf}
\end{align}

These identities can be obtained as special cases of \eqref{blockdeBruijn} and \eqref{blockpfpf}.
Indeed, as in \cite{KN}, the formula \eqref{detdB} follows from \eqref{blockdeBruijn} by setting $A_{11}(x_1,x'_1)=A_{22}(x_2,x'_2)=0$ and $A_{12}(x_1^{(i)},x_2^{(j)})=\delta(x_1^{(i)}-x_2^{(j)})$.
Similarly, the formula \eqref{onepf} follows from \eqref{blockpfpf} by specializing $B_{11}(x_1,x'_1)=B_{22}(x_2,x'_2)=0$ and $B_{12}(x_1^{(i)},x_2^{(j)})=\delta(x_1^{(i)}-x_2^{(j)})$.
Here, we identify the two integration measures, $Dx_1=Dx_2=Dx$, and $\delta(x-x')$ denotes the identity kernel with respect to this measure.

Though we do not use them explicitly in our analysis, we also have similar block versions for the Andr\'eief identity \eqref{Andreief} and the Fredholm determinant \eqref{fredholm}.

\noindent
{\bf Formula [block Andr\'eief identity].}
Let $\{A_1^{(i)}(x_1)\}_{i=1}^N$, $\{A_2^{(i)}(x_2)\}_{i=1}^N$, $\{B_1^{(j)}(x_1)\}_{j=1}^N$ and $\{B_2^{(j)}(x_2)\}_{j=1}^N$ all be families of integrable functions.
Then
\begin{align}
&\sum_{\substack{N_1,N_2\ge 0\\N_1+N_2=N}}
\int\frac{D^{N_1}x_1}{N_1!}\frac{D^{N_2}x_2}{N_2!}
\det_{N\times N}
\Big(\big[A_1(x_1)\big]_{N\times N_1}\;\;
\big[A_2(x_2)\big]_{N\times N_2}\Big)
\det_{N\times N}
\begin{pmatrix}\big[B_1(x_1)\big]_{N_1\times N}\\
\big[B_2(x_2)\big]_{N_2\times N}\end{pmatrix}
\nonumber\\
&\quad=\det_{N\times N}
\bigg[\int Dx_1A_1^{(i)}(x_1)B_1^{(j)}(x_1)
+\int Dx_2A_2^{(i)}(x_2)B_2^{(j)}(x_2)\bigg]_{i,j=1}^N,
\label{blockAndreief}
\end{align}
where both $Dx_1$ and $Dx_2$ denote integration measures.

\noindent
{\bf Formula [block Fredholm determinant].}
Let $K_{ab}(x,x')$, with $a,b=1,2$, be the blocks of an integral kernel.
The Fredholm determinant of $K$ consisting of four blocks of $K_{ab}$ admits the expansion
\begin{align}
&\sum_{N_1,N_2=0}^\infty\kappa^{N_1+N_2}
\int\frac{D^{N_1}x_1}{N_1!}\frac{D^{N_2}x_2}{N_2!}
\det\bigg(\begin{matrix}\big[K_{11}(x_1,x'_1)\big]_{N_1\times N_1}&\big[K_{12}(x_1,x'_2)\big]_{N_1\times N_2}\\
\big[K_{21}(x_2,x'_1)\big]_{N_2\times N_1}&\big[K_{22}(x_2,x'_2)\big]_{N_2\times N_2}\end{matrix}\bigg)\nonumber\\
&\quad=\Det\bigg[1+\kappa\bigg(\begin{matrix}K_{11}&K_{12}\\K_{21}&K_{22}\end{matrix}\bigg)\bigg].
\label{blockfredholm}
\end{align}

These block versions \eqref{blockdeBruijn}, \eqref{blockpfpf}, \eqref{blockAndreief} and \eqref{blockfredholm} can all be derived from the original identities \eqref{deBruijn}, \eqref{pfpf}, \eqref{Andreief} and \eqref{fredholm}, respectively, by considering the integration domains as disjoint unions.
Hence, once the original identities are established, so are the block versions.
Indeed, for this purpose, let us consider the disjoint union of two integration domains, $\mathbb R_0=\mathbb R_1\sqcup\mathbb R_2$, and define the integration measure on $\mathbb R_0$ by
\begin{align}
\int_{{\mathbb R}_0}Dx=\int_{{\mathbb R}_1}Dx_1+\int_ {{\mathbb R}_2}Dx_2.
\label{intmeasure}
\end{align}
We allow the kernels and functions to take different forms on the two components of this disjoint union.
The original identities can then be rewritten in block form.

More concretely, let us pick the Andr\'eief identity \eqref{Andreief} as an example for the explanation of the block Andr\'eief identity \eqref{blockAndreief}.
Here we regard the functions $A^{(i)}(x)$ and $B^{(j)}(x)$ in \eqref{Andreief} as being defined piecewise on the disjoint union of the two integration domains, $\mathbb R_1\sqcup\mathbb R_2$, as
\begin{align}
A^{(i)}(x)
=\begin{cases}A_1^{(i)}(x),&\text{for }x\in{\mathbb R}_1,\\
A_2^{(i)}(x),&\text{for }x\in{\mathbb R}_2,\end{cases}\qquad
B^{(j)}(x)
=\begin{cases}B_1^{(j)}(x),&\text{for }x\in{\mathbb R}_1,\\
B_2^{(j)}(x),&\text{for }x\in{\mathbb R}_2.\end{cases}
\end{align}
On the left-hand side, for fixed $(N_1,N_2)$ with $N_1+N_2=N$, there are $N!/(N_1!N_2!)$ ways to assign the $N$ integration variables $\big[x^{(k)}\big]_{k=1}^N$ to the two domains ${\mathbb R}_1\sqcup{\mathbb R}_2$.
For fixed $(N_1,N_2)$, all contributions from these different assignments are identical.
Indeed, any two such assignments are related by a permutation of the integration variables, which induces a permutation of the columns in the first determinant matrix and the rows in the second determinant matrix.
Thus, the two determinants acquire the same factor $\det P=\sgn\sigma$, as seen from $\det A\to\det(AP)=\det A\det P$ and $\det B\to\det(P^\text{T}B)=\det P\det B$, and the two signs cancel.
Thus, decomposing the integration domain on the left-hand side according to the numbers $(N_1,N_2)$ of variables in the two components gives the left-hand side of \eqref{blockAndreief}. The right-hand side of \eqref{Andreief} similarly reduces to the right-hand side of \eqref{blockAndreief} by decomposing the integral over ${\mathbb R}_0={\mathbb R}_1\sqcup{\mathbb R}_2$ into the sum of integrals over its two components \eqref{intmeasure},
\begin{align}
\int_{{\mathbb R}_0}DxA(x)B(x)
=\int_{{\mathbb R}_1}Dx_1A_1(x_1)B_1(x_1)
+\int_ {{\mathbb R}_2}Dx_2A_2(x_2)B_2(x_2).
\end{align}

The same logic applies to the derivations of the block Fredholm determinant expansion \eqref{blockfredholm}, the block de Bruijn identity \eqref{blockdeBruijn} and the block pfaffian-pfaffian identity \eqref{blockpfpf} from the original identities \eqref{fredholm}, \eqref{deBruijn}, and \eqref{pfpf}, respectively.
In particular, the block pfaffian-pfaffian identity \eqref{blockpfpf} follows directly from \eqref{pfpf} by applying it to the disjoint union $\mathbb R_1\sqcup\mathbb R_2$ and decomposing the integration domain according to $(N_1,N_2)$.

The signs arising from the permutations do not affect the integrands, as explained below.
In the Fredholm determinant, the permutations act simultaneously on both rows and columns, so that
$\det(P^\text{T}KP)=(\det P)^2\det K=\det K$.
In the de Bruijn identity, the determinant acquires a factor of $\det P$ from the column permutation, while the pfaffian transforms as
$\pf A\to\pf(P^\text{T}AP)=\det P\pf A$ under the simultaneous permutation of rows and columns.
Thus, the two signs again cancel.
Finally, in the pfaffian-pfaffian identity, both pfaffians transform in the same way, and their signs cancel as well.

\subsection{Proof of pfaffian-pfaffian identity}

In this subsection, we explain the pfaffian-pfaffian identity \eqref{pfpf} in some detail.
We expand the pfaffians on the left-hand side using the definition \eqref{pfdef} and perform the integrations term by term.
The resulting contractions can be organized in terms of traces of powers of the product kernel $AB$.
We interpret the identity as an equality of formal power series in $\kappa$, with all kernel products and traces defined using the integration measure $Dx$.

For simplicity, we abbreviate $A(x_i,x_j)$ and $B(x_i,x_j)$ as $a_{i,j}$ and $b_{i,j}$, respectively.
We first check the identity explicitly through $O(\kappa^2)$, using the antisymmetry of the kernels and relabeling the integration variables to express the resulting contractions as traces.
The left-hand side is given by
\begin{align}
\text{LHS}&=1+\frac{\kappa}{2!}\int D^2xa_{1,2}b_{1,2}
\nonumber\\
&\quad
+\frac{\kappa^2}{4!}\int D^4x
(a_{1,2}a_{3,4}-a_{1,3}a_{2,4}+a_{1,4}a_{2,3})
(b_{1,2}b_{3,4}-b_{1,3}b_{2,4}+b_{1,4}b_{2,3})+O(\kappa^3)
\nonumber\\
&=1+\frac{\kappa}{2!}\big({-\Tr[AB]}\big)
+\frac{\kappa^2}{4!}\big(3(\Tr[AB])^2-6\Tr[(AB)^2]\big)+O(\kappa^3),
\label{pfpf12}
\end{align}
where the integrals are rewritten in terms of contractions of the kernel indices.
For example, one of the cross terms at $O(\kappa^2)$ gives
$a_{1,4}a_{2,3}b_{1,2}b_{3,4}
=a_{1,4}(-b_{4,3})(-a_{3,2})(-b_{2,1})\to-\Tr[(AB)^2]$.
The right-hand side is given by
\begin{align}
\text{RHS}
=\exp\Big(\frac{1}{2}\Tr\log(1-\kappa AB)\Big)
=\exp\Big({-\frac{\kappa}{2}\Tr[AB]-\frac{\kappa^2}{4}\Tr[(AB)^2]+O(\kappa^3)}\Big),
\end{align}
which coincides with \eqref{pfpf12}.

For the proof, we first expand the pfaffians on the left-hand side using \eqref{pfdef} and use the symmetry of the integration to fix one of the permutations,
\begin{align}
&\sum_{N=0}^\infty\kappa^N
\int\frac{D^{2N}x}{(2N)!}\,
\underset{2N}{\pf}\big[a_{i,j}\big]
\underset{2N}{\pf}\big[b_{i,j}\big]
\nonumber\\
&=\sum_{N=0}^\infty\kappa^N
\int\frac{D^{2N}x}{(2N)!}\frac{1}{(2^NN!)^2}
\sum_{\sigma\in S_{2N}}\operatorname{sgn}(\sigma)
\sum_{\tau\in S_{2N}}\operatorname{sgn}(\tau)
\prod_{i=1}^Na_{\sigma(2i-1),\sigma(2i)}
\prod_{j=1}^Nb_{\tau(2j-1),\tau(2j)}
\nonumber\\
&=\sum_{N=0}^\infty\kappa^N
\int\frac{D^{2N}x}{(2N)!}\frac{1}{(2^NN!)^2}
(2N)!
\sum_{\tau\in S_{2N}}\operatorname{sgn}(\tau)
\prod_{i=1}^Na_{2i-1,2i}
\prod_{j=1}^Nb_{\tau(2j-1),\tau(2j)}.
\label{trivialize}
\end{align}
Then, it remains to count the permutations $\tau\in S_{2N}$, or equivalently, the index assignments in $\prod_{j=1}^Nb_{\tau(2j-1),\tau(2j)}$, that give rise to $\prod_\ell(\Tr[(AB)^\ell])^{N_\ell}$ with $\sum_\ell\ell N_\ell=N$ after contracting the indices of the $N$ pairs of $a_{i,j}$ and $b_{i,j}$ alternatingly.

We now explain how this counting problem can be organized in terms of cycle structures.
Recall that the $A$-pairing is fixed as $(1,2),(3,4),\cdots,(2N-1,2N)$ in $\prod_{i=1}^Na_{2i-1,2i}$ \eqref{trivialize}, while each permutation $\tau$ specifies a $B$-pairing through $\prod_{j=1}^Nb_{\tau(2j-1),\tau(2j)}$.
The union of these two pairings decomposes into disjoint alternating cycles, whose edges alternate between the $A$- and $B$-pairings.
A cycle containing $\ell$ edges from each pairing gives, after contracting the indices, a factor of $\Tr[(AB)^\ell]$, up to its sign.
Thus, if $N_\ell$ denotes the number of cycles containing $\ell$ $A$-edges (and hence $\ell$ $B$-edges), then $\sum_\ell\ell N_\ell=N$.
The desired organization of the permutation sum is therefore reduced to counting the $B$-pairings with each prescribed cycle structure.

We first count the possible cycle decompositions of the $N$ labeled $A$-pairs, temporarily ignoring the $B$-pairing.
For a prescribed sequence $(N_1,N_2,\cdots)$, the number of such decompositions is $N!/\prod_\ell(\ell^{N_\ell}N_\ell!)$.
Indeed, $N!$ orders the $N$ objects, while $\ell^{N_\ell}$ removes the overcounting due to cyclic rotations of cycles of length $\ell$, and $N_\ell!$ removes the overcounting due to permutations of cycles of equal length.
This is precisely the size of the conjugacy class in $S_N$ with cycle multiplicities $N_\ell$.

For each cycle of length $\ell$, the $B$-pairing can be chosen in $2^{\ell-1}$ ways to connect the neighboring $A$-pairs into an alternating cycle.
To see this, fix one of the two indices in the first $A$-pair to be connected to the next $A$-pair along the cycle.
For each of the remaining $\ell-1$ $A$-pairs, choose which index is connected to the preceding pair; the other index is then connected to the following pair.
The final connection is fixed by the cyclic closure.
Consequently, the number of $B$-pairings with the prescribed cycle structure is $[N!/\prod_\ell(\ell^{N_\ell}N_\ell!)][\prod_\ell(2^{\ell-1})^{N_\ell}]$.

Finally, each $B$-pairing is represented by $2^NN!$ permutations $\tau$ in the pfaffian expansion:
the $N$ pairs can be ordered in $N!$ ways and the two indices within each pair can be exchanged independently.
Hence, the number of permutations $\tau$ associated with a prescribed cycle structure is $[N!/\prod_\ell(\ell^{N_\ell}N_\ell!)][\prod_\ell(2^{\ell-1})^{N_\ell}][2^NN!]$.

As a consistency check, summing this expression over all cycle structures gives $(2N)!$, as required:
\begin{align}
\sum_{\begin{subarray}{c}N_1,N_2,\cdots\ge 0\\\sum_\ell\ell N_\ell=N\end{subarray}}
\frac{N!}{\prod_\ell\ell^{N_\ell}N_\ell!}\cdot\prod_\ell(2^{\ell-1})^{N_\ell}
\cdot 2^NN!=(2N)!.
\end{align}
This follows from the generating function
\begin{align}
\sum_{N=0}^\infty\kappa^N
\sum_{\begin{subarray}{c}N_1,N_2,\cdots\ge 0\\\sum_\ell\ell N_\ell=N\end{subarray}}
\prod_{\ell\ge 1}\frac{(2^{\ell-1})^{N_\ell}}{\ell^{N_\ell}N_\ell!}
=\prod_{\ell\ge 1}\exp\bigg(\frac{2^{\ell-1}\kappa^\ell}{\ell}\bigg)
=\frac{1}{\sqrt{1-2\kappa}}
=\sum_{N=0}^\infty\frac{(2N)!}{2^N(N!)^2}\kappa^N.
\end{align}

We now examine the signs of the contributions and show that all permutations giving rise to the same product of traces have the same sign.
The sign of a term in the pfaffian expansion is the product of the permutation sign and the signs arising from the antisymmetry of the kernels.
For a fixed $B$-pairing, the $N!$ permutations that reorder its pairs give identical signed contributions.
Moreover, exchanging the two indices within any $B$-pair changes both the permutation sign and the sign of the corresponding kernel, leaving their product invariant.
Thus, all permutations representing the same $B$-pairing give the same signed contribution.

Next, for each cycle of length $\ell$, the signed contributions are the same for all $2^{\ell-1}$ choices of $B$-pairing.
To see this, consider changing a $B$-pairing from the standard contraction of neighboring $A$-indices.
Each such change can be implemented by exchanging the two indices of an $A$-pair in the corresponding contraction.
This exchange gives a minus sign from the permutation, which is canceled by the minus sign from the antisymmetry of the corresponding $A$-kernel.
After relabeling the dummy indices and restoring the original ordering of the $A$-indices, we obtain exactly the same term as before the change.
Hence, the signed contribution is independent of the choice of $B$-pairing.

Finally, the signs associated with permutations of the $N$ fixed $A$-pairs are constant within each conjugacy class of $S_N$.
Thus, the combined signs can be determined from a contraction corresponding to the standard contraction for each cycle structure.

For this reason, we can investigate the sign using the standard contraction, in which the $A$-indices are contracted only between neighboring pairs, $a_{1,2}a_{3,4}\cdots a_{2\ell-1,2\ell}$.
The corresponding term is
\begin{align}
a_{1,2}b_{2,3}a_{3,4}b_{4,5}\cdots a_{2\ell-1,2\ell}b_{2\ell,1}.
\end{align}
Here, the permutation $\tau$ maps $\{1,2,3,4,\cdots,2\ell-1,2\ell\}$ to $\{2,3,4,\cdots,2\ell-1,2\ell,1\}$ and therefore always has a negative sign.
Collecting the signs over all the contractions, we obtain $\prod_\ell(-1)^{N_\ell}$.

Combining the combinatorial factors and signs, we obtain
\begin{align}
&\sum_{N=0}^\infty\kappa^N
\int\frac{D^{2N}x}{(2N)!}\,
\underset{2N}{\pf}\big[a_{i,j}\big]
\underset{2N}{\pf}\big[b_{i,j}\big]
\nonumber\\
&=\sum_{N=0}^\infty\kappa^N
\frac{1}{(2^NN!)^2}
\sum_{\begin{subarray}{c}N_1,N_2,\cdots\ge 0\\\sum_\ell\ell N_\ell=N\end{subarray}}
\bigg[\frac{N!}{\prod_\ell\ell^{N_\ell}N_\ell!}\cdot\prod_\ell(2^{\ell-1})^{N_\ell}\cdot 2^NN!\bigg]
\prod_\ell(-1)^{N_\ell}\prod_\ell(\Tr[(AB)^\ell])^{N_\ell}
\nonumber\\
&=\sum_{N=0}^\infty
\sum_{\begin{subarray}{c}N_1,N_2,\cdots\ge 0\\\sum_\ell\ell N_\ell=N\end{subarray}}
\prod_\ell\frac{1}{N_\ell!}
\bigg({-\frac{\kappa^\ell\Tr[(AB)^\ell]}{2\ell}}\bigg)^{N_\ell}.
\end{align}
By reorganizing the sum according to the cycle multiplicities $N_\ell$ respecting $\sum_\ell\ell N_\ell=N$, it reduces to
\begin{align}
&\sum_{N=0}^\infty\kappa^N
\int\frac{D^{2N}x}{(2N)!}\,
\underset{2N}{\pf}A
\underset{2N}{\pf}B
=\prod_{\ell=1}^\infty\sum_{N_\ell=0}^\infty
\frac{1}{N_\ell!}
\bigg({-\frac{\kappa^\ell\Tr[(AB)^\ell]}{2\ell}}\bigg)^{N_\ell}
=\prod_{\ell=1}^\infty\exp\bigg({-\frac{\kappa^\ell\Tr[(AB)^\ell]}{2\ell}}\bigg)\nonumber\\
&=\exp\bigg(\frac{1}{2}\Tr[\log(1-\kappa AB)]\bigg)
=\sqrt{\Det(1-\kappa AB)}.
\end{align}
This completes the proof.

As explained in the previous subsection, the block pfaffian-pfaffian identity \eqref{blockpfpf} follows from the original identity \eqref{pfpf} by regarding the integration domain as the disjoint union of two domains associated with the variables $x_1$ and $x_2$.

\section{Quantum-mechanical formulas}\label{qm}

\subsection{Matrix elements}

In this appendix, we summarize the quantum-mechanical formulas used throughout the paper.
We begin by specifying our conventions for quantum mechanics, with the coordinate $\hat q$ and momentum $\hat p$ operators satisfying the commutation relation
\begin{align}
[\hat q,\hat p]=2\pi ik.
\end{align}
We use the coordinate eigenstates $|q\rangle$ and the momentum eigenstates $|p\rangle\!\rangle$ normalized as
\begin{align}
&\langle q|q'\rangle=2\pi\delta(q-q'),\quad
\int\frac{dq}{2\pi}|q\rangle\langle q|=1,\quad
\langle q|p\rangle\!\rangle=\frac{e^{\frac{iqp}{2\pi k}}}{\sqrt{k}},\nonumber\\
&\langle\!\langle p|p'\rangle\!\rangle=2\pi\delta(p-p'),\quad
\int\frac{dp}{2\pi}|p\rangle\!\rangle\langle\!\langle p|=1,\quad
\langle\!\langle p|q\rangle=\frac{e^{-\frac{iqp}{2\pi k}}}{\sqrt{k}}.
\end{align}
Also, we introduce the reflection operator $\hat R$, defined by $\hat R|q\rangle=|{-q}\rangle$.
By studying the matrix elements, we obtain the transformations under hermitian conjugation, transposition and reflection,
\begin{align}
&\hat q^\dagger=\hat q,\quad
\hat p^\dagger=\hat p,\quad
\hat R^\dagger=\hat R,\quad
\hat q^\text{T}=\hat q,\quad
\hat p^\text{T}=-\hat p,\quad
\hat R^\text{T}=\hat R,\quad
\nonumber\\
&\hat R\hat q\hat R=-\hat q,\quad
\hat R\hat p\hat R=-\hat p.
\label{transpose}
\end{align}

Using Fourier transforms, we obtain the following formulas.
Some of these require special care in their interpretation.
The Fourier transform of $(\cosh\frac{\hat p}{2})^{-1}$ is regular, whereas that of $(\sinh\frac{\hat p}{2})^{-1}$ must be interpreted in the principal-value sense because of its singularity at the origin.
The Fourier transform of $\tanh\frac{\hat p}{2}$ must be understood in the sense of distributions, while that of $\coth\frac{\hat p}{2}$ requires both prescriptions.
In particular, we mainly focus on $(\cosh\frac{\hat p}{2})^{-1}$ and $\tanh\frac{\hat p}{2}$ and their generalizations,
\begin{align}
&\langle\mu|\frac{1}{2\cosh\frac{\hat p}{2}}|\nu\rangle
=\frac{1}{k}\frac{1}{2\cosh\frac{\mu-\nu}{2k}},
\nonumber\\
&\langle\mu|\frac{\hat\Pi_-}{2\cosh\frac{\hat p}{2}}|\nu\rangle
=\frac{1}{2k}\frac{(2\sinh\frac{\mu}{2k})(2\sinh\frac{\nu}{2k})}{(2\cosh\frac{\mu-\nu}{2k})(2\cosh\frac{\mu+\nu}{2k})},
\nonumber\\
&\langle\mu|\frac{\hat\Pi_+}{2\cosh\frac{\hat p}{2}}|\nu\rangle
=\frac{1}{2k}\frac{(2\cosh\frac{\mu}{2k})(2\cosh\frac{\nu}{2k})}{(2\cosh\frac{\mu-\nu}{2k})(2\cosh\frac{\mu+\nu}{2k})},
\label{sech}\\
&\langle\mu|\frac{\tanh\frac{\hat p}{2}}{2i}|\nu\rangle
=\frac{1}{k}\frac{1}{2\sinh\frac{\mu-\nu}{2k}},
\nonumber\\
&\langle\mu|\frac{\tanh\frac{\hat p}{2}}{2i}\hat\Pi_-|\nu\rangle
=\langle\mu|\hat\Pi_+\frac{\tanh\frac{\hat p}{2}}{2i}|\nu\rangle
=\frac{1}{2k}\frac{(2\cosh\frac{\mu}{2k})(2\sinh\frac{\nu}{2k})}{(2\sinh\frac{\mu-\nu}{2k})(2\sinh\frac{\mu+\nu}{2k})},
\nonumber\\
&\langle\mu|\frac{\tanh\frac{\hat p}{2}}{2i}\hat\Pi_+|\nu\rangle
=\langle\mu|\hat\Pi_-\frac{\tanh\frac{\hat p}{2}}{2i}|\nu\rangle
=\frac{1}{2k}\frac{(2\sinh\frac{\mu}{2k})(2\cosh\frac{\nu}{2k})}{(2\sinh\frac{\mu-\nu}{2k})(2\sinh\frac{\mu+\nu}{2k})},
\end{align}
which appear in the $\widehat D_n$ quivers and are particularly useful for analyzing the classical limit.
We also prepare formulas for $(\sinh\frac{\hat p}{2})^{-1}$ and $\coth\frac{\hat p}{2}$ as supplements useful for computing various matrix elements.
\begin{align}
&\langle\mu|\frac{-i}{2\sinh\frac{\hat p}{2}}|\nu\rangle
=\frac{1}{k}\frac{\tanh\frac{\mu-\nu}{2k}}{2},
\nonumber\\
&\langle\mu|\frac{i}{2\sinh\frac{\hat p}{2}}\hat\Pi_-|\nu\rangle
=\langle\mu|\hat\Pi_+\frac{i}{2\sinh\frac{\hat p}{2}}|\nu\rangle
=\frac{1}{2k}\frac{2\sinh\frac{\nu}{k}}{(2\cosh\frac{\mu-\nu}{2k})(2\cosh\frac{\mu+\nu}{2k})},
\nonumber\\
&\langle\mu|\frac{-i}{2\sinh\frac{\hat p}{2}}\hat\Pi_+|\nu\rangle
=\langle\mu|\hat\Pi_-\frac{-i}{2\sinh\frac{\hat p}{2}}|\nu\rangle
=\frac{1}{2k}\frac{2\sinh\frac{\mu}{k}}{(2\cosh\frac{\mu-\nu}{2k})(2\cosh\frac{\mu+\nu}{2k})},\nonumber\\
&\langle\mu|\frac{\coth\frac{\hat p}{2}}{2i}|\nu\rangle
=\frac{1}{k}\frac{\coth\frac{\mu-\nu}{2k}}{2},
\nonumber\\
&\langle\mu|\frac{\coth\frac{\hat p}{2}}{2i}\hat\Pi_-|\nu\rangle
=\langle\mu|\hat\Pi_+\frac{\coth\frac{\hat p}{2}}{2i}|\nu\rangle
=\frac{1}{2k}\frac{2\sinh\frac{\nu}{k}}{(2\sinh\frac{\mu-\nu}{2k})(2\sinh\frac{\mu+\nu}{2k})},
\nonumber\\
&\langle\mu|\frac{\coth\frac{\hat p}{2}}{2i}\hat\Pi_+|\nu\rangle
=\langle\mu|\hat\Pi_-\frac{\coth\frac{\hat p}{2}}{2i}|\nu\rangle
=\frac{1}{2k}\frac{2\sinh\frac{\mu}{k}}{(2\sinh\frac{\mu-\nu}{2k})(2\sinh\frac{\mu+\nu}{2k})}.
\end{align}

\subsection{Complementary projection operators}

In \cite{MS1}, an operator-exchange formula \eqref{SCproj} was derived in the study of the $\widehat A_1$ quiver with gauge group $\text{O}(2N)\times\text{USp}(2N)$.
This operator exchange gives rise to an additional term that can be combined into a projection operator.
Subsequently, \cite{MN5} clarified that the density operator can be expressed in terms of the chiral projection $\hat\Pi_+$ of the ABJM theory with gauge group $\text{U}(N)\times\text{U}(N+1)$.
This motivates us to interpret the additional projection operator as contributions associated with rank differences and to expect that they do not affect the leading behavior in the large-$N$ limit.

In what follows, we derive further relations of this type that are useful for studying the matrix models associated with the quivers considered in this paper:
\begin{align}
&\frac{1}{\hat C}\frac{1}{2\cosh\frac{\hat p}{2}}\hat S
=\frac{i}{2\sinh\frac{\hat p}{2}}
\big[{\textstyle 1-|0\rangle\sqrt{k}\langle\!\langle 0|}\big]
\simeq\frac{i}{2\sinh\frac{\hat p}{2}},\nonumber\\
&\frac{1}{\hat S}\frac{1}{2\cosh\frac{\hat p}{2}}\hat C
=\frac{i}{2\sinh\frac{\hat p}{2}}
\big[{\textstyle 1-\cosh\frac{\hat p}{2}|0\rangle\sqrt{k}\langle\!\langle 0|}\big]
\simeq\frac{i}{2\sinh\frac{\hat p}{2}},\nonumber\\
&\frac{1}{\hat C}\frac{-i}{2\sinh\frac{\hat p}{2}}\hat S
=\frac{1}{2\cosh\frac{\hat p}{2}}
\big[{\textstyle 1-|0\rangle\sqrt{k}\langle\!\langle 0|\cosh\frac{\hat q}{2k}}\big]
\simeq\frac{1}{2\cosh\frac{\hat p}{2}},\nonumber\\
&\frac{1}{\hat S}\frac{-i}{2\sinh\frac{\hat p}{2}}\hat C
=\frac{1}{2\cosh\frac{\hat p}{2}}
\big[{\textstyle 1+i\sinh\frac{\hat p}{2}|0\rangle\sqrt{k}\langle\!\langle 0|\sinh\frac{\hat q}{2k}}\big]
\simeq\frac{1}{2\cosh\frac{\hat p}{2}},\nonumber\\
&\hat S\frac{1}{2\cosh\frac{\hat p}{2}}\frac{1}{\hat C}
=\big[{\textstyle 1-|0\rangle\!\rangle\sqrt{k}\langle 0|}\big]
\frac{-i}{2\sinh\frac{\hat p}{2}}
\simeq\frac{-i}{2\sinh\frac{\hat p}{2}},\nonumber\\
&\hat C\frac{1}{2\cosh\frac{\hat p}{2}}\frac{1}{\hat S}
=\big[{\textstyle 1-|0\rangle\!\rangle\sqrt{k}\langle 0|\cosh\frac{\hat p}{2}}\big]
\frac{-i}{2\sinh\frac{\hat p}{2}}
\simeq\frac{-i}{2\sinh\frac{\hat p}{2}},\nonumber\\
&\hat S\frac{i}{2\sinh\frac{\hat p}{2}}\frac{1}{\hat C}
=\big[{\textstyle 1-\cosh\frac{\hat q}{2k}|0\rangle\!\rangle\sqrt{k}\langle 0|}\big]
\frac{1}{2\cosh\frac{\hat p}{2}}
\simeq\frac{1}{2\cosh\frac{\hat p}{2}},\nonumber\\
&\hat C\frac{i}{2\sinh\frac{\hat p}{2}}\frac{1}{\hat S}
=\big[{\textstyle 1-i\sinh\frac{\hat q}{2k}|0\rangle\!\rangle\sqrt{k}\langle 0|\sinh\frac{\hat p}{2}}\big]
\frac{1}{2\cosh\frac{\hat p}{2}}
\simeq\frac{1}{2\cosh\frac{\hat p}{2}}.
\label{proj}
\end{align}
For $\widehat B_n$ quivers, we also need the corresponding relations involving hyperbolic tangent and cotangent functions,
\begin{align}
\frac{1}{\hat C}\frac{\tanh\frac{\hat p}{2}}{2i}\hat C
&=\frac{\coth\frac{\hat p}{2}}{2i}
\big[{\textstyle 1-(\cosh\frac{\hat p}{2})^{-1}|0\rangle\sqrt{k}\langle\!\langle 0|}\big]
\simeq\frac{\coth\frac{\hat p}{2}}{2i},\nonumber\\
\frac{1}{\hat S}\frac{\tanh\frac{\hat p}{2}}{2i}\hat S
&=\frac{\coth\frac{\hat p}{2}}{2i}
\big[{\textstyle 1-|0\rangle\sqrt{k}\langle\!\langle 0|}\big]
\simeq\frac{\coth\frac{\hat p}{2}}{2i},\nonumber\\
\frac{1}{\hat C}\frac{\coth\frac{\hat p}{2}}{2i}\hat C
&=\frac{\tanh\frac{\hat p}{2}}{2i}
\big[{\textstyle 1-i(\sinh\frac{\hat p}{2})^{-1}|0\rangle\sqrt{k}\langle\!\langle 0|\sinh\frac{\hat q}{2k}}\big]
\simeq\frac{\tanh\frac{\hat p}{2}}{2i},\nonumber\\
\frac{1}{\hat S}\frac{\coth\frac{\hat p}{2}}{2i}\hat S
&=\frac{\tanh\frac{\hat p}{2}}{2i}
\big[{\textstyle 1-|0\rangle\sqrt{k}\langle\!\langle 0|\cosh\frac{\hat q}{2k}}\big]
\simeq\frac{\tanh\frac{\hat p}{2}}{2i},\nonumber\\
\hat C\frac{\tanh\frac{\hat p}{2}}{2i}\frac{1}{\hat C}
&=\big[{\textstyle 1-|0\rangle\!\rangle\sqrt{k}\langle 0|(\cosh\frac{\hat p}{2})^{-1}}\big]
\frac{\coth\frac{\hat p}{2}}{2i}
\simeq\frac{\coth\frac{\hat p}{2}}{2i},\nonumber\\
\hat S\frac{\tanh\frac{\hat p}{2}}{2i}\frac{1}{\hat S}
&=\big[{\textstyle 1-|0\rangle\!\rangle\sqrt{k}\langle 0|}\big]
\frac{\coth\frac{\hat p}{2}}{2i}
\simeq\frac{\coth\frac{\hat p}{2}}{2i},\nonumber\\
\hat C\frac{\coth\frac{\hat p}{2}}{2i}\frac{1}{\hat C}
&=\big[{\textstyle 1+i\sinh\frac{\hat q}{2k}|0\rangle\!\rangle\sqrt{k}\langle 0|(\sinh\frac{\hat p}{2})^{-1}}\big]
\frac{\tanh\frac{\hat p}{2}}{2i}
\simeq\frac{\tanh\frac{\hat p}{2}}{2i},\nonumber\\
\hat S\frac{\coth\frac{\hat p}{2}}{2i}\frac{1}{\hat S}
&=\big[{\textstyle 1-\cosh\frac{\hat q}{2k}|0\rangle\!\rangle\sqrt{k}\langle 0|}\big]
\frac{\tanh\frac{\hat p}{2}}{2i}
\simeq\frac{\tanh\frac{\hat p}{2}}{2i}.
\label{tanhproj}
\end{align}
Since we expect these projection operators to have no effect on the leading large-$N$ behavior, we use $\simeq$ to denote the expressions obtained by omitting them.
As explained around \eqref{SCproj}, these identities can be motivated by first considering the relations with $\simeq$ and clearing the denominators.
The exact relations can then be verified by evaluating the matrix elements of both sides in the position basis.
The operators enclosed in square brackets in the expressions above formally satisfy the defining property of projection operators.
In particular, the formal manipulations involve the identities
$\textstyle(\sinh\frac{\hat q}{2k})(\sinh\frac{\hat p}{2})^{\pm 1}
=\pm i(\cosh\frac{\hat p}{2})^{\pm 1}(\cosh\frac{\hat q}{2k})$,
$(\sinh\frac{\hat p}{2})^{\pm 1}(\sinh\frac{\hat q}{2k})
=\mp i(\cosh\frac{\hat q}{2k})(\cosh\frac{\hat p}{2})^{\pm 1}$.
These identities should be understood as formal relations, since their exact operator versions may involve additional contributions associated with zero modes.
We do not investigate these contributions further and use the identities only in the sense of formal manipulations, without providing a rigorous analytic justification.

For later use, we summarize several relations that follow from repeated applications of \eqref{proj}:
\begin{align}
(\hat S\hat C)^{\pm 1}\frac{1}{2\cosh\frac{\hat p}{2}}(\hat S\hat C)^{\mp 1}
\simeq\frac{-1}{2\cosh\frac{\hat p}{2}},\quad
\frac{\hat S}{\hat C}\frac{1}{2\cosh\frac{\hat p}{2}}\frac{\hat S}{\hat C}
\simeq\frac{+1}{2\cosh\frac{\hat p}{2}}.
\label{efficientproj}
\end{align}
We also obtain the following relation from \eqref{tanhproj}:
\begin{align}
\frac{\hat S}{\hat C}\frac{\tanh\frac{\hat p}{2}}{2i}\simeq\frac{\tanh\frac{\hat p}{2}}{2i}\frac{\hat S}{\hat C},
\label{efficienttanhproj}
\end{align}
where the last relation is especially useful in studying the representative density operators for $\widehat B_n$ quivers.

\section{Operators for $\widehat D_n$ and $\widehat B_n$ quivers}\label{DOSp}

In this appendix, we present the building blocks of the density operators for the branching nodes of $\widehat D_n$ quivers with orthosymplectic gauge groups.
The same building blocks are used for the $\widehat B_n$ quivers, which share a similar structure.
The integrands for the various quivers and gauge-group assignments can be expressed in terms of determinants as
\begin{align}
&\cdots-\fbox{$D$}\begin{matrix}\rotatebox[origin=c]{30}{$-$}\fbox{$C$}\\[6pt]\rotatebox[origin=c]{-30}{$-$}\fbox{$C$}\end{matrix}\;
=\frac{V_\pm^{(2N)}(\lambda)
\big[V_\pm^{(N)}(\nu)\big]^2
\big[V_\pm^{(N)}(\bar\nu)\big]^2
\prod_{j=1}^N(2\sinh\nu_j)^2(2\sinh\bar\nu_j)^2}
{2^{3N}H_\pm^{(2N,N)}(\lambda,\nu)
H_\pm^{(2N,N)}(\lambda,\bar\nu)}\nonumber\\
&\qquad=(-1)^{\frac{1}{2}N(N-1)}
\det_{2N\times 2N}\bigg(\frac{2\sinh\widetilde\nu_J}{2(2\cosh\lambda_I+2\cosh\widetilde\nu_J)}\biggr)
\det_{N\times N}\bigg(\frac{(2\sinh\nu_i)(2\sinh\bar\nu_j)}{2(2\cosh\nu_i-2\cosh\bar\nu_j)}\bigg)
\nonumber\\
&\qquad\to(-1)^{\frac{1}{2}N(N-1)}
\det_{2N\times 2N}\langle\lambda_I|
\hat{\cal O}_{D<\begin{subarray}{l}C\\C\end{subarray}}
|\widetilde\nu_J\rangle
\det_{N\times N}\langle\nu_i|
\hat{\cal O}_{\begin{subarray}{l}C\\C\end{subarray}}
|\bar\nu_j\rangle,\\
&\cdots-\fbox{$B$}\begin{matrix}\rotatebox[origin=c]{30}{$-$}\fbox{$C$}\\[6pt]\rotatebox[origin=c]{-30}{$-$}\fbox{$C$}\end{matrix}\;
=\frac{V_\pm^{(2N)}(\lambda)\prod_{I=1}^{2N}(2\sinh\frac{\lambda_I}{2})
\big[V_\pm^{(N)}(\nu)\big]^2
\big[V_\pm^{(N)}(\bar\nu)\big]^2
\prod_{j=1}^N(2\sinh\nu_j)^2(2\sinh\bar\nu_j)^2}
{2^{3N}H_\pm^{(2N,N)}(\lambda,\nu)
H_\pm^{(2N,N)}(\lambda,\bar\nu)
\prod_{j=1}^N(2\cosh\frac{\nu_j}{2})
(2\cosh\frac{\bar\nu_j}{2})}\nonumber\\
&\qquad=(-1)^{\frac{1}{2}N(N-1)}
\det_{2N\times 2N}\bigg(\frac{(2\sinh\frac{\lambda_I}{2})(2\sinh\frac{\widetilde\nu_J}{2})}{2(2\cosh\lambda_I+2\cosh\widetilde\nu_J)}\bigg)
\det_{N\times N}\bigg(\frac{(2\sinh\nu_i)(2\sinh\bar\nu_j)}{2(2\cosh\nu_i-2\cosh\bar\nu_j)}\bigg)
\nonumber\\
&\qquad\to(-1)^{\frac{1}{2}N(N-1)}
\det_{2N\times 2N}\langle\lambda_I|
\hat{\cal O}_{B<\begin{subarray}{l}C\\C\end{subarray}}
|\widetilde\nu_J\rangle
\det_{N\times N}\langle\nu_i|
\hat{\cal O}_{\begin{subarray}{l}C\\C\end{subarray}}
|\bar\nu_j\rangle,\\
&\cdots-\fbox{$C$}\begin{matrix}\rotatebox[origin=c]{30}{$-$}\fbox{$D$}\\[6pt]\rotatebox[origin=c]{-30}{$-$}\fbox{$D$}\end{matrix}\;
=\frac{V_\pm^{(2N)}(\lambda)
\prod_{I=1}^{2N}(2\sinh\lambda_I)
\big[V_\pm^{(N)}(\nu)\big]^2
\big[V_\pm^{(N)}(\bar\nu)\big]^2}
{2^{3N}H_\pm^{(2N,N)}(\lambda,\nu)
H_\pm^{(2N,N)}(\lambda,\bar\nu)}\nonumber\\
&\qquad=(-1)^{\frac{1}{2}N(N-1)}
\det_{2N\times 2N}\bigg(\frac{2\sinh\lambda_I}{2(2\cosh\lambda_I+2\cosh\widetilde\nu_J)}\bigg)
\det_{N\times N}\bigg(\frac{1}{2(2\cosh\nu_i-2\cosh\bar\nu_j)}\bigg)
\nonumber\\
&\qquad\to(-1)^{\frac{1}{2}N(N-1)}
\det_{2N\times 2N}\langle\lambda_I|
\hat{\cal O}_{C<\begin{subarray}{l}D\\D\end{subarray}}
|\widetilde\nu_J\rangle
\det_{N\times N}\langle\nu_i|
\hat{\cal O}_{\begin{subarray}{l}D\\D\end{subarray}}
|\bar\nu_j\rangle,\\
&\cdots-\fbox{$C$}\begin{matrix}\rotatebox[origin=c]{30}{$-$}\fbox{$B$}\\[6pt]\rotatebox[origin=c]{-30}{$-$}\fbox{$B$}\end{matrix}\;
=\frac{V_\pm^{(2N)}(\lambda)
\prod_{I=1}^{2N}(2\sinh\lambda_I)
\big[V_\pm^{(N)}(\nu)\big]^2
\big[V_\pm^{(N)}(\bar\nu)\big]^2
\prod_{j=1}^N(2\sinh\frac{\nu_j}{2})^2
(2\sinh\frac{\bar\nu_j}{2})^2}
{2^{3N}H_\pm^{(2N,N)}(\lambda,\nu)
H_\pm^{(2N,N)}(\lambda,\bar\nu)
\prod_{I=1}^{2N}(2\cosh\frac{\lambda_I}{2})^2}\nonumber\\
&\qquad=(-1)^{\frac{1}{2}N(N-1)}
\det_{2N\times 2N}
\bigg(\frac{(\tanh\frac{\lambda_I}{2})(2\sinh\frac{\widetilde\nu_J}{2})}{2(2\cosh\lambda_I+2\cosh\widetilde\nu_J)}\bigg)
\det_{N\times N}
\bigg(\frac{(2\sinh\frac{\nu_i}{2})(2\sinh\frac{\bar\nu_j}{2})}
{2(2\cosh\nu_i-2\cosh\bar\nu_j)}\bigg)\nonumber\\
&\qquad\to(-1)^{\frac{1}{2}N(N-1)}
\det_{2N\times 2N}\langle\lambda_I|
\hat{\cal O}_{C<\begin{subarray}{l}B\\B\end{subarray}}
|\widetilde\nu_J\rangle
\det_{N\times N}\langle\nu_i|
\hat{\cal O}_{\begin{subarray}{l}B\\B\end{subarray}}
|\bar\nu_j\rangle,\\
&\cdots-\fbox{$C$}\begin{matrix}\rotatebox[origin=c]{30}{$-$}\fbox{$D$}\\[6pt]\rotatebox[origin=c]{-30}{$-$}\fbox{$B$}\end{matrix}\;
=\frac{V_\pm^{(2N)}(\lambda)
\prod_{I=1}^{2N}(2\sinh\lambda_I)
\big[V_\pm^{(N)}(\nu)\big]^2
\big[V_\pm^{(N)}(\bar\nu)\big]^2
\prod_{j=1}^N(2\sinh\frac{\bar\nu_j}{2})^2}
{2^{3N}H_\pm^{(2N,N)}(\lambda,\nu)
H_\pm^{(2N,N)}(\lambda,\bar\nu)
\prod_{I=1}^{2N}(2\cosh\frac{\lambda_I}{2})}\nonumber\\
&\qquad=(-1)^{\frac{1}{2}N(N-1)}
\det_{2N\times 2N}
\bigg(\frac{(2\sinh\frac{\lambda_I}{2})(2\sinh\frac{\widetilde\nu_J}{2})}{2(2\cosh\lambda_I+2\cosh\widetilde\nu_J)}\bigg)
\det_{N\times N}
\bigg(\frac{(2\sinh\frac{\nu_i}{2})^{-1}(2\sinh\frac{\bar\nu_j}{2})}
{2(2\cosh\nu_i-2\cosh\bar\nu_j)}\bigg)\nonumber\\
&\qquad\to(-1)^{\frac{1}{2}N(N-1)}
\det_{2N\times 2N}\langle\lambda_I|
\hat{\cal O}_{C<\begin{subarray}{l}D\\B\end{subarray}}
|\widetilde\nu_J\rangle
\det_{N\times N}\langle\nu_i|
\hat{\cal O}_{\begin{subarray}{l}D\\B\end{subarray}}
|\bar\nu_j\rangle,
\end{align}
where the row indices are $i=1,\ldots,N$ or $I=1,\ldots,2N$, and the column indices are $j=1,\ldots,N$ or $J=1,\ldots,2N$, as appropriate.
We define the building blocks by
\begin{align}
&\hat{\cal O}_{D<\begin{subarray}{l}C\\C\end{subarray}}
=\frac{i}{2\sinh\frac{\hat p}{2}}\hat\Pi_-
=\frac{1}{\hat S}\frac{\hat\Pi_-}{2\cosh\frac{\hat p}{2}}\hat C
=\frac{1}{\hat C}\frac{\hat\Pi_+}{2\cosh\frac{\hat p}{2}}\hat S,\quad
\hat{\cal O}_{B<\begin{subarray}{l}C\\C\end{subarray}}
=\frac{\hat\Pi_-}{2\cosh\frac{\hat p}{2}},\nonumber\\
&\qquad\hat{\cal O}_{\begin{subarray}{l}C\\C\end{subarray}}
=\hat S\frac{\tanh\frac{\hat p}{2}}{2i}\hat\Pi_-\hat C
=\hat C\frac{\tanh\frac{\hat p}{2}}{2i}\hat\Pi_+\hat S,\nonumber\\
&\hat{\cal O}_{C<\begin{subarray}{l}D\\D\end{subarray}}
=\frac{-i}{2\sinh\frac{\hat p}{2}}\hat\Pi_+
=\hat C\frac{\hat\Pi_-}{2\cosh\frac{\hat p}{2}}\frac{1}{\hat S}
=\hat S\frac{\hat\Pi_+}{2\cosh\frac{\hat p}{2}}\frac{1}{\hat C},\quad
\hat{\cal O}_{\begin{subarray}{l}D\\D\end{subarray}}
=\frac{1}{\hat C}\frac{\tanh\frac{\hat p}{2}}{2i}\hat\Pi_-\frac{1}{\hat S}
=\frac{1}{\hat S}\frac{\tanh\frac{\hat p}{2}}{2i}\hat\Pi_+\frac{1}{\hat C},
\nonumber\\
&\hat{\cal O}_{C<\begin{subarray}{l}B\\B\end{subarray}}
=\frac{1}{\hat C}\frac{\hat\Pi_-}{2\cosh\frac{\hat p}{2}},\quad
\hat{\cal O}_{\begin{subarray}{l}B\\B\end{subarray}}
=\frac{\hat S}{\hat C}\frac{\tanh\frac{\hat p}{2}}{2i}\hat\Pi_-
=\frac{\tanh\frac{\hat p}{2}}{2i}\hat\Pi_+\frac{\hat S}{\hat C},
\nonumber\\
&\hat{\cal O}_{C<\begin{subarray}{l}D\\B\end{subarray}}
=\frac{\hat\Pi_-}{2\cosh\frac{\hat p}{2}},\quad
\hat{\cal O}_{\begin{subarray}{l}D\\B\end{subarray}}
=\frac{1}{\hat S\hat C}\frac{\tanh\frac{\hat p}{2}}{2i}\hat\Pi_-.
\label{Dblock}
\end{align}

\section*{Acknowledgements}
We are grateful to Heng-Yu Chen and Ichi Fujii for valuable discussions and comments.
The authors acknowledge the use of ChatGPT (OpenAI) and DeepReview (Google) for improving the clarity and readability of this manuscript.
The authors reviewed, edited, and take full responsibility for the final content.

\end{document}